\documentclass[pdflatex,iicol,Numbered,sn-basic]{sn-jnl}

\usepackage{graphicx}%
\usepackage{adjustbox}
\usepackage{etoolbox}
\usepackage{multirow}%
\usepackage{amsmath,amssymb,amsfonts}%
\usepackage{amsthm}%
\usepackage[title]{appendix}%
\usepackage{xcolor}%
\usepackage{textcomp}%
\usepackage{manyfoot}%
\usepackage{booktabs}%
\usepackage{algorithm}%
\usepackage{algorithmicx}%
\usepackage{algpseudocode}%
\usepackage{listings}%

\usepackage[T1]{fontenc}
\usepackage[utf8]{inputenc}

\usepackage{microtype}
\usepackage{bm,mathtools}
\usepackage{array,longtable,tabularx}
\usepackage{enumitem}
\usepackage{ragged2e}
\usepackage{placeins}

\usepackage{tikz}
\usetikzlibrary{arrows.meta,positioning,fit,shapes.geometric}
\definecolor{figInk}{HTML}{202020}
\definecolor{figMuted}{HTML}{607080}
\definecolor{figLine}{HTML}{B8BEC4}
\definecolor{figTeal}{HTML}{008577}
\definecolor{figBlue}{HTML}{2667A1}
\definecolor{figPurple}{HTML}{7B4F9E}
\definecolor{figOrange}{HTML}{C57428}
\newcommand{\figfont}{\fontfamily{phv}\selectfont}
\tikzset{every picture/.append style={font=\figfont\fontsize{9}{11}\selectfont, text=figInk}}
\hypersetup{colorlinks=true,citecolor=blue,linkcolor=black,urlcolor=black,hypertexnames=false}

\newcommand{\R}{\mathbb{R}}
\newcommand{\Prob}{\mathbb{P}}
\newcommand{\E}{\mathbb{E}}
\newcommand{\Var}{\mathbb{V}}

\newcommand{\Ms}{\mathcal{M}_s}
\newcommand{\DX}{\mathcal{D}_X}

\newcommand{\Law}{\mathcal{L}}
\newcommand{\ind}{\mathbf{1}}
\newcommand{\dd}{\mathrm{d}}
\newcommand{\hmu}{\widehat{\mu}}
\newcommand{\hf}{\widehat{f}}
\newcommand{\hQ}{\widehat{Q}}
\newcommand{\hY}{\widehat{Y}}

\newcommand{\KL}{D_{\mathrm{KL}}}
\newcommand{\CRPS}{\mathrm{CRPS}}

\newcolumntype{Y}{>{\RaggedRight\arraybackslash}X}
\newcolumntype{L}[1]{>{\hsize=#1\hsize\linewidth=\hsize\RaggedRight\arraybackslash}X}

\theoremstyle{thmstyleone}%
\theoremstyle{thmstyletwo}%

\theoremstyle{thmstylethree}%

\providecommand{\burl}[1]{{\urlstyle{rm}\url{#1}}}
\usepackage{xurl}

\begin{document}

\title{Surrogate Modeling of Stochastic Simulators: A Review of Methods and Applications}
\author*[1]{\fnm{Jize} \sur{Zhang}}\email{cejize@ust.hk}
\author*[1]{\fnm{Han} \sur{Peng}}\email{hanpeng@ust.hk}
\author[2]{\fnm{Matthias G. R.} \sur{Faes}}
\author[3]{\fnm{Bruno} \sur{Sudret}}
\author[4]{\fnm{Alexandros A.} \sur{Taflanidis}}
\author[5]{\fnm{Sang-ri} \sur{Yi}}
\author[6]{\fnm{Xujia} \sur{Zhu}}

\affil[1]{\orgdiv{Department of Civil and Environmental Engineering}, \orgname{The Hong Kong University of Science and Technology}, \orgaddress{\city{Hong Kong}, \country{China}}}
\affil[2]{\orgdiv{Chair for Reliability Engineering, Department of Mechanical Engineering}, \orgname{TU Dortmund University}, \orgaddress{\city{Dortmund}, \country{Germany}}}
\affil[3]{\orgdiv{Chair of Risk, Safety and Uncertainty Quantification, Institute of Structural Engineering}, \orgname{ETH Zurich}, \orgaddress{\city{Zurich}, \country{Switzerland}}}
\affil[4]{\orgdiv{Department of Civil and Environmental Engineering and Earth Sciences}, \orgname{University of Notre Dame}, \orgaddress{\city{Notre Dame}, \state{Indiana}, \country{USA}}}
\affil[5]{\orgdiv{Department of Civil and Environmental Engineering}, \orgname{Rice University}, \orgaddress{\city{Houston}, \state{Texas}, \country{USA}}}
\affil[6]{\orgdiv{Laboratoire des Signaux et Syst\`emes}, \orgname{Universit\'e Paris-Saclay, CNRS, CentraleSup\'elec}, \orgaddress{\city{Gif-sur-Yvette}, \country{France}}}

\abstract{

Stochastic simulators produce variable responses at fixed inputs, so engineering analysis needs surrogate models that capture conditional response distributions. 
Learning these distributions from expensive simulations requires balancing distributional flexibility, simulation design, and computational cost. This review synthesizes methods for surrogate modeling of stochastic simulators, from stochastic Kriging and distributional regression to stochastic polynomial chaos expansions and deep generative models. Five questions on the response model, its input dependence, data requirements, fitting criterion, and available predictions organize a cross-family comparison. The review examines how these choices affect simulation budgets, uncertainty estimates, and applications in multifidelity simulation, reliability assessment, sensitivity analysis, and calibration. Parametric distribution models and sparse polynomial approximations can use limited simulation data effectively when their assumptions suit the conditional response distributions. More flexible models accommodate response features that these assumptions cannot capture. Two distinctions guide the synthesis. Accurate conditional marginal distributions do not establish accurate joint responses or trajectories, and intrinsic simulator stochasticity must be distinguished from uncertainty in the fitted emulator. Applications in computational science and engineering illustrate how the target quantity and available simulation budget shape method selection and validation. A practical selection workflow, benchmark candidates, and reporting checklist support comparisons that account for simulation cost and assess distributional and decision-relevant accuracy. Research priorities include adaptive allocation between exploration and replication, reliable tail estimation, uncertainty quantification for flexible generators, and preservation of physical structure and dependence in stochastic fields.

}


\makeatletter
\renewcommand{\addressfont}{\reset@font\fontsize{10}{12}\selectfont\titraggedcenter}
\patchcmd{\@maketitle}{\removelastskip\vskip24pt}{\removelastskip\vskip6pt}{}{\PackageError{ACME}{Front-matter spacing patch failed}{}}
\patchcmd{\@maketitle}{\removelastskip\vskip24pt}{\removelastskip\vskip6pt}{}{\PackageError{ACME}{Front-matter spacing patch failed}{}}
\patchcmd{\@maketitle}{\removelastskip\vskip36pt\vskip0pt}{\removelastskip\vskip0pt}{}{\PackageError{ACME}{Title spacing patch failed}{}}
\makeatother
\onecolumn
\maketitle
\clearpage
\twocolumn


\section{Introduction}
\label{sec:intro}

Classical computer-experiment methodology is built around a deterministic map from controllable inputs to simulator outputs. Gaussian process (GP) regression, polynomial chaos expansions (PCEs), neural networks, radial-basis surrogates, and related methods seek an accurate approximation of an unknown function, usually under smoothness assumptions~\citep{sacks1989,santner2018,rasmussen2006,forrester2008,queipo2005,sudret2017,gramacy2020}. This setting remains important, but it does not describe a large class of simulators used in computational engineering. A seismic fragility curve or a value-at-risk, for example, must be estimated from simulators whose output varies from run to run even at fixed inputs~\citep{gidaris2015,chen2016var}.

A \emph{stochastic simulator} is a computer model whose response at a specified input $\bm{x}$ can usually be written as:
\begin{equation}
\begin{aligned}
Y(\bm{x})&=\Ms(\bm{x},\omega)=\mathcal M_d\!\left(\bm{x},\bm{\Xi}(\omega)\right),\\
&\hspace{3em}\bm{x}\in\DX\subset\R^M,
\end{aligned}
\label{eq:simulator_intro}
\end{equation}
where $\bm{\Xi}(\omega)$ denotes the internal random variables associated with an outcome $\omega$, and $\mathcal M_d$ is deterministic once $\bm{x}$ and $\bm{\Xi}$ are specified. Different realizations of $\bm{\Xi}$ at fixed $\bm{x}$ generate the simulator's \emph{intrinsic stochasticity}. These variables may represent pseudo-random arrival and service streams in a discrete-event model, agent-level events in an epidemic model, random ground-motion or wind realizations, Monte Carlo (MC) particle histories, stochastic material microstructure, or thermal forcing in molecular simulation~\citep{ankenman2010,law2015,fadikar2018,gidaris2015,singh2024mdn,ghanem1991,asmussen2007,frenkel2002}. Repeated runs with new internal realizations sample the conditional response distribution.

In this review, \emph{surrogate} and \emph{emulator} both denote a computationally inexpensive approximation of a simulator. For a stochastic simulator, the emulator approximates the conditional response distribution at each input, a functional of it such as a mean or quantile, or the joint distribution of several responses. This task is called \emph{stochastic emulation}.

Consider a structural engineering simulator evaluated repeatedly at fixed model parameters and ground-motion intensity. Different excitation realizations from the same underlying probabilistic model produce different peak responses. Mean demand can be learned by regression on these noisy outputs. An upper demand quantile or the probability of exceeding a damage threshold depends on the tail of the response distribution, so the surrogate must represent spread and shape, and the design must supply enough information about the tail. Simultaneous exceedance in several components also depends on their dependence, which separate emulators for each component cannot provide. The prediction target therefore determines both which surrogate is adequate and how the simulation budget should be spent~\citep{gidaris2015,zhu2023seismic,yi2025multi}.

When the explicit inputs are uncertain, they can be represented by $\bm{X}\sim p_{\bm{X}}$. In this review, \emph{input aleatory uncertainty} refers to this physical input distribution, whereas intrinsic stochasticity refers to the response changes that remain at fixed $\bm{x}$. Many engineering tasks depend on features of the conditional response distribution:
\begin{equation}
\mu_{\bm{x}} := \Law\!\left(Y\mid \bm{X}=\bm{x}\right), \qquad Y=\Ms(\bm{X},\omega).
\label{eq:conditional-law}
\end{equation}
For instance, reliability analysis requires an exceedance or failure probability, and robust design may depend on a quantile, conditional value-at-risk, or another risk measure~\citep{rockafellar2000,beyer2007}. Stochastic sensitivity analysis examines how explicit inputs and intrinsic stochasticity contribute to the response distribution~\citep{marrel2012,hart2017,zhu2020gsa}, and calibration may require a surrogate likelihood instead of a point prediction~\citep{cranmer2020}. In these settings, a deterministic surrogate fitted to noisy outputs can accurately estimate $\E[Y\mid \bm{X}=\bm{x}]$ while still providing a poor description of the quantity that drives the eventual decision.

A second challenge is computational. If $N$ simulator executions are affordable, the analyst must decide how many distinct inputs to explore and how many times to replicate each input. Replication provides direct local information about intrinsic stochasticity but reduces coverage of the input space. Conversely, nonreplicated designs maximize input-space coverage but require the emulator to borrow information across inputs in order to learn the conditional distribution. The allocation of the computational budget is therefore an essential part of the study design~\citep{ankenman2010,binois2019,zhu2021glam}.

\begin{figure*}[t]
\centering
\includegraphics[width=\textwidth]{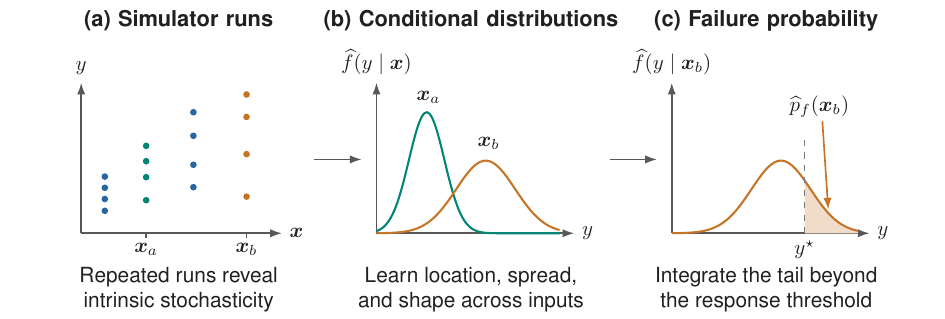}
\caption{From stochastic simulator runs to conditional response distributions and failure probabilities (schematic). The shaded area in (c) is the conditional failure probability $\widehat p_f(\bm{x}_b)$ at input $\bm{x}_b$}
\label{fig:problem}
\end{figure*}

Figure~\ref{fig:problem} shows the progression from simulator runs to a conditional distribution and an engineering quantity. The emulator learns how response distributions change with the inputs and provides the quantities needed for analysis.

\subsection{Related reviews}

The subject has developed through several methodological traditions. Operations research produced stochastic Kriging (SK) and simulation-optimization methods that explicitly separate response-surface uncertainty from intrinsic stochasticity~\citep{ankenman2010,nelson2013,kleijnen2015}. The statistics and machine learning literature developed heteroscedastic GP models, conditional density estimation (CDE), quantile regression, distributional regression, mixture density networks (MDNs), and conditional generative models~\citep{goldberg1998,kersting2007,hall2004,koenker2005,rigby2005,bishop1994,bondtaylor2022}. The uncertainty quantification (UQ) literature contributed spectral representations such as generalized lambda emulators and stochastic polynomial chaos expansions (SPCEs)~\citep{zhu2021glam,zhu2023spce,zhu2020gsa,luethen2021}. More recently, conditional normalizing flows, generators trained by maximum mean discrepancy (MMD) or scoring rules, and diffusion and flow-matching models have expanded the set of available distributional representations~\citep{papamakarios2021,thakur2022,pacchiardi2024,ho2020,lipman2023}.

These lines of work study closely related approximations of the map $\bm{x}\mapsto\mu_{\bm{x}}$ but use different terminology, experimental designs, and validation conventions. The resulting fragmentation has two consequences. First, controlled comparisons across families on common test cases are rare. Second, empirical results are difficult to synthesize because papers report different budgets, replication patterns, and accuracy measures.

The closest predecessor is the review of stochastic computer models by \citet{baker2022}, which covers GP emulation, experimental design, and calibration. \citet{zhu2022thesis} briefly reviews methods developed in several fields that are suitable for emulating stochastic simulators. \citet{torossian2020} review quantile-regression approaches for stochastic computer experiments and compare several of them on common test cases, while \citet{kleijnen2017} surveys regression and Kriging for random simulation from an operations-research perspective.

Adjacent reviews address particular components of this synthesis. On the modeling side, computer-experiment texts develop GP prediction and design~\citep{gramacy2020,santner2018}, \citet{luethen2021} review sparse PCE construction and benchmarking, and \citet{binois2021} document the R package \texttt{hetGP} for heteroscedastic GPs, while generative modeling and distributional regression have their own review literatures~\citep{bondtaylor2022,kneib2023}. On the analysis side, \citet{peherstorfer2018} survey multifidelity computation, probabilistic forecasting provides calibration and scoring principles~\citep{gneiting2007strictly,gneiting2007calibration,gneiting2014}, and simulation-based inference has its own review literature~\citep{cranmer2020}. Reviews of structural reliability and input uncertainty cover two application settings~\citep{moustapha2022,corlu2020}. Table~\ref{tab:reviewlandscape} lists the principal reviews, and the present review connects them through the common task of learning how the response distribution changes with the inputs.

\begin{table*}[t]
\centering\small
\setlength{\tabcolsep}{5pt}
\renewcommand{\arraystretch}{1.10}
\setlength{\belowcaptionskip}{6pt}
\hyphenpenalty=10000\relax
\caption{Related reviews}
\label{tab:reviewlandscape}
\begin{tabularx}{\linewidth}{@{}l@{\hspace{2em}}Y@{}}
\toprule
\textbf{Review} & \textbf{Coverage}\\
\midrule
\multicolumn{2}{@{}l}{\textbf{Stochastic emulation}}\\
\addlinespace[2pt]
\citet{baker2022} & GP emulation, design, and calibration\\
\addlinespace[2pt]
\citet{zhu2022thesis} & Statistical, replication-based, and random-field models\\
\addlinespace[2pt]
\citet{torossian2020} & Quantile methods and benchmarks\\
\addlinespace[2pt]
\citet{kleijnen2017} & Regression, Kriging, and design\\
\midrule
\multicolumn{2}{@{}l}{\textbf{Adjacent methods}}\\
\addlinespace[2pt]
\citet{luethen2021} & Sparse polynomial chaos expansions\\
\addlinespace[2pt]
\citet{peherstorfer2018} & Multifidelity propagation, inference, and optimization\\
\addlinespace[2pt]
\citet{gneiting2014} & Probabilistic prediction, scoring rules, and calibration\\
\addlinespace[2pt]
\citet{cranmer2020} & Simulation-based inference with intractable likelihoods\\
\addlinespace[2pt]
\citet{bondtaylor2022} & Deep generative models\\
\addlinespace[2pt]
\citet{kneib2023} & Distributional regression beyond the mean\\
\bottomrule
\end{tabularx}
\end{table*}

\subsection{Scope and contributions}
\label{sec:scope}

This article is a critical methodological review. Included methods must target, explicitly or implicitly, one or more functionals of the conditional response distribution and must be relevant to expensive computer experiments. Mean-only regression with a homoscedastic nugget is discussed only as a baseline because it does not resolve the central distributional problem. Bayesian emulation of a deterministic simulator is also excluded, because its predictive variance is epistemic, whereas stochastic emulation must additionally represent intrinsic simulator stochasticity~\citep{huellermeier2021}. Simulation-based inference is treated only where it uses a forward emulator, because its primary target is the inverse distribution $p(\bm{x}\mid y^{\mathrm{obs}})$ rather than the forward distribution $p(y\mid \bm{x})$.

The comparison is organized around five questions that recur across method families:
\begin{enumerate}[label=(Q\arabic*),leftmargin=2.5em]
\item Which response model does the emulator use for the conditional response distribution, for example a Gaussian, a quantile family, a mixture, or a transformation of latent variables?
\item How does the emulator let this distribution change with the controllable inputs, for example through GPs, polynomials, trees, or neural networks?
\item Does fitting require replicated runs, or paired runs such as those from common random numbers (CRN)?
\item Which fitting criterion is used, and how does it relate to the response quantity required by the application?
\item Which predictions does the fitted emulator provide, for example a density, quantiles, moments, or samples, and which application analyses do they support?
\end{enumerate}

Relative to existing reviews, which address stochastic computer models from a GP and calibration perspective~\citep{baker2022} or focus on the quantile-emulation target~\citep{torossian2020}, this review covers GP, spectral, distributional-regression, and neural or generative approaches, including recent work on seismic response, multivariate dependence, multifidelity emulation, and stochastic reliability. It makes three contributions:
\begin{enumerate}[label=(C\arabic*),leftmargin=2.5em]
\item A cross-family comparison organized by questions Q1--Q5, with the latent-variable form $\hY(\bm{x})=T_\theta(\bm{x},Z)$ as common notation (Section~\ref{sec:normalform}).
\item Engineering method selection that links prediction targets, response features, and simulation budgets to candidate methods and reported evidence, including the distinctions between marginal and joint distributions and between intrinsic stochasticity and emulator uncertainty (Sections~\ref{sec:synthesis} and~\ref{sec:tails}).
\item Validation requirements, benchmark candidates, a reporting checklist, and research priorities (Sections~\ref{sec:bench} and~\ref{sec:future}).
\end{enumerate}

The literature was assembled through targeted searches by author, article title, and methodological topic, starting from an initial reference collection and the reviews in Table~\ref{tab:reviewlandscape}. Searches covered replication-based and replication-free approaches, probabilistic and generative models, simulation design, and uncertainty analysis in applications, and extended to work available by September 2026, including preprints. The selection is not exhaustive. It favors contributions that clarify modeling assumptions, data requirements, available predictions, or validation practice, and cites foundational literature where a component transfers to stochastic emulation.

\subsection{Organization}
\label{sec:organization}

\begin{figure*}[t]
\centering
\includegraphics[width=\textwidth]{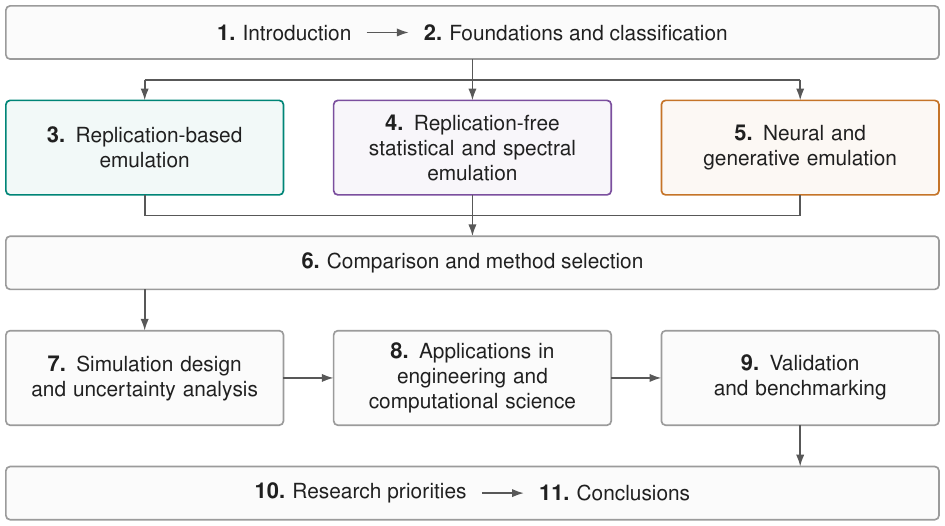}
\caption{Structure of the review. Arrows indicate the progression of the discussion}
\label{fig:roadmap}
\end{figure*}

Figure~\ref{fig:roadmap} outlines the structure of the review. Section~\ref{sec:framework} defines the distributional targets, simulation data, and method characteristics used throughout. Sections~\ref{sec:repl}--\ref{sec:neural} review the method families in order of their data requirement (Q3), and Section~\ref{sec:synthesis} compares them and guides method selection. Sections~\ref{sec:crosscutting}--\ref{sec:conclusions} address simulation design and uncertainty analysis, applications, validation, research priorities, and conclusions.

\section{Foundations and Classification}
\label{sec:framework}

This section defines the distributional targets, simulation-data structure, and method characteristics used throughout the review. Table~\ref{tab:notation} summarizes the principal notation.

\begin{table*}[t]
\centering\small
\setlength{\tabcolsep}{5pt}
\renewcommand{\arraystretch}{1.10}
\setlength{\belowcaptionskip}{6pt}
\hyphenpenalty=10000\relax
\caption{Principal notation}
\label{tab:notation}
\begin{tabularx}{\linewidth}{@{}l@{\hspace{2em}}Y@{}}
\toprule
\textbf{Symbol} & \textbf{Meaning}\\
\midrule
\multicolumn{2}{@{}l}{\textbf{Inputs and responses}}\\
\addlinespace[2pt]
$\bm{x},\bm{X},\DX$ & Specified input vector, input random vector, and input domain\\
\addlinespace[2pt]
$M$ & Input dimensionality\\
\addlinespace[2pt]
$\omega$ & Outcome in the probability space\\
\addlinespace[2pt]
$\bm{\Xi},\mathcal M_d$ & Simulator internal random variables and deterministic response map\\
\addlinespace[2pt]
$Y(\bm{x})=\Ms(\bm{x},\omega)$ & Stochastic simulator response\\
\midrule
\multicolumn{2}{@{}l}{\textbf{Conditional distribution}}\\
\addlinespace[2pt]
$\mu_{\bm{x}}$ & Conditional response distribution\\
\addlinespace[2pt]
$F,f,Q$ & Conditional CDF, density, and quantile function\\
\addlinespace[2pt]
$\E,\Var$ & Expectation and variance operators\\
\addlinespace[2pt]
$m(\bm{x}),v(\bm{x})$ & Conditional mean and variance\\
\addlinespace[2pt]
$p_f(\bm{x}),P_f$ & Conditional and total failure probability\\
\midrule
\multicolumn{2}{@{}l}{\textbf{Data and emulator}}\\
\addlinespace[2pt]
$\mathcal D;\ N,n,r_i$ & Data; total number of runs, distinct inputs, replicates ($N=\sum_{i=1}^n r_i$)\\
\addlinespace[2pt]
$Z,p_Z$ & Emulator auxiliary random variable and its density\\
\addlinespace[2pt]
$T_\theta$ & Fitted emulator map, $\hY(\bm{x})=T_\theta(\bm{x},Z)$\\
\addlinespace[2pt]
$\hY(\bm{x}),\hmu_{\bm{x}}$ & Emulated response and fitted distribution\\
\addlinespace[2pt]
$\varphi,\Phi$ & Standard normal density and CDF\\
\bottomrule
\end{tabularx}
\par\vspace{4pt}\noindent\parbox{\linewidth}{\footnotesize\RaggedRight CDF: cumulative distribution function.}
\end{table*}

\subsection{Conditional distributions and random fields}
\label{sec:problem}

The internal variables $\bm{\Xi}$ are defined on a probability space $(\Omega,\mathcal{F},\Prob)$, where $\omega\in\Omega$ is an outcome, $\mathcal{F}$ is a $\sigma$-algebra, and $\Prob$ is a probability measure.
For fixed $\bm{x}$, the scalar output $Y(\bm{x})=\Ms(\bm{x},\cdot)$ is a random variable with conditional cumulative distribution function (CDF) $F_{Y\mid \bm{X}}(\cdot\mid \bm{x})$, quantile function $Q(\alpha\mid \bm{x})=F^{-1}_{Y\mid \bm{X}}(\alpha\mid \bm{x})$, and density $f_{Y\mid \bm{X}}(\cdot\mid \bm{x})$ when a density exists. The family $\{\mu_{\bm{x}}:\bm{x}\in\DX\}$ describes how the response distribution changes across the input domain $\DX$. 

A stronger target arises when the simulator permits the same underlying random stream or physical realization to be reused across inputs. Holding $\omega=\omega_0$ fixed then defines a realization $\bm{x}\mapsto\Ms(\bm{x},\omega_0)$ of a random field, whose joint distribution determines the marginals $\mu_{\bm{x}}$ but is not determined by them. This stronger target matters when the application depends on differences across designs. CRN provide such paired runs~\citep{glasserman1992,lecuyer1994,chen2012}. If the simulator consumes random numbers consistently as $\bm{x}$ changes, paired CRN runs contain direct information about cross-input dependence. Otherwise, a fixed numerical seed may generate discontinuous or implementation-dependent trajectories. 

\subsection{Simulation data and uncertainty}
\label{sec:data}

A simulation dataset has the form
\begin{equation}
\begin{aligned}
\mathcal{D}&=\{(\bm{x}_i,y_{ij}):i=1,\ldots,n;\ j=1,\ldots,r_i\},\\
y_{ij}&=\Ms(\bm{x}_i,\omega_{ij}),
\end{aligned}
\label{eq:data}
\end{equation}
with the total number of simulator calls $N=\sum_{i=1}^n r_i$. When the grouping by input is not needed, the runs are written with a single index as $\{(\bm{x}_i,y_i)\}_{i=1}^N$, in which an input may appear more than once. The outcomes $\omega_{ij}$ determine the internal realizations $\bm{\Xi}(\omega_{ij})$, which may be independent across runs or coupled across inputs through CRN. The values of $N$, $n$, and $r_i$ should all be reported, because two designs with the same $N$ can contain very different information.

Several concepts distinguish the sources of response dispersion and uncertainty in its estimation:
\begin{itemize}[leftmargin=2.5em]
\item \textbf{Intrinsic stochasticity} is the run-to-run change in $Y(\bm{x})$ induced by $\bm{\Xi}$ at fixed $\bm{x}$. Additional replications improve estimation of the conditional distribution without reducing its spread. Conditioning on additional variables can change the remaining stochasticity~\citep{kyprioti2022,yi2026recorded}.
\item \textbf{Input aleatory uncertainty} is represented by the probability distribution of the explicit physical inputs $\bm{X}$. Propagating this distribution averages over inputs as well as the intrinsic stochasticity at each input.
\item \textbf{Emulator uncertainty} is epistemic uncertainty about a conditional response distribution from finite simulation data. It includes uncertainty in fitted parameters and limitations due to model-class restrictions and extrapolation. Additional informative runs can reduce estimation uncertainty, whereas an inadequate response model may require a different representation~\citep{derkiureghian2009,huellermeier2021}.
\end{itemize}

\begin{figure*}[t]
\centering
\includegraphics[width=\textwidth]{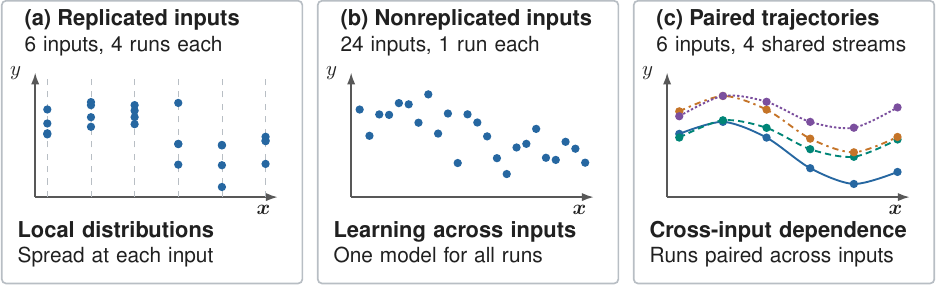}
\caption{Simulation designs: local replication, nonreplicated sampling, and paired trajectories. Dots are simulator runs, independent in (a) and (b). In (c), each color and line pattern marks one shared random stream}
\label{fig:simulation-designs}
\end{figure*}

Replication is useful when an emulator relies on local statistics, as stochastic Kriging does when it estimates intrinsic variance from replicate outputs~\citep{ankenman2010}. Heteroscedastic GPs, SPCE, and the generalized lambda model (GLaM), which is built on the generalized lambda distribution (GLD), instead share information through functions fitted across the input domain and need no replication~\citep{binois2018,zhu2021glam,zhu2023spce}. Figure~\ref{fig:simulation-designs} contrasts replicated and nonreplicated designs with paired trajectories obtained from shared random streams.

\subsection{Latent-variable representations}
\label{sec:normalform}

A stochastic surrogate can generate a response at a specified input by transforming a draw from a simple reference distribution. Its fitted transformation determines the response distribution, and its dependence on the physical inputs determines how that distribution changes across the input domain. For scalar responses, the simulator and emulator constructions can be written together as:
\begin{equation}
\begin{aligned}
Y(\bm{x})&=\mathcal M_d(\bm{x},\bm{\Xi}),\\
\hY(\bm{x})&=T_\theta(\bm{x},Z),\qquad Z\sim p_Z,\qquad Z\perp \bm{X},
\end{aligned}
\label{eq:normalform}
\end{equation}
where $p_Z$ is a reference distribution and $T_\theta$ is a fitted transformation. Drawing $Z$ repeatedly at fixed $\bm{x}$ generates samples from the surrogate response distribution. The auxiliary variable $Z$, also called the latent variable, generates the intrinsic stochasticity represented by the emulator. It need not correspond to the simulator's internal variables $\bm{\Xi}$, which may be high-dimensional. Learning the conditional response distribution does not require recovering those variables or matching individual simulator realizations. For a scalar conditional distribution, any distribution can be sampled by inserting a uniform random variable into its quantile function~\citep{kallenberg2002}:
\begin{equation}
Y(\bm{x})\overset{d}{=}Q(U\mid \bm{x}),\qquad U\sim\mathcal{U}(0,1).
\label{eq:quantile-representation}
\end{equation}
This equality suggests that a single uniform variable can generate a scalar response distribution even when the simulator uses many internal variables $\bm{\Xi}$. Sharing $U$ across inputs does not in general recover the simulator coupling (further discussed in Section~\ref{sec:identif}). Because every scalar conditional distribution admits this form, the form itself does not distinguish methods. Methods differ in the restrictions they place on $T_\theta$ (Q1), in how $T_\theta$ depends on $\bm{x}$ (Q2), in the data needed to fit it (Q3), and in the fitting criterion (Q4), which together determine the available predictions (Q5). These differences organize the comparison in Table~\ref{tab:master}.

\begin{figure*}[t]
\centering
\includegraphics[width=\textwidth]{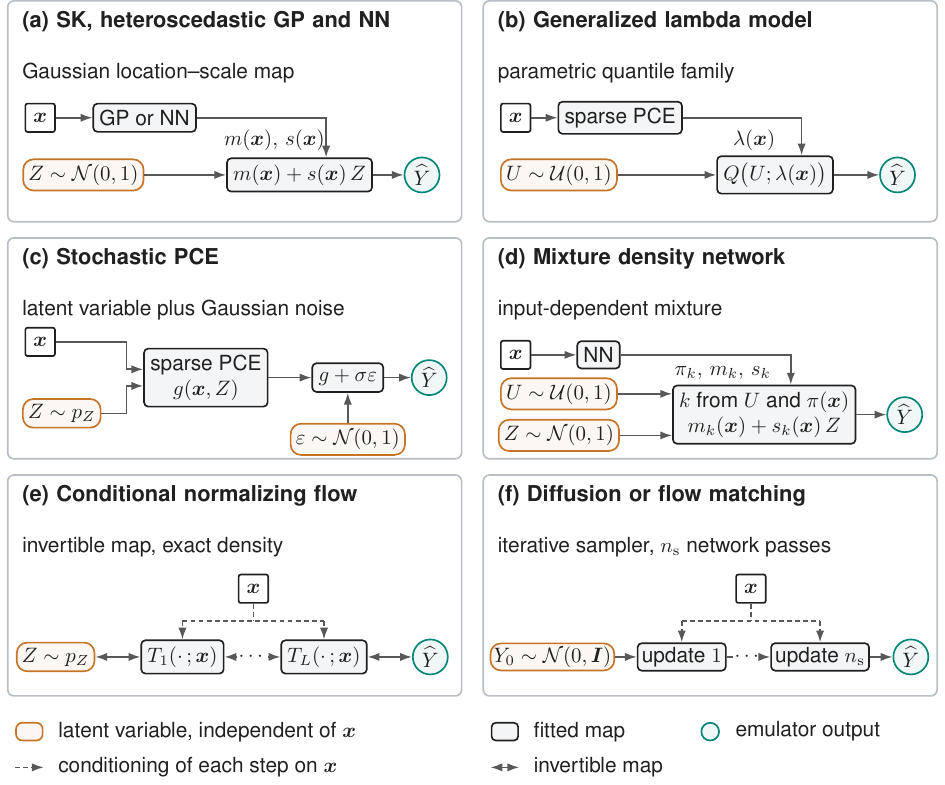}
\caption{Representative latent-variable constructions. NN: neural network}
\label{fig:architectures}
\end{figure*}

This construction connects stochastic emulation to familiar deterministic surrogates. A distribution-parameter model replaces one response surface by several surfaces for location, spread, and shape. A Gaussian example is $T(\bm{x},z)=m(\bm{x})+s(\bm{x})z$. A quantile emulator fits response surfaces indexed by probability level, giving $T(\bm{x},u)=Q(u\mid \bm{x})$, or $T(\bm{x},u)=Q(u;\lambda(\bm{x}))$ for a parametric quantile family such as the GLD. SPCE instead approximates the response as a polynomial in the physical inputs and an emulator auxiliary variable $Z$. Neural models can predict distribution parameters or learn the transformation itself. Common deep neural generators learn to produce response samples without an explicitly evaluated density. Figure~\ref{fig:architectures} compares these constructions. Their practical differences lie in the distributions they can represent, the way they share information across inputs, and the data and fitting procedures they require.

\subsection{Characteristics used for method comparison}
\label{sec:axes}

Table~\ref{tab:master} compares representative methods along questions Q1--Q5. Its rows are grouped by data requirement (Q3), which also organizes Sections~\ref{sec:repl}--\ref{sec:neural}. Replication-based methods require replicated runs, which supply local distributional information, or paired runs that share randomness across inputs, which provide dependence information. Replication-free methods require neither and are divided by model class into statistical and spectral models (Section~\ref{sec:replfree}) and neural and generative models (Section~\ref{sec:neural}). 

Table~\ref{tab:master} gives the response model (Q1), input dependence (Q2), fitting criterion (Q4), and available predictions (Q5) of each method. Repeated labels denote the same modeling feature. Bayesian denotes posterior inference by Markov chain Monte Carlo (MCMC) or variational approximation. A latent map plus noise adds Gaussian noise to a map of the inputs and latent variables.

The available-predictions column distinguishes evaluated distribution quantities from response sampling. Gaussian models provide a density and sampler under their assumed response family; moments alone do not determine a general response distribution. SPCE evaluates its density by quadrature, whereas GLaM generally requires numerical inversion of its quantile function to evaluate the density. A full-distribution model also provides other functionals by numerical integration, inversion, or sampling; these derived quantities are not all listed. Selected quantiles alone do not determine the distribution. A quantile forest provides a weighted empirical CDF, rather than a continuous density. Footnotes mark methods that also generate dependent outputs, either across inputs or across several outputs at one input (Section~\ref{sec:identif}).

\begin{table*}[t]
\centering\footnotesize
\setlength{\tabcolsep}{5pt}
\renewcommand{\arraystretch}{1.08}
\setlength{\belowcaptionskip}{6pt}
\hyphenpenalty=10000\relax
\caption{Representative emulators}
\label{tab:master}
\begin{tabularx}{\linewidth}{@{}L{1.10}L{0.95}L{0.65}L{1.10}L{1.20}@{}}
\toprule
\textbf{Method} & \textbf{Response model} & \textbf{Input dependence} & \textbf{Fitting criterion} & \textbf{Available predictions}\\
\midrule
\multicolumn{5}{@{}l}{\textcolor{figTeal}{\textbf{Replication-based}}}\\
\addlinespace[1pt]
SK~\citep{ankenman2010} & Mean and variance & GP & Local estimates, then regression & Mean; variance with auxiliary model\\
\addlinespace[1.5pt]
Quantile Kriging~\citep{plumlee2014} & Quantile grid & GP & Local estimates, then regression & Quantile\\
\addlinespace[1.5pt]
Local fitting~\citep{moutoussamy2015,zhu2020repl} & Local GLD or kernel density & GP or sparse PCE & Local estimates, then regression & Density or quantile, sampler\\
\addlinespace[1.5pt]
Trajectory spectral$^{a}$~\citep{luethen2023trajectory} & Latent map (KL) & Sparse PCE & Local estimates, then regression & Sampler\\
\addlinespace[4pt]
\multicolumn{5}{@{}l}{\textcolor{figPurple}{\textbf{Replication-free, statistical and spectral}}}\\
\addlinespace[1pt]
Heteroscedastic GP~\citep{goldberg1998,binois2018} & Gaussian & GP & Maximum likelihood or Bayesian & Mean, variance, density, sampler\\
\addlinespace[1.5pt]
Latent-variable GP~\citep{dutordoir2018} & Latent map plus noise & GP & Bayesian & Sampler\\
\addlinespace[1.5pt]
GLaM~\citep{zhu2021glam} & Parametric family (GLD) & Sparse PCE & Maximum likelihood & Quantile, density, sampler\\
\addlinespace[1.5pt]
SPCE~\citep{zhu2023spce} & Latent map plus noise & Sparse PCE & Maximum likelihood & Mean, variance, density, sampler\\
\addlinespace[1.5pt]
Kernel CDE~\citep{hall2004} & Nonparametric density & Kernel weights & Bandwidth cross-validation & Density, sampler\\
\addlinespace[1.5pt]
SLGP~\citep{gautier2021adaptive,Gautier2026} & Nonparametric density & GP & Bayesian & Density, sampler\\
\addlinespace[1.5pt]
Quantile regression~\citep{koenker1978} & Selected quantiles & Linear or nonlinear & Quantile (pinball) loss & Selected quantiles\\
\addlinespace[1.5pt]
Quantile forest~\citep{meinshausen2006} & Nonparametric CDF & Trees & Squared-error tree splits & CDF, quantile, sampler\\
\addlinespace[1.5pt]
GAMLSS~\citep{rigby2005} & Parametric family & Additive & Maximum likelihood & Density, quantile, sampler\\
\addlinespace[1.5pt]
Heteroscedastic BART~\citep{pratola2020} & Gaussian & Trees & Bayesian & Mean, variance, density, sampler\\
\addlinespace[4pt]
\multicolumn{5}{@{}l}{\textcolor{figOrange}{\textbf{Replication-free, neural and generative}}}\\
\addlinespace[1pt]
Heteroscedastic NN~\citep{nix1994} & Gaussian & NN & Maximum likelihood & Mean, variance, density, sampler\\
\addlinespace[1.5pt]
MDN~\citep{bishop1994,peng2025mdn} & Gaussian mixture & NN & Maximum likelihood & Mean, variance, density, sampler\\
\addlinespace[1.5pt]
Normalizing flow$^{b}$~\citep{rezende2015,winkler2019} & Invertible map & NN & Maximum likelihood & Density, sampler\\
\addlinespace[1.5pt]
cGAN$^{b}$~\citep{mirza2014} & Latent map & NN & Adversarial & Sampler\\
\addlinespace[1.5pt]
cVAE$^{b}$~\citep{sohn2015} & Latent map plus noise & NN & Variational (ELBO) & Sampler\\
\addlinespace[1.5pt]
MMD or energy generator$^{b}$~\citep{thakur2022,pacchiardi2024} & Latent map & NN & MMD or energy score & Sampler\\
\addlinespace[1.5pt]
Diffusion, flow matching$^{b}$~\citep{ho2020,lipman2023} & Latent map (iterative) & NN & Denoising or velocity matching & Sampler\\
\bottomrule
\end{tabularx}
\par\vspace{4pt}\noindent\parbox{\linewidth}{\footnotesize\RaggedRight $^{a}$Paired runs required. Generates trajectories across inputs. $^{b}$Generates several dependent outputs at one input. BART: Bayesian additive regression trees; cGAN: conditional generative adversarial network; cVAE: conditional variational autoencoder; ELBO: evidence lower bound; GAMLSS: generalized additive models for location, scale, and shape; KL: Karhunen--Lo\`eve; NN: neural network; SLGP: spatial logistic GP.}
\end{table*}

\subsection{Distances and scoring rules}
\label{sec:scores}

A distributional emulator can be assessed by integrating a discrepancy $d$ over the input domain:
\begin{equation}
\mathcal{E}(\hmu)=\int_{\DX} d\!\left(\mu_{\bm{x}},\hmu_{\bm{x}}\right) w(\bm{x})\,\dd \bm{x},
\label{eq:aggerror}
\end{equation}
where $w(\bm{x})$ is an application-relevant weighting density. If reference samples from $\mu_{\bm{x}}$ are available, Wasserstein distances, energy distance, or MMD can be estimated without requiring an analytical emulator density~\citep{gretton2012,szekely2013,villani2009}. In one dimension:
\begin{equation}
W_1(\mu,\nu)=\int_0^1\left|Q_\mu(\alpha)-Q_\nu(\alpha)\right|\dd\alpha,
\end{equation}
giving a direct interpretation in terms of quantile error.

At a fixed input, distributional agreement can also be assessed by comparing the probability that the reference and emulator distributions assign to the same regions of the response space. The Hellinger and Bhattacharyya distances are both based on the overlap of the two densities~\citep{hellinger1909,kailath1967}. The Hellinger distance is bounded, whereas the Bhattacharyya distance becomes infinite when the supports are disjoint. The Jensen--Shannon divergence is a symmetric and bounded counterpart of the Kullback--Leibler divergence and also remains finite for disjoint supports~\citep{lin1991}. When reference and emulator outputs are counted in common histogram bins, the Bray--Curtis dissimilarity compares the bin counts~\citep{bray1957}. When the counts are converted to proportions, it equals the total-variation distance between the binned distributions. These measures emphasize differences in probability mass, whereas the Wasserstein distance also reflects how far that mass must move. Unlike the sample-based distances above, they require densities or histograms, so the binning or density-estimation settings used to compute them from samples should be reported.

Proper scoring rules are especially useful because they assess a predictive distribution using realizations, rather than requiring the true density. A scoring rule $S(\nu,y)$ is proper if its expected value is minimized by the data-generating distribution and strictly proper if the minimizer is unique~\citep{gneiting2007strictly}. For scalar output, a common scoring rule is the continuous ranked probability score (CRPS),
\begin{equation}
S_{\CRPS}(F,y)=\int_{-\infty}^{\infty}\left(F(u)-\ind\{y\le u\}\right)^2\dd u.
\label{eq:crps}
\end{equation}
For multivariate output, sample-based energy and kernel scores provide analogous tools~\citep{Allen2023}. The log score corresponds to the negative log-likelihood when the density is available. Many training objectives are themselves scores. Maximum likelihood optimizes a log score, quantile regression optimizes check loss at selected probability levels, and energy- or kernel-score training directly targets sample-based distributional discrepancies~\citep{koenker1978,pacchiardi2024}.

No single score is sufficient for every engineering task. Log scores strongly penalize assigning low density to an observed event and require support to be represented correctly. Unweighted CRPS and energy scores assess the overall predictive distribution and are available for emulators that only generate samples. Threshold- or quantile-weighted scores can emphasize decision-relevant tails~\citep{gneiting2011}. An emulator intended for a small failure probability should therefore not be selected by the root-mean-square error of its mean or by an overall distributional score alone.

\section{Replication-Based Emulation}
\label{sec:repl}

Replication-based methods require repeated runs at the same inputs, or paired runs that share randomness across inputs. They summarize these runs locally and transfer the summaries across the input domain, so replicate responses directly reveal intrinsic stochasticity. 
Every replicate, however, consumes a call that could have explored a new input. 
These methods work best when local replication has clear inferential value, or when the budget supports both replication and coverage.
\subsection{Stochastic Kriging}

SK models the conditional mean of a simulator while accounting for input-dependent intrinsic stochasticity~\citep{ankenman2010}. Its response decomposition is
\begin{equation}
\begin{aligned}
y_{ij}&=\bm{f}(\bm{x}_i)^\top\bm{\beta}+W(\bm{x}_i)+\varepsilon_{ij}(\bm{x}_i),\\
\E[\varepsilon_{ij}(\bm{x}_i)]&=0,\\
\Var[\varepsilon_{ij}(\bm{x}_i)]&=V(\bm{x}_i),
\end{aligned}
\label{eq:sk}
\end{equation}
where $W$ represents uncertainty about the latent mean response. With independent replications at $\bm{x}_i$, the noise variance of the sample mean is $V(\bm{x}_i)/r_i$. If the intrinsic noise $\varepsilon_{ij}$ is Gaussian, the sample mean satisfies
\begin{equation}
\bar y_i\mid W(\bm{x}_i)\sim\mathcal N\!\left(\bm{f}(\bm{x}_i)^\top\bm{\beta}+W(\bm{x}_i),\frac{V(\bm{x}_i)}{r_i}\right).
\end{equation}
Sample variances estimate $V(\bm{x}_i)$ and provide a heteroscedastic nugget for GP prediction of the mean, while a separate GP extends $V(\bm{x})$ to unobserved inputs~\citep{ankenman2010}. Bayesian treatments, gradient estimators, and corrections for bias in the sample estimates address further inference questions~\citep{ng2012,chen2013,chen2014}. \citet{wang2019sk} decompose SK prediction error and show that the best number of replicates depends on the ratio of intrinsic response variance to GP process variance, and \citet{salemi2019} develop generalized integrated Brownian-field covariances, which give more accurate surrogates in their examples.

SK is thus a moment-based baseline that separates intrinsic variance from uncertainty about mean performance and supports simulation design and optimization~\citep{kleijnen2015}. SK alone does not characterize the full conditional response distribution. A Gaussian response approximation requires an additional distributional assumption, and local variance estimates can be unstable with few replications. Heteroscedastic GPs (Section~\ref{sec:hetgp}) remove the replication requirement by estimating the noise variance jointly with the mean.

\subsection{Quantile Kriging}
\label{sec:qk}
Quantile Kriging targets the conditional output quantiles $Q(\alpha\mid \bm{x})$ directly~\citep{plumlee2014}. Each design point $\bm{x}_i$ receives the same number of replicates, $r_i=r$. The $\ell$th order statistic $y_{(\ell)}(\bm{x}_i)$ serves as the sample quantile $\hQ(\alpha_\ell\mid \bm{x}_i)$ for any $\alpha_\ell\in[(\ell-1)/r,\,\ell/r)$. The probability grid $\alpha_1<\cdots<\alpha_L$ is therefore fixed by the replication, with $L=r$. For each fixed level $\alpha_\ell$, a GP over the physical inputs $\bm{x}$ is fitted to $(\hQ(\alpha_\ell\mid \bm{x}_1),\dots,\hQ(\alpha_\ell\mid \bm{x}_n))^\top$, giving a prediction $a_\ell(\bm{x})$ at new inputs. All levels share one covariance function and nugget, selected by leave-one-out cross-validation over design points and levels. The emulated distribution puts equal mass on the predicted quantiles:
\begin{equation}
\widehat F(y\mid \bm{x})=\frac{1}{L}\sum_{\ell=1}^{L}\mathbf{1}\{a_\ell(\bm{x})\le y\}.
\end{equation}
This is a valid CDF even when the predictions $a_\ell(\bm{x})$ are not increasing in $\ell$, since its quantiles are then the sorted predictions. 

Quantile Kriging suits quantile-based applications and strongly non-Gaussian responses. It assumes no distribution family, can represent skewness and multimodality through the quantile surface, and retains GP smoothing and uncertainty over the quantile process. Its main data requirement is enough replicates to estimate local quantiles accurately. Estimated quantiles are least precise where the response density is low, often in the tails, so extreme probability levels can require much more replication than a mean or variance and can become impractical. Errors are correlated across levels, and the separately fitted quantile surfaces can cross. Probabilities beyond the fitted grid require extrapolation that must be validated separately.

\subsection{Local distribution fitting}

A general two-stage strategy first estimates a conditional distribution independently at each replicated input and then emulates the resulting distributional summaries. Examples include local kernel-density estimation followed by functional-data emulation~\citep{moutoussamy2015}, quantile-function basis emulation for stochastic optimization~\citep{browne2016}, and GLDs fitted locally before sparse-PCE smoothing~\citep{zhu2020repl}.

The main attraction of this family is modularity. 
The local distribution estimator and the surrogate for its parameters can be chosen separately, and the parameters can retain engineering meaning such as location, dispersion, or tail shape. These methods are particularly useful when replication is inexpensive and a few interpretable parameters describe the local response distributions. The two stages can also be checked separately. The local fits should be assessed before their parameters are emulated, and local estimation error should be accounted for in the second stage.

\subsection{Common random numbers and trajectories}
\label{sec:crn}

CRN reuse the same pseudo-random stream across simulator inputs and are a classical variance-reduction technique~\citep{glasserman1992,lecuyer1994}. For emulation, they make observations at different inputs dependent. \citet{chen2012} find that CRN improve slope and gradient estimation in SK but degrade response-surface prediction, so CRN help comparisons between designs without improving prediction at each design.

More fundamentally, paired trajectories observe the cross-input coupling that independent replicates cannot identify (Section~\ref{sec:identif}). \citet{azzi2019} represent stochastic simulator responses as random functions using a Karhunen--Lo\`eve decomposition in electromagnetic dosimetry. \citet{luethen2023trajectory} fit sparse PCEs to trajectory samples, construct an extended Karhunen--Lo\`eve expansion, and model the joint distribution of the retained coefficients. The resulting spectral emulator targets marginals and cross-input covariance as well as new trajectories. Its paired-data requirement distinguishes it from replication-free SPCE fitted to unpaired input--output observations.

\section{Replication-Free Statistical and Spectral Emulation}
\label{sec:replfree}

Replication-free methods do not require repeated runs at identical inputs. They can still use replicates when available, which improves local noise estimation and, for GP models, reduces computation. They share information across inputs through local smoothing or a globally fitted representation of the conditional distribution, so a fixed number of simulator calls can cover more distinct inputs. This section covers statistical and spectral models, including a latent-variable GP. Neural and generative models, which are also replication-free, follow in Section~\ref{sec:neural}.
\subsection{Heteroscedastic Gaussian processes}
\label{sec:hetgp}

Heteroscedastic GP models replace a fixed or plug-in noise variance by a second latent process, often for the log variance~\citep{goldberg1998,kersting2007,lazarogredilla2011}. The influential formulation of \citet{binois2018}, referred to here as hetGP after its software implementation, parameterizes latent noise levels at the unique design locations and estimates them jointly with the GP hyperparameters, allowing repeated observations to be compressed computationally while retaining input-dependent noise~\citep{binois2021}. A plug-in approximation to the conditional response distribution is
\begin{equation}
\hmu_{\bm{x}}=\mathcal N\!\left(\widehat m(\bm{x}),\widehat v(\bm{x})\right),
\end{equation}
where hats distinguish fitted quantities from the true conditional moments. Under a Gaussian observation model and fixed noise and covariance hyperparameters, the predictive distribution for a new simulator response is instead
\begin{equation}
Y_{\mathrm{new}}(\bm{x})\mid\mathcal D
\sim\mathcal N\!\left(\widehat m(\bm{x}),\widehat v(\bm{x})+s_m^2(\bm{x})\right),
\end{equation}
where $s_m^2(\bm{x})$ is the posterior variance of the latent mean. Integrating uncertainty in noise levels or hyperparameters generally yields a mixture rather than a single Gaussian. Algorithm~\ref{alg:hetgp} summarizes the fitting and prediction steps.

\begin{algorithm*}[t]
\caption{Heteroscedastic GP emulation (replicates optional)}
\label{alg:hetgp}
\begin{algorithmic}[1]
\Require Runs $\mathcal D=\{(\bm{x}_i,y_{ij})\}$; mean and noise covariance families
\State At the unique inputs $\bm{x}_1,\ldots,\bm{x}_n$, compute replicate counts $r_i$, means $\bar y_i$, and, where $r_i\ge2$, sample variances $\widehat V_i$
\State Initialize latent log-noise values $\delta_{1:n}$ (e.g., from $\log\widehat V_i$ or a homoscedastic fit)
\Repeat
  \State Smooth $\delta_{1:n}$ through the noise GP to obtain log-noise levels $\lambda_{1:n}$
  \State Evaluate the joint Gaussian log-likelihood of all runs using only the $n$ unique sites, with nugget $e^{\lambda_i}/r_i$ for $\bar y_i$ plus the within-replicate term \Comment{$O(n^3)$, with $n\le N$}
  \State Update mean and noise hyperparameters and $\delta_{1:n}$ by gradient-based optimization
\Until{convergence}
\State At a new input $\bm{x}$: compute $\widehat m(\bm{x})$ and $s_m^2(\bm{x})$ from the mean GP and $\widehat v(\bm{x})=e^{\widehat\lambda(\bm{x})}$ from the noise GP
\State \Return $\hmu_{\bm{x}}=\mathcal N(\widehat m(\bm{x}),\widehat v(\bm{x}))$, or the predictive distribution $\mathcal N(\widehat m(\bm{x}),\widehat v(\bm{x})+s_m^2(\bm{x}))$ for a new run
\end{algorithmic}
\end{algorithm*}

Unlike SK (Section~\ref{sec:repl}), hetGP estimates the noise variance jointly with the mean, so it handles irregular replication patterns or none at all ($r_i=1;i=1,\ldots,N$). Its strengths are a Gaussian predictive distribution in closed form, mature software, and integrated sequential design that decides between new inputs and replicates (Section~\ref{sec:seqdesign}). Replication is optional but useful. Replicates give direct local estimates of the intrinsic variance, which help detect a weak signal in high-noise regions, and they reduce the likelihood cost from $O(N^3)$ to $O(n^3)$~\citep{binois2018,binois2019}. When every run is at a distinct input, $n=N$ and this saving disappears. For large designs, \citet{cole2022} combine local approximate GPs with inducing points and local nugget estimation.

Other variants differ in how the variance model is estimated. An early replication-free scheme is the joint GP of \citet{marrel2012}, which alternates between a mean fit and a variance fit instead of maximizing a joint likelihood. Its variance GP is fitted to raw squared residuals from the mean GP. \citet{kyprioti2021} fit a secondary GP to the sample variances at a replicated subset of inputs, and also examine a replication-free approach that describes the nugget as a low-order polynomial in a few selected predictors. \citet{yi2024} fit the variance to squared deviations about a preliminary mean GP, removing the replication requirement. The structural engineering applications of the last two studies are reviewed in Section~\ref{sec:app-struct}.

The main limitation of this family is the Gaussian assumption on the conditional response distribution, which cannot represent skewness, multiple modes, bounded support, or point masses. Other limitations are the cubic cost in distinct inputs and the usual difficulty of GP modeling in many dimensions. 

\subsection{Latent-variable Gaussian processes}
\label{sec:latentgp}

A latent-variable GP augments the inputs with latent variables, so that $(\bm{x},Z)\mapsto y$, with $Z$ drawn independently for each run from a reference distribution, defines a conditional sampler~\citep{dutordoir2018}. This is a GP instance of the latent-variable form in Eq.~\eqref{eq:normalform}. Because each latent draw passes through a nonlinear GP map, the fitted conditional distribution can be non-Gaussian and can change with $\bm{x}$. Fitting uses variational inference with inducing variables, a smaller set of representative GP values~\citep{titsias2009,dutordoir2018}. The latent draws generate intrinsic stochasticity, and the GP posterior adds uncertainty about the fitted map, which is emulator uncertainty. The predictive distribution also depends on the inducing points and inference quality, so studies should state which uncertainty they report.

Deep GPs compose GP layers to relax stationarity~\citep{damianou2013}. With noise-free hidden mappings and a homoscedastic Gaussian observation model, they describe a nonstationary conditional mean and constant intrinsic variance. Uncertainty about the GP mappings contributes additional emulator uncertainty and can make the posterior predictive distribution non-Gaussian. Noise inside the hidden layers acts as a latent input and leads back to the construction above.

\subsection{Generalized lambda models}
\label{sec:glam}

The GLD provides a flexible family defined through its quantile function. A commonly used parameterization is:
\begin{equation}
Q(\alpha;\lambda)=\lambda_1+\frac{1}{\lambda_2}
\left[
\frac{\alpha^{\lambda_3}-1}{\lambda_3}
-\frac{(1-\alpha)^{\lambda_4}-1}{\lambda_4}
\right],
\label{eq:gld}
\end{equation}
where $\lambda_2>0$ ensures a nondecreasing quantile function. Location and scale are controlled primarily by $\lambda_1$ and $\lambda_2$, while $\lambda_3$ and $\lambda_4$ control shape and tail behavior~\citep{ramberg1974,freimer1988,karian2000}. In the GLaM construction, each parameter is modeled as a smooth function of the simulator inputs, often by sparse PCE:
\begin{equation}
\begin{aligned}
\lambda_k(\bm{x})&\approx\sum_{\mathbf{j}\in\mathcal{J}_k} c_{k,\mathbf{j}}\psi_{\mathbf{j}}(\bm{x}),\quad k=1,3,4,\\
\lambda_2(\bm{x})&\approx\exp\!\left(\sum_{\mathbf{j}\in\mathcal{J}_2}c_{2,\mathbf{j}}\psi_{\mathbf{j}}(\bm{x})\right),
\end{aligned}
\label{eq:glam-pce}
\end{equation}
where $\psi_{\mathbf{j}}$ are orthonormal polynomials indexed by the multi-index $\mathbf{j}$ in a truncation set $\mathcal{J}_k$, and the coefficients are estimated from all simulator runs by maximum conditional likelihood~\citep{zhu2021glam}.

GLaM thus learns distributions without replication by sharing one structured family across the input domain. It represents skewness, varying support, and a broad range of tail shapes through four input-dependent distribution parameters and also supports global sensitivity analysis. A single GLD component cannot reproduce clearly separated modes, and the likelihood is numerically delicate because the admissible support changes with the parameters, which \citet{zhu2021glam} handle by staged initialization and constrained fitting. Sparse PCE also limits input dimensionality, because adaptive basis selection mitigates combinatorial growth but cannot eliminate it~\citep{luethen2021}. GLaM is therefore most attractive when the conditional distribution changes smoothly with $\bm{x}$ and is well described by a four-parameter quantile family.

\subsection{Stochastic polynomial chaos expansions}
\label{sec:spce}

SPCEs replace the fixed parametric distribution of GLaM by an augmented latent-variable construction~\citep{zhu2023spce}. Figure~\ref{fig:architectures}(b,c) shows the different roles of PCE. GLaM approximates the parameters of a quantile family, whereas SPCE approximates a response map jointly in the physical inputs and the emulator auxiliary variable $Z$. A representative form is:
\begin{equation}
\hY(\bm{x})=\sum_{\mathbf{j}\in\mathcal{J}} c_{\mathbf{j}}\psi_{\mathbf{j}}(\bm{x},Z)+\sigma\varepsilon,
\qquad
\varepsilon\sim\mathcal{N}(0,1),
\label{eq:spce}
\end{equation}
where the basis is orthonormal with respect to the joint measure of $(\bm{X},Z)$, and the additive Gaussian term regularizes the induced density. Conditional on $\bm{x}$, integrating over $Z$ gives a continuous mixture distribution,
\begin{equation}
\begin{aligned}
\hf(y\mid \bm{x})&=\int\frac{1}{\sigma}\varphi\!\left(\frac{y-g_\theta(\bm{x},z)}{\sigma}\right)p_Z(z)\,\dd z,\\
g_\theta(\bm{x},z)&=\sum_{\mathbf{j}\in\mathcal{J}}c_{\mathbf{j}}\psi_{\mathbf{j}}(\bm{x},z).
\end{aligned}
\label{eq:spce-density}
\end{equation}
For a fixed smoothing scale $\sigma>0$, the coefficients are fitted by conditional likelihood with numerical quadrature over the latent variable. The scale $\sigma$, the basis, and the latent distribution are chosen by cross-validation, because joint maximization over $\sigma$ can make the likelihood singular as $\sigma\to0$~\citep{zhu2023spce}. Approximating the one-dimensional integral in Eq.~\eqref{eq:spce-density} with $n_q$ quadrature nodes $z_q$ and weights $w_q$ gives the training objective for fixed $\sigma$
\begin{equation}
\max_{c}\ \sum_{i=1}^{N}\log\sum_{q=1}^{n_q}\frac{w_q}{\sigma}\,\varphi\!\left(\frac{y_i-g_\theta(\bm{x}_i,z_q)}{\sigma}\right),
\label{eq:spce-quad}
\end{equation}
so each likelihood evaluation costs $O(Nn_q|\mathcal J|)$. Algorithm~\ref{alg:spce} summarizes the procedure.

\begin{algorithm*}[t]
\caption{SPCE construction}
\label{alg:spce}
\begin{algorithmic}[1]
\Require Runs $\{(\bm{x}_i,y_i)\}_{i=1}^N$ (replication not required); candidate latent densities $p_Z$; candidate truncation sets $\mathcal J$; grid of smoothing scales $\sigma$
\For{each candidate $(p_Z,\mathcal J)$}
  \For{each $\sigma$ in the grid}
    \State Fit coefficients $c$ by maximizing Eq.~\eqref{eq:spce-quad} with $n_q$-point quadrature over $z$
    \State Record the cross-validated log-likelihood on held-out runs
  \EndFor
\EndFor
\State Select $(p_Z,\mathcal J,\sigma)$ with the best cross-validation score; refit $c$ on all runs
\State Density at $\bm{x}$: evaluate Eq.~\eqref{eq:spce-density} by quadrature
\State Sampling at $\bm{x}$: draw $Z\sim p_Z$ and $\varepsilon\sim\mathcal N(0,1)$; \Return $g_\theta(\bm{x},Z)+\sigma\varepsilon$
\end{algorithmic}
\end{algorithm*}

SPCE extends polynomial-chaos approximation to stochastic responses. A nonmonotone latent map can induce multimodal conditional distributions, and the orthogonal expansion supports efficient post-processing and variance-based decompositions involving both physical inputs and intrinsic stochasticity~\citep{zhu2020gsa,zhu2023spce}. \citet{pires2026alspce} combine SPCE with active learning for reliability analysis in AL-SPCE (Section~\ref{sec:tails}).

The flexibility has costs. The latent map is not unique, so interpretation should focus on the induced distribution rather than the latent coordinate. The joint basis in $(\bm{x},Z)$ grows quickly with degree and input dimensionality, and each likelihood evaluation integrates over the latent variable. Gaussian smoothing also gives the fitted distribution full real support, so exact bounds or point masses would require a modified representation.

\begin{table*}[t]
\centering\small
\setlength{\tabcolsep}{5pt}
\renewcommand{\arraystretch}{1.10}
\setlength{\belowcaptionskip}{6pt}
\hyphenpenalty=10000\relax
\caption{Strengths and limitations of statistical and spectral emulators}
\label{tab:stat-summary}
\begin{tabularx}{\linewidth}{@{}L{.72}L{1.14}L{1.14}@{}}
\toprule
\textbf{Method} & \textbf{Strengths} & \textbf{Limitations}\\
\midrule
Heteroscedastic GP & Joint mean--variance fitting, integrated sequential design & Gaussian response at each input, cubic cost in distinct inputs\\
\addlinespace[2pt]
Latent-variable GP & Non-Gaussian responses, posterior uncertainty in the response map & Approximate variational inference, sensitivity to inducing points\\
\addlinespace[2pt]
GLaM & Skewness, varying support, and tail shape through four parameter functions & No clearly separated modes, delicate likelihood with parameter-dependent support\\
\addlinespace[2pt]
SPCE & Multimodal responses, coefficient-based sensitivity indices & Basis growth with input dimension, quadrature in each likelihood evaluation\\
\addlinespace[2pt]
Kernel CDE & Flexible densities without a fixed response family & Bandwidth sensitivity, sparse neighborhoods in high dimensions\\
\addlinespace[2pt]
SLGP & Nonparametric density estimation with posterior uncertainty & Bounded response domain fixed in advance\\
\addlinespace[2pt]
Quantile regression & Direct estimation of selected quantiles & Possible quantile crossing, no full distribution\\
\addlinespace[2pt]
Quantile forest & Whole conditional CDF, noncrossing quantiles & No extrapolation beyond observed responses, no continuous density\\
\addlinespace[2pt]
GAMLSS & Additive predictor for each parameter, discrete and censored families & Shapes and tails restricted by the chosen family\\
\addlinespace[2pt]
Heteroscedastic BART & Interactions and abrupt changes, posterior uncertainty in mean and variance & Gaussian response at each input, posterior sampling cost\\
\bottomrule
\end{tabularx}
\end{table*}

\subsection{Nonparametric conditional densities and quantiles}

These methods estimate conditional densities or quantiles without a fixed parametric response family. Kernel CDE smooths observations in neighborhoods of $\bm{x}$, with a bandwidth that controls how much information nearby inputs share, so exact replication is unnecessary~\citep{hall2004,hayfield2008}. \citet{hall2004} select bandwidths by least-squares cross-validation. Series-based conditional density estimators follow the same principle~\citep{efromovich2010}. The main limitation of kernel CDE is that neighborhoods become sparse as $M$ grows, a phenomenon known as the curse of dimensionality. The spatial logistic GP (SLGP) is a Bayesian nonparametric alternative that places a GP prior on the log-density over a bounded response domain fixed in advance, so that its posterior also describes uncertainty in the fitted density~\citep{gautier2021adaptive,Gautier2026}.

Quantile regression estimates selected $Q(\alpha\mid \bm{x})$ with linear or nonlinear predictors~\citep{koenker1978,koenker2005}, whereas quantile regression forests build a weighted empirical conditional distribution from tree partitions and obtain quantiles from it~\citep{meinshausen2006,cevid2022distributional}. Both learn from nonreplicated data. Quantile regression suits tasks that need only a few quantiles, whereas a forest gives the whole conditional distribution function. Quantiles fitted separately at different levels can cross. Forest quantiles, taken from one conditional distribution, cannot. Because forests reweight observed responses, however, they cannot extrapolate beyond the observed range. \citet{torossian2020} compare quantile emulators on common test cases (Section~\ref{sec:evidence}).

\subsection{Distribution-parameter regression}

Distribution-parameter regression selects a response family and models its parameters as functions of the inputs. In generalized additive models for location, scale, and shape (GAMLSS), each parameter depends on covariates through its own additive predictor, and response families can be continuous, discrete, zero-inflated (containing excess zeros), or censored~\citep{rigby2005,kneib2023}. The assumed response family and the parameter functions shared across inputs allow fitting without replication. GLaM is a structured instance with a GLD family and sparse-PCE predictors. Heteroscedastic BART, based on Bayesian additive regression trees, uses tree ensembles for the mean and variance of a Gaussian response~\citep{pratola2020}, which suits interactions and abrupt changes. Unlike quantile forests, it estimates the parameters of an assumed family rather than a nonparametric conditional distribution.

\subsection{Modeling assumptions}

Replication-free methods gain sample efficiency by letting each run inform global parameter functions, quantile surfaces, or latent maps, on the assumption that the conditional distribution varies with low complexity over the input space. Abrupt regime changes can bias globally smooth models. Partitioning or tree-based predictors help when the data resolve the regimes. 

Without replication, estimation relies on assumptions about the conditional response distribution and its dependence on the inputs. An inappropriate model can attribute variation in the mean to intrinsic stochasticity, or intrinsic stochasticity to variation in the mean. A richer response family is worth its added estimation variance only when diagnostics show that a mean and variance model is insufficient. Table~\ref{tab:stat-summary} summarizes the strengths and limitations of the statistical and spectral models reviewed in this section.

\FloatBarrier

\section{Neural and Generative Emulation}
\label{sec:neural}

Neural stochastic emulators extend familiar surrogate constructions in three ways. First, a network can predict the parameters of a response distribution, just as a GP or PCE can predict its mean and variance. Second, it can transform simple random variables into response samples, allowing the conditional distribution to change more freely with the inputs. Third, it can generate a spatial field or time history through a sequence of denoising or time-integration steps. These constructions serve different prediction targets. Explicit densities and quantiles are useful for scalar uncertainty analysis, while joint samples support analyses of dependent responses and fields. Neural constructions become relevant when the conditional distribution is multimodal, when inputs are high-dimensional (for example detailed ground-motion descriptors), or when the output is a field or trajectory, where GP and spectral emulators become restrictive.

Most neural emulators can use nonreplicated input--output pairs by sharing information across the input domain. Their response family still determines which conditional shapes they can express.
\subsection{Heteroscedastic and mixture density networks}
\label{sec:mdn}

A heteroscedastic neural network (NN) predicts both a conditional mean $m_\theta(\bm{x})$ and variance $s_\theta^2(\bm{x})$ and is usually trained by the Gaussian negative log-likelihood over all $N$ runs~\citep{nix1994},
\begin{equation}
\begin{aligned}
J(\theta)&=\frac12\sum_{i=1}^{N}\left[\log s_\theta^2(\bm{x}_i)+\frac{\bigl(y_i-m_\theta(\bm{x}_i)\bigr)^2}{s_\theta^2(\bm{x}_i)}\right]\\
&\quad+\text{const}.
\end{aligned}
\label{eq:hetnn}
\end{equation}
This is the neural counterpart of modeling the mean and variance with separate surrogate functions. It is useful when input dimensionality or training-set size motivates a shared nonlinear predictor and a Gaussian response adequately describes the quantity of interest. Fitting accuracy depends on balancing the mean and variance estimates, because a large fitted variance reduces the penalty for a mean error in Eq.~\eqref{eq:hetnn}. Modified objectives and staged mean--variance fitting address this interaction~\citep{seitzer2022,skafte2019}.

MDNs model the conditional response as a mixture of simple distributions. Figure~\ref{fig:architectures}(a,d) contrasts the two neural constructions. The heteroscedastic NN uses one location--scale response model, whereas the MDN combines several components with input-dependent selection probabilities. A network predicts the mixture weights, component means, and component variances from the simulator inputs, allowing the probabilities and locations of distinct response regimes to change across the input domain~\citep{bishop1994}. For Gaussian components,
\begin{equation}
\begin{aligned}
\hf(y\mid \bm{x})&=\sum_{k=1}^{K}\pi_k(\bm{x})\,\varphi\!\left(y;m_k(\bm{x}),s_k^2(\bm{x})\right),\\
\sum_{k=1}^{K}\pi_k(\bm{x})&=1,
\end{aligned}
\label{eq:mdn}
\end{equation}
where $\varphi(y;m,s^2)$ denotes the Gaussian density with mean $m$ and variance $s^2$. In the structural engineering example, the mixture can accommodate distinct concentrations of low and high demands without assigning a physical regime to each fitted component. Training minimizes the negative log-likelihood $J(\theta)=-\sum_{i=1}^N\log\hf(y_i\mid \bm{x}_i)$, typically computed with the log-sum-exp form for numerical stability. The fitted mixture provides a density, moments, and inexpensive response samples. Hyperparameter optimization (selecting the component count $K$, regularization, and so on) mitigates overfitting and the collapse of components onto individual observations (Algorithm~\ref{alg:mdn}).

\begin{algorithm*}[t]
\caption{MDN stochastic emulator}
\label{alg:mdn}
\begin{algorithmic}[1]
\Require Runs $\{(\bm{x}_i,y_i)\}_{i=1}^N$ (replication not required); candidate component counts $K$; variance floor $s_{\min}$
\State Split training and validation data by input location (or by trajectory group for coupled runs); standardize inputs and outputs using training-set statistics only
\For{each candidate $K$ and network configuration}
  \State Network outputs logits $a_k(\bm{x})$, means $m_k(\bm{x})$, and raw scales $\rho_k(\bm{x})$; set $\pi_k=\mathrm{softmax}(a)_k$ and $s_k=s_{\min}+\mathrm{softplus}(\rho_k)$
  \State Minimize $-\sum_i\log\hf(y_i\mid \bm{x}_i)$ from Eq.~\eqref{eq:mdn} by mini-batch stochastic gradient descent, with weight or variance regularization
  \State Stop early on the validation negative log-likelihood
\EndFor
\State Select $K$ and hyperparameters by a validation score (log score or CRPS)
\State Optional: train $n_{\mathrm{ens}}$ networks from different initializations or bootstrap samples to estimate emulator uncertainty
\State Sampling at $\bm{x}$: draw $k\sim\mathrm{Categorical}(\pi(\bm{x}))$, then \Return $y\sim\mathcal N(m_k(\bm{x}),s_k^2(\bm{x}))$
\end{algorithmic}
\end{algorithm*}

\citet{peng2025mdn} develop MDNs as emulators of stochastic simulators trained on nonreplicated observations, with variance regularization and hyperparameter optimization. \citet{peng2026seismic} extend them to seismic response distributions. When uncertainty in the fitted distribution is also required, ensembles, bootstrapping, MC dropout, or Bayesian parameter inference provide additional modeling options~\citep{lakshminarayanan2017,gal2016}.

Two recent variants extend the representation. \citet{han2026physics} add component-specific penalties for violations of physical laws to Gaussian or Student's $t$ mixtures, with examples in bifurcation, stochastic differential equations, and atomistic shock dynamics. The mixture density nonlinear manifold decoder (MD-NOMAD) of \citet{thakur2026mdnomad}, demonstrated on stochastic differential equations, conditions on simulator inputs and output locations to predict mixture parameters at each location. Densities and moments at each location are then available without sampling the emulator.

\subsection{Conditional normalizing flows}
\label{sec:flows}

A conditional normalizing flow learns an invertible map between the latent variable $Z$, called the base variable in the flow literature, and the simulator output, as shown in Figure~\ref{fig:architectures}(e):
\begin{equation}
y=T_\theta(\bm{x},z),\qquad z=T_\theta^{-1}(\bm{x},y).
\end{equation}
The inverse map and its Jacobian give an explicit conditional density through the change-of-variables formula:
\begin{equation}
\begin{aligned}
\log\hf(y\mid \bm{x})&=\log p_Z\!\left(T_\theta^{-1}(\bm{x},y)\right)\\
&\quad+\log\left|\det\frac{\partial T_\theta^{-1}(\bm{x},y)}{\partial y}\right|,
\end{aligned}
\label{eq:flow}
\end{equation}
and permit exact conditional maximum-likelihood training for tractable flow architectures~\citep{rezende2015,dinh2017,papamakarios2017,winkler2019,papamakarios2021,jiang2025deep}. The change of variables requires a continuous response, so discrete or mixed responses need another representation. In one dimension, a strictly monotone flow is closely related to estimating a smooth conditional quantile transformation. In several dimensions, monotone triangular maps, which transform one output component at a time, give flows a clear mathematical structure~\citep{marzouk2016,baptista2023}.

For stochastic emulation, flows are useful when both response sampling and density evaluation are needed, for example when reusing a forward surrogate in calibration. The transformation determines their distributional flexibility. \citet{seyedheydari2025} use a conditional affine Gaussian flow for MC radiative-property prediction, while \citet{yang2025} develop a conditional pseudo-reversible normalizing flow  for physical models with additive noise. Its inverse map is learned approximately. For reliability analysis, the base distribution and transformation should be selected and assessed together because both determine the fitted tail behavior.

\subsection{Adversarial and variational generators}

Conditional generative adversarial networks (cGANs) and conditional variational autoencoders (cVAEs) take the latent-variable form $Y=G_\theta(\bm{x},Z)$ directly~\citep{mirza2014,sohn2015}. A cGAN fits a response generator together with a second model, the discriminator $D_\eta(\bm{x},y)$, that distinguishes simulator outputs from generated outputs. Training updates the generator to make its samples harder to tell apart from simulator outputs, through the min--max problem~\citep{goodfellow2014,mirza2014}
\begin{equation}
\begin{gathered}
\min_\theta\max_\eta\ \Bigl\{\E_{(\bm{x},y)\sim\mathcal D}\bigl[\log D_\eta(\bm{x},y)\bigr]\\
+\E_{\bm{x}\sim\mathcal D,\,Z\sim p_Z}\bigl[\log\bigl(1-D_\eta(\bm{x},G_\theta(\bm{x},Z))\bigr)\bigr]\Bigr\},
\end{gathered}
\label{eq:cgan}
\end{equation}
whereas a cVAE uses an auxiliary model $q_\phi(z\mid \bm{x},y)$ during fitting to infer latent values compatible with an observed response. This model is called an encoder. It makes approximate likelihood fitting possible by maximizing the conditional evidence lower bound, with $D_{\mathrm{KL}}$ denoting the Kullback--Leibler divergence~\citep{kingma2014,sohn2015}
\begin{equation}
\begin{aligned}
\log p_\theta(y\mid \bm{x})&\ge\E_{q_\phi(z\mid \bm{x},y)}\bigl[\log p_\theta(y\mid \bm{x},z)\bigr]\\
&\quad-\KL\bigl(q_\phi(z\mid \bm{x},y)\,\big\|\,p(z\mid \bm{x})\bigr).
\end{aligned}
\label{eq:cvae}
\end{equation}
The two constructions fit response distributions differently. Adversarial fitting compares generated and simulator samples through the discriminator. Variational fitting approximates the likelihood through the encoder and a specified conditional response model. Both can generate high-dimensional samples after fitting. Their response distributions can be assessed with the scores and engineering quantities introduced in Section~\ref{sec:scores}.

\citet{yang2019} adapt conditional latent-variable generators to stochastic, high-dimensional, and multifidelity engineering systems. Such generators can produce many response values jointly, which is particularly useful for spatial fields and trajectories. For scalar responses, an explicit mixture or quantile model offers a more direct route to density or quantile evaluation. In a cGAN, fitting quality depends on how well the discriminator detects distributional differences, and adversarial training can be unstable~\citep{li2021mr}. In a cVAE, it depends on how accurately the encoder and response model approximate the likelihood.

\subsection{Distribution-matching generators}
\label{sec:scoregen}

A generator can also be fitted by directly comparing its response samples with observed simulator outputs. MMD measures differences through averaged kernel similarities between samples and has long been used to fit generative models~\citep{gretton2012,li2015,dziugaite2015}. Conditional variants extend the idea to $p(y\mid \bm{x})$~\citep{ren2016,muandet2017}. \citet{thakur2022} apply conditional MMD directly to stochastic-simulator emulation, demonstrating a replication-free neural generator trained from raw input--output pairs. More generally, energy and kernel scores provide proper distributional losses that can be estimated using samples from the generator~\citep{pacchiardi2024}. For the energy score $S_{\mathrm{ES}}(P,y)=\E_P\|Y-y\|-\tfrac12\E_P\|Y-Y'\|$, with $Y,Y'$ independent draws from $P$, training minimizes
\begingroup
\thinmuskip=2mu\relax
\medmuskip=3mu\relax
\thickmuskip=4mu\relax
\begin{equation}
\begin{gathered}
J(\theta)=\sum_{i=1}^{N}\Biggl[\frac1R\sum_{k=1}^{R}\bigl\|G_\theta(\bm{x}_i,z_k)-y_i\bigr\|\\
-\frac{1}{2R(R-1)}\sum_{k\neq l}\bigl\|G_\theta(\bm{x}_i,z_k)-G_\theta(\bm{x}_i,z_l)\bigr\|\Biggr],
\end{gathered}
\label{eq:energy-score}
\end{equation}
\endgroup
with $R\ge2$ latent draws $z_k$ per input, drawn independently from the latent distribution and independently of $y_i$. The bracket is then an unbiased estimate of $S_{\mathrm{ES}}$, which is finite when $\E_P\|Y\|<\infty$. For scalar outputs the energy score coincides with the CRPS in Eq.~\eqref{eq:crps}, so training and validation can use the same criterion. The pairwise term costs $O(R^2)$ per input. \citet{shen2025engression} propose engression, a neural conditional generator trained with the energy score in Eq.~\eqref{eq:energy-score}, and analyze its extrapolation beyond the training support, which relates to the robustness concerns in Section~\ref{sec:validation}. Replacing the distance by a kernel gives the kernel score, which has the same structure. The conditional MMD of \citet{ren2016} instead compares conditional kernel embeddings, which requires kernel matrices over the inputs and a regularized inverse.

These objectives suit emulators that generate response samples. In the energy score, the first term rewards agreement with the observed response, while the second accounts for spread among generated responses. The two terms together assess the whole distribution, not only its mean. Practical choices include the number of generated samples $R$, output scaling, and, for kernel criteria, the kernel and its bandwidth. Tail-focused applications additionally benefit from diagnostics at the relevant thresholds or probability levels. For vector outputs, the energy score is only weakly sensitive to misspecified dependence (Section~\ref{sec:bench}).

\subsection{Diffusion and flow-matching models}
\label{sec:functional}

Diffusion and score-based generative models transform noise into data through a sequence of denoising steps or a learned stochastic differential equation~\citep{ho2020,song2021}. Flow matching replaces iterative stochastic denoising by learning a vector field for a transport ordinary differential equation and can reduce sampling cost~\citep{lipman2023}. In conditional form, a denoising diffusion model corrupts a response as $Y_t=\sqrt{\gamma_t}\,Y+\sqrt{1-\gamma_t}\,\varepsilon$, with $\varepsilon\sim\mathcal N(0,\bm{I})$ and a decreasing schedule $\gamma_t\in(0,1]$, and trains a noise predictor $\varepsilon_\theta$. Flow matching with a linear path $Y_t=(1-t)\,Y_0+t\,Y$, $Y_0\sim\mathcal N(0,\bm{I})$, trains a velocity field $v_\theta$:
\begin{equation}
\begin{aligned}
J_{\mathrm{DM}}(\theta)&=\E_{t,\,(\bm{X},Y),\,\varepsilon}\bigl\|\varepsilon-\varepsilon_\theta(Y_t,t,\bm{X})\bigr\|^2,\\
J_{\mathrm{FM}}(\theta)&=\E_{t,\,(\bm{X},Y),\,Y_0}\bigl\|v_\theta(Y_t,t,\bm{X})-(Y-Y_0)\bigr\|^2.
\end{aligned}
\label{eq:diffusion-fm}
\end{equation}
Here, $(\bm{X},Y)$ follows the training-data distribution, and the Gaussian auxiliary variables are drawn independently of $(\bm{X},Y)$.

Sampling at a new $\bm{x}$ runs the learned reverse process, or integrates $\dd Y_t/\dd t=v_\theta(Y_t,t,\bm{x})$ from $t=0$ to $1$, starting from $Y_0\sim\mathcal N(0,\bm{I})$. Thus, the response map is realized through the sequence of learned updates shown in Figure~\ref{fig:architectures}(f), requiring $n_{\mathrm s}$ sequential network evaluations per sample. These generative methods are particularly relevant when $Y$ is a field or long trajectory.

Direct simulator emulation and probabilistic forecasting are distinct uses. \citet{comlekoglu2025} emulate a stochastic biological simulator directly (Section~\ref{sec:app-bio}), and \citet{couairon2026} adapt a physics foundation model for generative partial differential equation (PDE) emulation. GenCast~\citep{price2025}, by contrast, is a forecasting model trained on weather reanalysis rather than on repeated runs of a specified simulator. For such outputs, spatial correlations, temporal persistence, and extremes are the features of generated samples that matter for engineering analysis.



\begin{table*}[t]
\centering\small
\setlength{\tabcolsep}{5pt}
\renewcommand{\arraystretch}{1.10}
\setlength{\belowcaptionskip}{6pt}
\hyphenpenalty=10000\relax
\caption{Strengths and limitations of neural and generative emulators}
\label{tab:neural-summary}
\begin{tabularx}{\linewidth}{@{}L{.72}L{1.14}L{1.14}@{}}
\toprule
\textbf{Method} & \textbf{Strengths} & \textbf{Limitations}\\
\midrule
Heteroscedastic NN & Joint mean--variance modeling with inexpensive evaluation & Gaussian response at each input, mean errors masked by inflated variance\\
\addlinespace[2pt]
MDN & Multimodal responses with closed-form density and moments & Component-count selection, risk of vanishing component variances\\
\addlinespace[2pt]
Normalizing flow & Exact density and direct sampling from one invertible map & Architecture restricted by invertibility and Jacobian cost\\
\addlinespace[2pt]
cGAN & Sample-based fitting without evaluating a density & Unstable adversarial training, accuracy limited by the discriminator\\
\addlinespace[2pt]
cVAE & Variational fitting without evaluating the marginal likelihood & Approximate inference through the encoder, accuracy limited by the specified response model\\
\addlinespace[2pt]
MMD or energy generator & Direct sample-based fitting without a discriminator & Kernel and bandwidth choice for MMD, weak sensitivity to dependence errors for the energy score\\
\addlinespace[2pt]
Diffusion, flow matching & Flexible joint generation of fields and time histories & $n_{\mathrm s}$ sequential network evaluations per sample\\
\bottomrule
\end{tabularx}
\end{table*}

\subsection{Model complexity and simulation budget}

The simulation budget should guide the complexity of both the response distribution and its dependence on the inputs. Gaussian models, GLaM, and sparse SPCE use specific distributional or polynomial structure to share information across simulator runs. MDNs and other neural constructions offer alternative ways to accommodate changing modes, nonlinear input effects, and dependent high-dimensional outputs. The useful comparison is between fitted models at the available budget, including their tuning cost and accuracy for the engineering quantity of interest. Pilot runs can help identify whether the main modeling demand is changing variance, skewness, distinct response regimes, or dependence among outputs. Table~\ref{tab:neural-summary} summarizes the strengths and limitations of the neural and generative models reviewed in this section.

\FloatBarrier

\section{Comparison and Method Selection}
\label{sec:synthesis}

This section compares the families of Sections~\ref{sec:repl}--\ref{sec:neural} and turns the comparison into method selection.

\subsection{Response representation and model fitting}

The response representation determines which distributions an emulator can express, while the fitting criterion determines how its parameters are fitted. SK predicts the conditional mean while accounting for intrinsic variance estimated from replicates; an additional variance model extends these estimates to new inputs. Heteroscedastic GPs instead fit an input-dependent variance jointly with the mean under a specified observation model, allowing fitting without replication~\citep{ankenman2010,binois2018}. GLaM, SPCE, and MDNs admit conditional-likelihood fitting while representing the response through a parametric quantile family, a latent polynomial map, and a finite mixture, respectively~\citep{zhu2021glam,zhu2023spce,peng2025mdn}. By contrast, a single neural-generator architecture can be trained through adversarial objectives, distribution matching, or proper scores~\citep{mirza2014,ren2016,pacchiardi2024}.

\begin{figure*}[t]
\centering
\includegraphics[width=\textwidth]{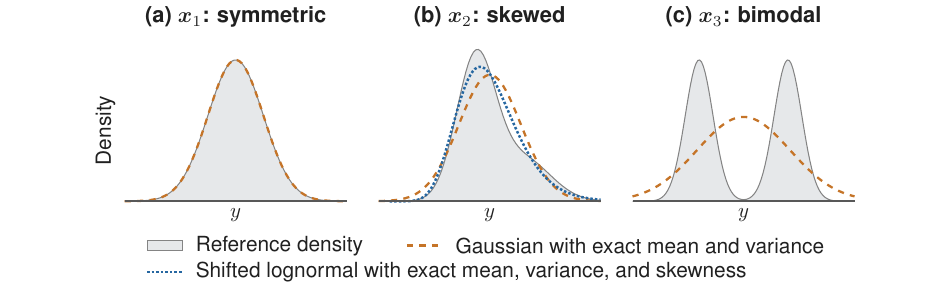}
\caption{Analytical comparison of Gaussian and shifted-lognormal approximations for conditional responses. The shifted lognormal is shown only for the skewed case (b)}
\label{fig:representation}
\end{figure*}

Figure~\ref{fig:architectures} separates the approximation of input dependence from the construction of the response distribution. A flexible parameter map cannot overcome an inappropriate response family. The Gaussian location--scale map in panel (a) cannot reproduce separated modes, however large its mean and variance networks are. Gaussian reference draws can nevertheless produce non-Gaussian responses through mixture selection or a nonlinear transformation, as illustrated in panels (c)--(e). Figure~\ref{fig:representation} shows this limit even with exact conditional moments. In panel (b), a shifted lognormal with the exact mean, variance, and skewness approximates the skewed density better than the Gaussian, but no single-component distribution reproduces the bimodal density in panel (c). The fitted model must also resolve the target quantity, because flexibility alone does not establish tail or quantile accuracy.

\subsection{Replication and design}
\label{sec:budget}

Replication provides direct information about intrinsic stochasticity at a fixed input, at the cost of input-space coverage. Methods based on local variances, quantiles, or densities use that information explicitly, whereas pooled estimators share information across inputs. Partial- and no-replication GP constructions combine the two~\citep{kyprioti2021,yi2024}. Replication-free fitting thus describes a data requirement, while the value of replication remains a design question.

In the structural engineering example, replication at a fixed excitation intensity estimates the conditional demand distribution, while simulations at new intensities reveal how the demand distribution changes. Wind-turbine fatigue studies face the same choice between more sea states and more turbulence seeds per state (Section~\ref{sec:app-wind}). At a fixed budget, allocation depends on the target functional, the conditional response variance, the complexity of input dependence, and the emulator's assumptions. Even for a replication-free model, a small replicated pilot can reveal shape, heteroscedasticity, multimodality, discreteness, and support before the budget is committed, although it says little about rare modes or extreme tails. GP-based sequential design explicitly compares exploration with replication (Section~\ref{sec:seqdesign}). Reliability-oriented enrichment adds the further choice between refining the emulator and refining a sampling proposal (Section~\ref{sec:tails}).

\subsection{Marginal versus joint distributions}
\label{sec:identif}

For structural engineering analysis, individual story-demand distributions support separate fragility calculations, whereas simultaneous story exceedances require their joint distribution. More generally, dependence can concern several output components at one input, responses at different controllable inputs, or values along a spatial or temporal trajectory, and each defines a different prediction target. Correlation emulators~\citep{yi2025multi} and trajectory spectral emulators~\citep{luethen2023trajectory} target such dependence (Sections~\ref{sec:functional-cross} and~\ref{sec:crn}). MD-NOMAD~\citep{thakur2026mdnomad} (Section~\ref{sec:mdn}) instead predicts a distribution at each output location, and accurate distributions at each location do not establish the joint distribution of the field.

\begin{figure*}[t]
\centering
\includegraphics[width=\textwidth]{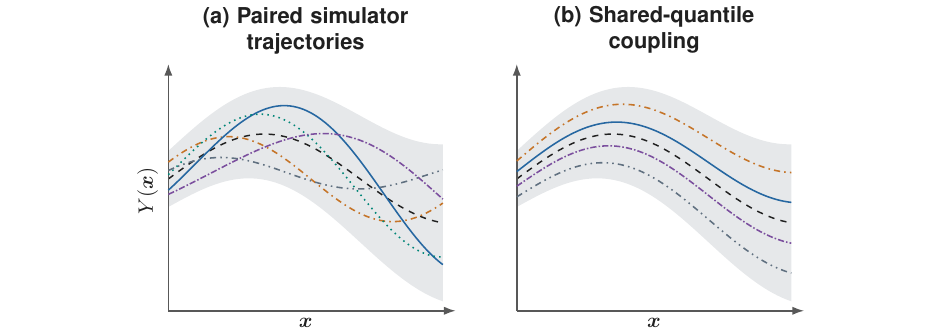}
\caption{Different cross-input dependence with identical Gaussian marginals. Curves with distinct line patterns are sample paths, shaded bands show $m(\bm{x})\pm2s(\bm{x})$, and dashed lines show $m(\bm{x})$}
\label{fig:marginal-joint}
\end{figure*}

Independent input--output pairs or unpaired replicate sets do not identify cross-input dependence. Reusing the same draw $z$ of the auxiliary variable in a construction from Figure~\ref{fig:architectures} while varying $\bm{x}$ imposes a coupling through the fitted map. With scalar quantile functions it produces the comonotone coupling, which in Figure~\ref{fig:marginal-joint} matches every conditional marginal exactly yet yields qualitatively different trajectories. Interpreting the fitted dependence as simulator dependence requires paired realizations (for example from CRN, Section~\ref{sec:crn}), a specified physical coupling, or other joint observations. Validation must then cover the joint features used in the application, such as correlations, increments, or joint extremes.

\subsection{Intrinsic stochasticity versus emulator uncertainty}
\label{sec:uncertainty-distinction}

\begin{figure*}[t]
\centering
\includegraphics[width=\textwidth]{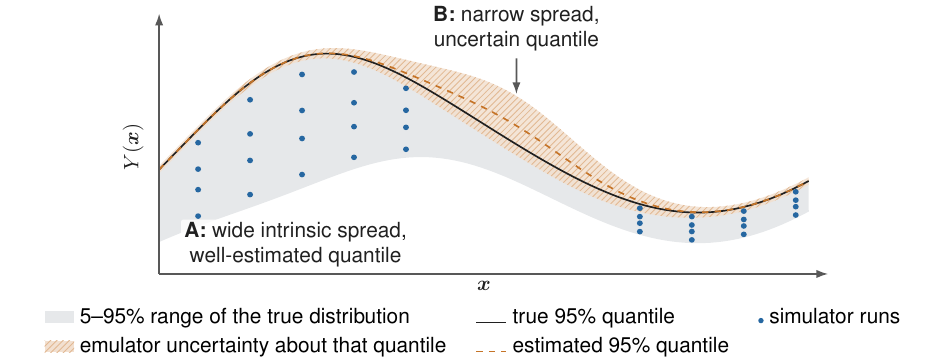}
\caption{Schematic distinction between intrinsic stochasticity (central 90\% response range) and uncertainty in the estimated 95\% quantile. Region A has a wide response range but many runs, so its quantile is well estimated. Region B has a narrow range but no nearby runs, so its quantile is uncertain}
\label{fig:uncertainty}
\end{figure*}

For a fixed fitted model, varying the auxiliary variable in Figure~
ef{fig:architectures} generates the modeled intrinsic response stochasticity. Emulator uncertainty instead concerns the learned quantities or transformations, and hence how well the conditional distribution or a functional of it has been estimated from finite data (Section~\ref{sec:data}). A broad conditional response distribution can be accurately emulated when sufficient data resolve its conditional spread (region A). Conversely, an estimated conditional quantile can remain highly uncertain in a sparsely sampled region even when intrinsic response variance is small (region B). Figure~\ref{fig:uncertainty} illustrates both situations.

GP models quantify uncertainty about the latent function they emulate, which is the mean in SK and heteroscedastic GPs, the quantile surfaces in quantile Kriging, the log-density in SLGP, and the latent map in latent-variable GPs. Fully Bayesian heteroscedastic GPs and heteroscedastic BART also quantify uncertainty in the noise level~\citep{goldberg1998,pratola2020}, whereas hetGP uses a plug-in noise estimate~\citep{binois2018}. Other likelihood-based and neural emulators need an explicit treatment of parameter uncertainty, through Bayesian inference, bootstrap refitting, or asymptotic approximations. AL-SPCE, for example, derives local indicators from the asymptotic covariance of its coefficients~\citep{pires2026alspce}. None of these constructions captures error from a misspecified response family, and ensemble members that share a limitation can agree while all being wrong. The two kinds of uncertainty also need different checks. Predictive calibration concerns the distribution at unseen inputs, whereas coverage of estimated functionals over repeated training experiments concerns emulator uncertainty (Section~\ref{sec:validation}).

\subsection{Computational cost}
\label{sec:cost}

The cost of an emulator comprises fitting, tuning, prediction or sampling, and, in sequential designs, selection of new runs. Table~\ref{tab:cost} identifies the main bottlenecks. Three families differ most. GP-based emulators are cubic in the number of distinct inputs, so replicate compression from $N$ to $n$ is a computational as well as a statistical argument for replication~\citep{binois2018}. Local or inducing-point approximations extend them to larger designs~\citep{cole2022,titsias2009}. Spectral emulators are cheap to evaluate, but an untruncated total-degree basis has $\binom{M+p}{p}$ terms for $M$ inputs and degree $p$. Including the scalar latent variable in SPCE increases this count to $\binom{M+1+p}{p}$, before basis selection or truncation, and each SPCE likelihood evaluation also requires quadrature over that variable. Neural emulators offset a large training cost by cheap predictions, except that diffusion and flow-matching samplers need $n_{\mathrm s}$ sequential network evaluations per draw, typically tens to hundreds for diffusion and fewer for flow matching. Tuning adds to all of these costs. It covers covariance and noise hyperparameters for GP models, basis and initialization for GLaM, latent density and $\sigma$ for SPCE, bandwidth or leaf size for nonparametric methods, and architecture or learning rate for neural models, among others.

\begin{table*}[t]
\centering\small
\setlength{\tabcolsep}{5pt}
\renewcommand{\arraystretch}{1.10}
\setlength{\belowcaptionskip}{6pt}
\hyphenpenalty=10000\relax
\caption{Main computational bottlenecks}
\label{tab:cost}
\begin{tabularx}{\linewidth}{@{}L{0.90}L{1.05}L{1.05}@{}}
\toprule
\textbf{Family} & \textbf{Fitting cost driver} & \textbf{Prediction cost driver}\\
\midrule
Dense GP & Factorization in $n$ inputs & Posterior variance\\
\addlinespace[2pt]
GLaM, SPCE & Basis size, inversion or quadrature & Basis evaluation\\
\addlinespace[2pt]
Kernel CDE, forests & Bandwidth search, tree building & Neighbors or tree traversal\\
\addlinespace[2pt]
NN & Network training and tuning & One network evaluation\\
\addlinespace[2pt]
Diffusion, flow matching & Network training and tuning & $n_{\mathrm s}$ evaluations per draw\\
\bottomrule
\end{tabularx}
\end{table*}
These costs must be weighed against the cost of simulator runs. When a run takes hours, emulator fitting is usually negligible and the design budget $N$ dominates. When runs take seconds, tuning and look-ahead design criteria can exceed the simulation savings, and a large replicated design with a simple emulator may be most efficient. Comparisons should report total wall-clock and hardware cost alongside simulator calls (Section~\ref{sec:reporting}).

\subsection{Method selection}
\label{sec:selection}

\begin{figure*}[t]
\centering
\includegraphics[width=\textwidth]{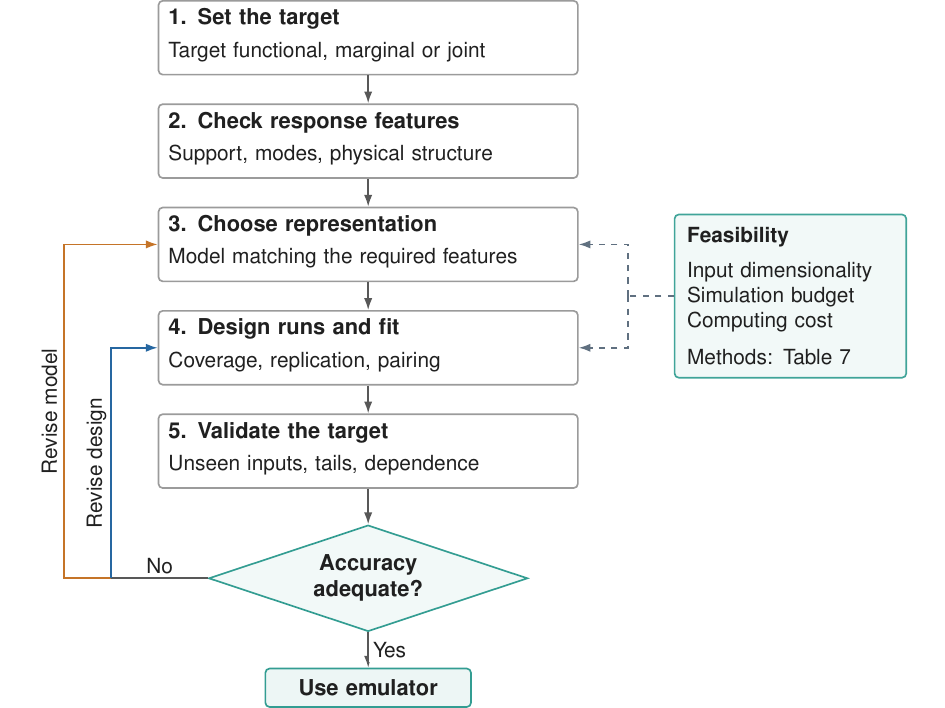}
\caption{Selection and validation of a stochastic emulator}
\label{fig:selection}
\end{figure*}

A practical selection procedure has five steps:
\begin{enumerate}[label=(\roman*),leftmargin=2.5em]
\item Specify whether the analysis needs moments, selected quantiles, density evaluation, or response samples, and whether marginal or joint predictions are required.
\item Identify response support, discreteness, multimodality, and available physical structure. Use pilot simulations where informative.
\item Select a representation that can express these features and can be fitted and evaluated within the available data and computational budgets.
\item Choose the replication, pairing, and sequential-design protocol together with a fitting criterion aligned with the target.
\item Validate at unseen inputs using distributional diagnostics and the functional used in the application, including dependence or tail checks when required.
\end{enumerate}
The prediction target defines a set of candidate approaches. The final choice also depends on input dimensionality, simulation budget, response complexity, available replication or pairing, and the computational cost of fitting and prediction. Table~\ref{tab:selection} lists representative choices, which overlap across targets: full-distribution models also provide moments and quantiles where these exist. Density evaluation, quantile inversion, and response sampling can have different costs; SPCE uses quadrature for its density, while GLaM samples directly through its quantile function. Figure~\ref{fig:selection} summarizes this selection process. The resulting shortlist should be compared at the available simulation budget, using the quantities of interest and computational costs required by the intended analysis.

\begin{table*}[t]
\centering\small
\setlength{\tabcolsep}{5pt}
\renewcommand{\arraystretch}{1.10}
\setlength{\belowcaptionskip}{6pt}
\hyphenpenalty=10000\relax
\caption{Method selection by target}
\label{tab:selection}
\begin{tabularx}{\linewidth}{@{}l@{\hspace{2em}}Y@{}}
\toprule
\textbf{Target or requirement} & \textbf{Representative choices}\\
\midrule
\multicolumn{2}{@{}l}{\textbf{Prediction target}}\\
\addlinespace[2pt]
Mean and variance & SK with auxiliary variance model, heteroscedastic GP, heteroscedastic NN~\citep{ankenman2010,binois2018,nix1994}\\
\addlinespace[2pt]
Selected quantiles & Quantile regression, quantile Kriging~\citep{koenker2005,plumlee2014}\\
\addlinespace[2pt]
Full conditional distribution & GLaM, SPCE, MDN, normalizing flow~\citep{zhu2021glam,zhu2023spce,peng2025mdn,winkler2019}\\
\addlinespace[2pt]
Skewed or bounded response & GLaM, GAMLSS~\citep{zhu2021glam,rigby2005}\\
\addlinespace[2pt]
Multimodal response & MDN, SPCE~\citep{peng2025mdn,zhu2023spce}\\
\addlinespace[2pt]
Joint responses & Correlation models, trajectory spectral, conditional generators~\citep{yi2025multi,luethen2023trajectory,yang2019}\\
\addlinespace[2pt]
Small failure probability & AL-SPCE, MDN importance sampling~\citep{pires2026alspce,peng2026sis}\\
\midrule
\multicolumn{2}{@{}l}{\textbf{Additional requirement}}\\
\addlinespace[2pt]
Multiple fidelities & Multifidelity GP, multifidelity GLaM~\citep{baker2020,giannoukou2026}\\
\addlinespace[2pt]
Emulator uncertainty & Bayesian models, asymptotic estimates~\citep{ng2012,pires2026alspce}\\
\bottomrule
\end{tabularx}
\end{table*}

\subsection{Reported comparisons}
\label{sec:evidence}

Few studies compare methods on common cases and budgets, and most application papers demonstrate a single method. Published comparisons inform three practical choices, namely how strongly to constrain the response family, whether replication improves the use of a fixed budget, and whether to fit a complete distribution or a selected response quantity.

\emph{Response shape and representation.} \citet{zhu2021glam} generally found GLaM more accurate than kernel CDE. In their five-input example, the two methods had similar mean errors at 250 runs, with a larger spread for GLaM. From 500 runs onward, GLaM achieved lower mean and median errors. On their stochastic susceptible--infected--recovered (SIR) example, kernel CDE needed about seven times as many runs to reach comparable accuracy. \citet{zhu2023spce} likewise found SPCE and GLaM more accurate than kernel CDE on an SIR model. On a bimodal example, SPCE improved on GLaM because its latent polynomial map could represent the separated modes. These comparisons support GLaM and sparse SPCE when their assumptions suit the conditional response distributions, and show the importance of sufficient model flexibility when distinct modes must be resolved.

\emph{Data allocation and fitting.} Homogeneous replication did not improve GLaM at a fixed total budget in the study of \citet{zhu2021glam}, illustrating the value of covering more inputs when distribution parameters are estimated jointly across the domain. \citet{yi2024} observed the same for heteroscedastic GPs. For neural mixture models, \citet{peng2025mdn} report accurate stochastic emulation in examples with 200 and 1,600--3,200 nonreplicated training samples. For models based on local replicate statistics, allocation should instead account for the precision needed in those statistics (Section~\ref{sec:budget}).

\emph{The quantity being predicted.} Among six quantile emulators, including neural networks and quantile Kriging, \citet{torossian2020} found that relative performance changed with training size, input dimensionality, signal-to-noise ratio, and quantile level. Candidate models should therefore be compared at the probability levels used in the analysis. For structural engineering applications, an emulator selected for mean demand and one selected for an upper demand quantile may differ. For wind-turbine damage-equivalent loads, MDNs and homoscedastic GP regression gave similar means, but only the MDNs reproduced the 5\% and 95\% quantiles~\citep{singh2024mdn}. 

\section{Simulation Design and Uncertainty Analysis}
\label{sec:crosscutting}

Simulation design determines what an emulator can learn, and the subsequent uncertainty analysis determines which predictions are useful. This section explains how to allocate runs, handle high-dimensional inputs and multiple fidelities, and use stochastic surrogates for reliability, sensitivity analysis, and calibration. 

\subsection{Sequential design}
\label{sec:seqdesign}

Sequential design allocates additional simulations using information from the current emulator. For noisy GP models, \citet{binois2019} derive integrated mean-squared-prediction-error criteria that decide whether the next simulator call should be spent at a new input or on a replicate of an existing one. Related criteria address contour and level-set estimation~\citep{lyu2021}, ranking of response surfaces~\citep{hu2017}, and optimization under noisy evaluations~\citep{picheny2013,picheny2014,frazier2018,letham2019}. These methods show why a fixed replication ratio is rarely optimal, because intrinsic variance, response-surface curvature, and decision relevance all vary across the input domain. \citet{jalali2017} compare Kriging-based simulation-optimization algorithms under heterogeneous noise. Adaptive Kriging for quantile-based robust design targets a risk functional rather than a mean~\citep{moustapha2016}. \citet{vanmierlo2023} combine noise-aware GP surrogates with robust design of crash simulators under lack-of-knowledge uncertainty, and \citet{kim2024opt} extend active learning to structural design with first-passage probability constraints. For reliability-based design optimization, \citet{moustapha2026rbdo} treat the uncertain inputs as a source of intrinsic stochasticity conditional on the design variables. Their GLaM or SPCE emulators map the design variables directly to the reliability constraints and so remove the nested reliability loop. Decoupled formulations, which separate the reliability analysis from the optimization, avoid the same nested loop under uncertain loads~\citep{faes2020rbdo}. 

\citet{gautier2021adaptive} develop goal-oriented adaptive sampling using SLGP models of conditional response distributions. More generally, a sequential design criterion for distributional emulation can aim at (i) the error across the whole conditional distribution, measured by a proper score or distance, (ii) the uncertainty in a selected quantity such as a quantile or failure probability, or (iii) the quality of a decision, measured by expected regret. Each requires an estimate of the benefit of another simulator call, including the option of replication, and look-ahead calculations add fitting and optimization costs that matter when the simulator is cheap. 

\subsection{High-dimensional inputs}
\label{sec:inputdimension}

High input dimensionality increases the coverage needed to learn an input-dependent distribution. Neural parameterizations such as MDNs scale to many inputs~\citep{peng2025mdn}, although predictive adequacy still depends on the training design and the complexity of the conditional distribution. Dimension reduction offers a complementary route. \citet{kim2026drsm} reduce an augmented input--output representation of a deterministic model with uncertain inputs and extract a stochastic surrogate from the reduced space, so its stochasticity represents discarded inputs of the deterministic solver. \citet{kim2025seismic} apply this idea to ground-motion inputs to predict correlated structural engineering outputs. Emulators more generally absorb high-dimensional wind or ground-motion excitation into the conditional response distribution given a few explicit parameters~\citep{kim2023wind,gidaris2015}, so the retained stochasticity depends on which variables are made explicit (Section~\ref{sec:data}). In either setting, the reduced representation must preserve the quantities of interest, including tails when reliability is the target.

\subsection{Multifidelity simulation}
\label{sec:multifidelity}

Simulation hierarchies arise through mesh resolution, time-step size, particle count, or simplified physics. Autoregressive co-Kriging and nonlinear multifidelity models provide established constructions for relating deterministic responses across fidelities~\citep{kennedy2000,legratiet2014,perdikaris2017}. \citet{peherstorfer2018} review the broader computational framework. Multilevel MC estimates expectations through coupled differences between successive levels~\citep{giles2015}, whereas multifidelity MC can use low-fidelity models as control variates~\citep{peherstorfer2018,jung2024adaptive}. These estimators offer an allocation principle, although estimating an expectation and learning a reusable conditional distribution are different tasks.

For stochastic emulation, fidelity changes can affect dispersion, tails, and dependence as well as the mean. \citet{baker2020} use a cheap deterministic approximation to improve emulation of an expensive stochastic model, \citet{giannoukou2026} extend GLaM to combine low- and high-fidelity stochastic simulators, and \citet{yang2019} include multifidelity data in a conditional deep generative surrogate. Linked quantile representations and maps that transform the low-fidelity response distribution into the high-fidelity one are further options. Their suitability depends on the observed relation between fidelities, which paired realizations can reveal. When particle count defines the fidelity levels, MC estimation noise must also be separated from physical stochasticity (Section~\ref{sec:app-em}).

\subsection{Input-model uncertainty}
\label{sec:inputuncertainty}

Input-model uncertainty arises when arrival processes, load distributions, or material variability are estimated from finite observations. Simulation studies have developed methods for propagating this uncertainty and separating it from simulation estimation error~\citep{zouaoui2003,barton2014,xie2014}. \citet{corlu2020} review the associated input-modeling literature. When data are too scarce to fix a single input distribution, interval and imprecise-probability models such as probability boxes bound the resulting response quantities instead~\citep{faes2020acme,faes2021pbox}. A stochastic emulator can reduce the cost of propagation by predicting responses across candidate input models, provided its design covers the resulting parameter range. The analysis then has three layers, namely response dispersion from input aleatory uncertainty and intrinsic stochasticity under a fixed input model, uncertainty about that model (addressed by resampling or posterior draws of its parameters), and emulator error (addressed by further simulator runs). Keeping them separate shows whether more field data or more simulations would most improve the final estimate.

\subsection{Multivariate and mixed responses}
\label{sec:functional-cross}

Joint response modeling requires both marginal distributions and dependence. Copulas separate the two~\citep{sklar1959}. Transport maps, which transform a simple reference distribution into the target, represent multivariate distributions~\citep{marzouk2016,baptista2023}, and vine copulas also handle dependent uncertain inputs~\citep{torre2019}. Where the dependence lies (among uncertain inputs, among output components, or across inputs and trajectories) determines the data and model required.

For output components at a fixed input, \citet{yi2025multi} emulate input-dependent correlation matrices with GPs, corrected to remain positive definite, and combine them with marginal emulators. \citet{choi2026} parameterize a GP surrogate with neural networks that predict the mean, standard deviation, and correlation of outputs to estimate aggregated regional seismic losses. Functional representations instead describe a field or time history through basis coefficients~\citep{higdon2008,luethen2023trajectory}, and dependence among the coefficients must be preserved to generate realistic trajectories. Probabilistic neural operators have also been used for stochastic seismic response trajectories~\citep{kim2026pno}. 

Counts, point masses, and censoring, which occur in queueing, epidemic, and damage models, raise a separate representation issue. Distributional regression provides suitable response families and likelihoods~\citep{rigby2005,kneib2023}, and the support and observation mechanism should be chosen before a flexible parameterization, since a continuous density cannot place positive probability on a single value.

\subsection{Reliability analysis}
\label{sec:tails}

In structural engineering and risk analysis, fragility describes the probability of exceeding a demand threshold conditioned on the specified inputs. Reliability analysis distinguishes this conditional exceedance probability from the probability integrated over uncertain inputs. For a threshold $y^\star$ and input density $p_{\bm{X}}$, these quantities are
\begin{equation}
\begin{aligned}
p_f(\bm{x})&=\Prob\!\left[Y(\bm{x})>y^\star\right],\\
P_f&=\int p_f(\bm{x})p_{\bm{X}}(\bm{x})\,\mathrm{d}\bm{x}.
\end{aligned}
\end{equation}
Errors in tail shape affect $p_f(\bm{x})$, and their effect on $P_f$ also depends on input probability. Direct MC needs about $10^{k+2}$ runs for a 10\% relative standard error when $P_f\approx10^{-k}$. For deterministic limit states, active-learning reliability methods~\citep{echard2011,bect2012,moustapha2022}, importance sampling~\citep{dubourg2013}, and subset simulation~\citep{papaioannou2015} reduce this cost.

For stochastic responses, the conditional failure probability $p_f(\bm{x})$ replaces a deterministic failure indicator as the prediction target. \citet{pires2025} formalize reliability analysis for such nondeterministic limit states with GLaM and SPCE emulators, and \citet{kim2023wind} estimate first-passage probabilities under stochastic wind with an actively trained heteroscedastic GP. Two mechanisms can be distinguished (Algorithm~\ref{alg:reliability}). \emph{Emulator enrichment}, as in AL-SPCE~\citep{pires2026alspce}, adds runs where $\widehat p_f(\bm{x})$ is uncertain and $p_{\bm{X}}(\bm{x})$ is large, then integrates $\widehat p_f$ over $p_{\bm{X}}$. Its accuracy is limited by the emulator error in $\widehat p_f$. \emph{Importance sampling} keeps the simulator in the estimator and uses the emulator only to build a proposal $q$~\citep{peng2026sis}:
\begin{equation}
\begin{aligned}
\widehat P_f&=\frac{1}{N_{\mathrm{IS}}}\sum_{k=1}^{N_{\mathrm{IS}}}\ind\{\Ms(\bm{x}_k,\omega_k)>y^\star\}\,\frac{p_{\bm{X}}(\bm{x}_k)}{q(\bm{x}_k)},\\
&\hspace{5em}\bm{x}_k\sim q,
\end{aligned}
\label{eq:stoch-is}
\end{equation}
which is unbiased provided that $q(\bm{x})>0$ wherever $p_f(\bm{x})\,p_{\bm{X}}(\bm{x})>0$. Because each input is simulated once with a fresh realization of the simulator's internal variables, the variance-optimal proposal is $q^\star\propto\sqrt{p_f}\,p_{\bm{X}}$~\citep{choe2015}. 

\begin{algorithm*}[t]
\caption{Emulator-assisted reliability estimation}
\label{alg:reliability}
\begin{algorithmic}[1]
\Require Initial runs; emulator; input density $p_{\bm{X}}$; threshold $y^\star$; enrichment budget; final sample size $N_{\mathrm{IS}}$
\State Fit the emulator and compute $\widehat p_f(\bm{x})=\widehat\Prob[Y(\bm{x})>y^\star]$
\Statex \textbf{Option A: emulator enrichment}
\Repeat
  \State Run the simulator where the uncertainty in $\widehat p_f(\bm{x})$, weighted by $p_{\bm{X}}(\bm{x})$, is largest; refit
\Until{the prescribed enrichment budget is exhausted}
\State \Return $\widehat P_f=\int\widehat p_f(\bm{x})\,p_{\bm{X}}(\bm{x})\,\dd \bm{x}$
\Statex \textbf{Option B: importance sampling}
\For{each of a fixed number of adaptation stages}
  \State Fit a normalized density $q$ close to $\sqrt{\widehat p_f}\,p_{\bm{X}}$
  \State Simulate at draws from $q$ and refit
\EndFor
\State Simulate once at each of $N_{\mathrm{IS}}$ fresh draws from the final $q$; \Return $\widehat P_f$ from Eq.~\eqref{eq:stoch-is}
\end{algorithmic}
\end{algorithm*}

\subsection{Sensitivity analysis}
\label{sec:sensitivity}

Sensitivity analysis begins by specifying the response feature and the input distribution. With $m(\bm{X})=\E[Y\mid \bm{X}]$ and $v(\bm{X})=\Var[Y\mid \bm{X}]$, the total-variance identity gives
\begin{equation}
\Var[Y]=\Var_{\bm{X}}\!\left[m(\bm{X})\right]+\E_{\bm{X}}\!\left[v(\bm{X})\right].
\end{equation}
The first term describes the variation of the conditional mean across inputs. The second is the mean conditional variance arising from intrinsic stochasticity. An input can affect either term and can change tails without substantially changing the mean.

Joint mean--dispersion surrogate models analyze both effects~\citep{marrel2012}. Building on polynomial chaos sensitivity analysis~\citep{sudret2008}, \citet{hart2017} develop generalized Sobol' indices for stochastic models. \citet{zhu2020gsa} group existing generalizations of Sobol' indices into three classes and estimate several stochastic sensitivity measures with GLaM. Their subsequent work derives coefficient-based expressions for Sobol' indices using SPCE~\citep{zhu2023spce}. \citet{lemaitre2015} attribute intrinsic stochasticity to individual reaction channels of stochastic chemical simulations. \citet{azzi2020} define entropy-based indices on the whole response distribution, and dependence measures go beyond variance decomposition~\citep{daveiga2015}. Estimating such indices raises its own explore-or-replicate question~\citep{mazo2021}, and functional uncertain inputs require dedicated treatment~\citep{iooss2009,nanty2016}. Indices for $m(\bm{x})$, a quantile, or $p_f(\bm{x})$ answer different questions, and indices that treat the latent variable $Z$ as an extra input depend on how $Z$ relates to the simulator's internal variables $\bm{\Xi}$. Studies should therefore report the target, dependence assumptions, and normalization.

\subsection{Calibration and simulation-based inference}
\label{sec:sbi}

A tractable emulator density $\hf(y\mid \bm{x})$ approximates the simulator likelihood, although calibration against observed data also needs an observation model. Stochastic epidemic models have been calibrated with quantile-based emulators, and mean and variance emulators have been used for history matching, which rules out parameter regions that are implausible given the observations (Section~\ref{sec:app-epi}). \citet{pratola2018calib} develop Bayesian calibration for multistate stochastic simulators, and \citet{surer2026} proposes batch sequential calibration designs that choose between replicating and exploring parameter settings. Simulation-based inference and approximate Bayesian computation provide inverse analysis when the likelihood is unavailable~\citep{cranmer2020,sisson2018,wilkinson2014accelerating}.

A forward emulator can be fitted once and reused for inference. The closest analog in simulation-based inference is sequential neural likelihood estimation, which trains a conditional normalizing flow as a forward emulator of $p(y\mid\bm{x})$ and refines it near the posterior~\citep{papamakarios2019snl}. Sequential neural posterior estimation instead learns the posterior directly and concentrates simulations on parameters consistent with the observed data~\citep{papamakarios2016,greenberg2019}, with implementations in the \texttt{sbi} toolkit~\citep{tejerocantero2020}. Simulator likelihood ratios or scores can add training information~\citep{brehmer2020}. Finally, calibration must separate parameter learning from compensation for model inadequacy~\citep{kennedy2001,tuo2016}. Observation noise, intrinsic stochasticity, and emulator uncertainty enter differently, and posterior concentration alone does not show that the learned conditional distribution is accurate.

\subsection{Software}
\label{sec:software}

Software support ranges from dedicated stochastic emulators to general modeling and design libraries (Table~\ref{tab:software}). \texttt{hetGP} integrates heteroscedastic GP fitting with sequential exploration and replication~\citep{binois2021}, and \texttt{quantkriging} implements quantile Kriging~\citep{quinlan2020pkg}. UQLab provides an integrated UQ environment~\citep{marelli2014} with modules for deterministic and stochastic emulation, including GLaM~\citep{UQdoc_30_120} and SPCE~\citep{UQdoc_30_121}, alongside reliability and sensitivity tools. Python access is provided through \href{https://uqpylab.uq-cloud.io/}{UQ[py]Lab/UQCloud}. For engineering workflows, the Natural Hazards Engineering Research Infrastructure (NHERI) SimCenter quoFEM application offers GP surrogates with a heteroscedastic noise option and user-specified replication at selected samples, integrated with finite-element analysis and uncertainty propagation~\citep{mckenna2024quofem}. General GP, Bayesian optimization, and probabilistic-programming libraries offer components for more specialized workflows. For noisy optimization, DiceOptim implements Kriging-based methods in a common framework~\citep{picheny2014}, and DiceKriging has been used to benchmark acquisition criteria~\citep{picheny2013,picheny2013bench}. Package versions and module availability belong in a reproducible specification, together with the items listed in Section~\ref{sec:reporting}.

\begin{table*}[t]
\centering\small
\setlength{\tabcolsep}{5pt}
\renewcommand{\arraystretch}{1.10}
\setlength{\belowcaptionskip}{6pt}
\hyphenpenalty=10000\relax
\caption{Representative software}
\label{tab:software}
\begin{tabularx}{\linewidth}{@{}L{1.05}L{0.68}L{1.27}@{}}
\toprule
\textbf{Software} & \textbf{Language} & \textbf{Main role}\\
\midrule
\multicolumn{3}{@{}l}{\textbf{Stochastic emulation}}\\
\addlinespace[2pt]
hetGP, quantkriging~\citep{binois2021,quinlan2020pkg} & R & GP, quantile Kriging\\
\addlinespace[2pt]
UQLab~\citep{marelli2014,UQdoc_30_120,UQdoc_30_121} & MATLAB; Python client & GP, GLaM, SPCE, reliability, sensitivity\\
\addlinespace[2pt]
quoFEM~\citep{mckenna2024quofem} & C++/Python & Engineering GP emulation and UQ\\
\midrule
\multicolumn{3}{@{}l}{\textbf{General components}}\\
\addlinespace[2pt]
DiceKriging, DiceOptim, \mbox{tgp~\citep{roustant2012,gramacy2007}} & R & Kriging, optimization, treed GPs\\
\addlinespace[2pt]
GPflow, BoTorch~\citep{matthews2017,balandat2020} & Python & GP models and sequential design\\
\addlinespace[2pt]
sbi~\citep{tejerocantero2020} & Python & Neural simulation-based inference\\
\addlinespace[2pt]
Pyro, PyMC3~\citep{bingham2019,salvatier2016} & Python & Custom Bayesian models\\
\bottomrule
\end{tabularx}
\end{table*}

\section{Applications in Engineering and Computational Science}
\label{sec:applications}

The source of stochasticity and the engineering objective shape the required emulator. A distribution of waiting times, a seismic fragility curve, and an ensemble of biological configurations need different representations and validation quantities. Table~\ref{tab:applications} summarizes representative applications.

\begin{table*}[t]
\centering\small
\setlength{\tabcolsep}{5pt}
\renewcommand{\arraystretch}{1.10}
\setlength{\belowcaptionskip}{6pt}
\hyphenpenalty=10000\relax
\caption{Representative applications (Section~\ref{sec:applications})}
\label{tab:applications}
\begin{tabularx}{\linewidth}{@{}L{0.90}L{0.98}L{1.12}@{}}
\toprule
\textbf{Domain} & \textbf{Target} & \textbf{Example methods}\\
\midrule
Operations & Mean delay or cost & SK~\citep{ankenman2010}\\
\addlinespace[2pt]
Epidemiology & Infection trajectories & Quantile and variance \mbox{GPs~\citep{fadikar2018,andrianakis2017}}\\
\addlinespace[2pt]
Structural engineering & Demand distribution & GP, SPCE, MDN~\citep{yi2024,zhu2023seismic,peng2026seismic}\\
\addlinespace[2pt]
Wind energy & Fatigue and extreme loads & GP, MDN, SPCE~\citep{wilkie2021gpr,singh2024mdn,pires2025}\\
\addlinespace[2pt]
Electromagnetics, optics & Exposure, optical response & Karhunen--Lo\`eve expansion, flow~\citep{azzi2019,seyedheydari2025}\\
\addlinespace[2pt]
Finance, maintenance & Risk and net present value & SK, quantile GP~\citep{chen2016var,browne2016}\\
\addlinespace[2pt]
Biology, physics & Spatial configurations & Diffusion, mixtures~\citep{comlekoglu2025,han2026physics}\\
\bottomrule
\end{tabularx}
\end{table*}

\subsection{Operations and logistics}

Discrete-event simulation represents random arrivals, processing times, routing, and equipment failures in operational systems~\citep{nelson2013,law2015}. SK provides a direct framework for learning mean performance from noisy simulation responses~\citep{ankenman2010}, within the broader design and analysis of simulation experiments reviewed by \citet{kleijnen2015}. Typical objectives are expected throughput, delay, or cost and the comparison of operating policies. Distributional targets arise when service guarantees depend on a delay quantile or the probability of exceeding a capacity limit, which mean performance does not determine for asymmetric response distributions. The random-number design also matters when comparing policies. CRN sharpen paired comparisons but need not improve prediction of each response separately (Section~\ref{sec:crn}), and \citet{hu2017} develop sequential design for ranking response surfaces.

\subsection{Epidemic models}
\label{sec:app-epi}

Stochastic epidemic models produce markedly different realizations at fixed parameters, for example early extinction versus sustained transmission, so distributional summaries describe outbreak severity better than means. \citet{fadikar2018} combine quantile-based GP emulation with a basis representation of infection-count trajectories to calibrate an agent-based Ebola model, and \citet{andrianakis2017} emulate the mean and variance of an agent-based human immunodeficiency virus (HIV) model to rule out implausible parameters by history matching. Epidemic models also serve as test cases for sensitivity analysis~\citep{zhu2020gsa} and for reliability estimation with AL-SPCE~\citep{pires2026alspce}. For intervention analysis, the relevant response may be peak incidence, cumulative infections, or timing, and uncertainty about epidemiological parameters remains distinct from intrinsic stochasticity at fixed parameters.

\subsection{Structural and earthquake engineering}
\label{sec:app-struct}

Structural analysis under uncertain material properties and excitation is a long-standing application of stochastic modeling~\citep{ghanem1991}. Which uncertainties are modeled explicitly and which contribute to intrinsic stochasticity is a modeling choice~\citep{derkiureghian2009}. In seismic emulation, this choice determines which ground-motion characteristics are explicit inputs and which remain in the conditional response distribution~\citep{kyprioti2022}. Fragility then concerns exceedance of a response or damage threshold (Section~\ref{sec:tails}).

Recent applications of GLaM and SPCE extend to wind fragility and structural design. \citet{KroetzEngStruc2026} use SPCE to estimate conditional demand distributions and fragility surfaces under non-synoptic winds. \citet{MacedoPEM2026} apply multifidelity GLaM to a simplified linear-elastic transmission tower under stochastic tornadic winds, combining low- and high-fidelity simulations to estimate fragility surfaces. \citet{rodrigues2026gssspce} combine hazard-intensity stratification with separate SPCE emulators in each stratum, then aggregate conditional exceedance probabilities to optimize brace cross-sectional areas in a two-story steel building under probabilistic performance constraints.

\emph{Conditional demand and fragility.} Studies using synthetic excitation include Kriging of lognormal demand statistics for risk assessment~\citep{gidaris2015}, heteroscedastic GPs with partial or no replication~\citep{kyprioti2021,kyprioti2022corr,yi2024}, SPCE for fragility~\citep{zhu2023seismic}, and MDNs with detailed ground-motion descriptors~\citep{peng2026seismic}. Reliability applications extend the use of these predictions to first-passage problems for wind-excited structures and to seismic response~\citep{gentile2020gaussian,kim2023wind,peng2026sis}.

\emph{Dependence and aggregated loss.} Correlation emulators and their regional-loss extension~\citep{yi2025multi,choi2026,amaya2026seismic}, dimension-reduction surrogates~\citep{kim2025seismic}, and probabilistic learning on manifolds~\citep{zhong2023,soize2016,lee2025systematic} address dependence among response components. These studies extend the modeling target from individual demands to combinations of responses. The required joint information is determined by the loss or system event being evaluated (Section~\ref{sec:functional-cross}).

\emph{Ground-motion representation.} \citet{yi2026recorded} test GP emulation with 3,400 recorded Next Generation Attenuation-West2 (NGA-West2) motions and 2-, 5-, and 10-story archetypes, showing that the choice of intensity measures and changes in the intensity-measure--demand relation between training and test motions govern accuracy. For any surrogate family, the input descriptors should therefore retain the excitation features needed to predict the selected demand quantity, and evaluation should cover the ground-motion population relevant to the analysis.

\subsection{Wind energy}
\label{sec:app-wind}

Aeroelastic simulators such as OpenFAST are deterministic for a given inflow, but turbulent wind fields and irregular waves are generated from random seeds, so that 10-minute load statistics vary at fixed site conditions. Design practice therefore runs several seeds per load case. Lifetime fatigue damage accumulates over many 10-minute states, so its mean is often the main target. \citet{wilkie2021gpr} emulate monopile fatigue damage with GP regression and a constant noise term for seed-to-seed scatter, and find that both the number of sea states and the number of seeds can be reduced without a large loss of accuracy. Replication-based studies fit separate surrogates for the mean and standard deviation of fatigue loads~\citep{murcia2018}, or local GLDs for extreme blade-root moments~\citep{zhu2020repl}, and \citet{slot2020} find Kriging more accurate per simulation than PCE in fatigue reliability. Load quantiles and extremes require the conditional distribution~\citep{zhong2027wind}. \citet{singh2024mdn} train MDNs on one seed per input and validate them against 300 seeds per test input (Section~\ref{sec:evidence}). Finally, GLaM, SPCE, and AL-SPCE have been applied to wind-turbine reliability~\citep{pires2025,pires2026alspce}.

\subsection{Electromagnetics and radiative transport}
\label{sec:app-em}

In electromagnetic dosimetry, \citet{azzi2019} represent simulator responses as random functions (Section~\ref{sec:crn}). In radiative transport, \citet{seyedheydari2025} predict reflectance, absorbance, and transmittance from MC simulations of nanoparticle-embedded layers with the affine flow of Section~\ref{sec:flows}, which restricts the predicted response shape. Replicated validation at selected inputs would show whether this shape is adequate.

For MC solvers, the spread of a finite-run estimator shrinks with the number of simulated histories~\citep{asmussen2007}, whereas changing the mesh, scattering approximation, or physics is a fidelity effect. An emulator of numerical estimation noise therefore has a different target from an emulator of physical stochasticity, and studies should state the simulation effort and which quantities are randomized.

\subsection{Finance and maintenance}

MC financial models produce both distributions of path-dependent payoffs, which support risk analysis, and estimators of expected values, whose spread reflects numerical error~\citep{glasserman2004}. Payoff distributions can be asymmetric or contain point masses. \citet{chen2016var} adapt SK to predict value-at-risk and conditional value-at-risk across the input space. In an engineering application, \citet{browne2016} emulate the quantile function of net present value by GP models of its basis coefficients and select maintenance strategies by adaptive expected improvement on a chosen quantile, so the optimized quantity is a profitability quantile rather than a measure of predictive fit.

\subsection{Biological and physical fields}
\label{sec:app-bio}

In molecular, biological, and physical simulation, the target may be an ensemble of configurations, a trajectory, or local response distributions~\citep{frenkel2002}. \citet{comlekoglu2025} train a diffusion emulator that generates later configurations of a lattice-based cellular Potts model of blood-vessel formation (vasculogenesis) within specified parameter classes, although reproducing configurations does not by itself provide a transition model at arbitrary times. The mixture-based emulators of Section~\ref{sec:mdn}~\citep{thakur2026mdnomad,han2026physics} are alternatives for such responses, and generative PDE emulation extends these ideas to physical fields~\citep{couairon2026}. Useful validation quantities include spatial correlations, temporal persistence, regime frequencies, and extremes (Section~\ref{sec:identif}).


\section{Validation and Benchmarking}
\label{sec:bench}

A meaningful comparison of stochastic emulators requires a common prediction target, a transparent simulation budget, and an evaluation that separates approximation error from reference-sampling error. This section combines proper-scoring principles~\citep{gneiting2007strictly,gneiting2014} with practice from stochastic-emulation studies into a validation protocol and a set of benchmark candidates.

\subsection{Validation designs}
\label{sec:validation}

Holding out unseen inputs tests generalization of the conditional distribution, whereas holding out replicates at training inputs tests local distributional estimation. The two should be reported separately, and training, tuning, and final evaluation need distinct data. For coupled simulations, splitting by trajectory or random-number stream keeps shared randomness from leaking between training and test sets.

Two evaluation designs are complementary. \emph{Single-draw validation} scores one or a few independent responses at each held-out input. Averaging estimates the expected score over the validation inputs without replication~\citep{gneiting2007strictly}. \emph{Reference-distribution validation} uses many replicates at selected held-out inputs to estimate the conditional distribution and its functionals, as in the SPCE, seismic, and wind-turbine studies~\citep{zhu2023spce,zhu2023seismic,singh2024mdn}.

Calibration and sharpness assess complementary properties of a predictive distribution~\citep{gneiting2007calibration}. For continuous scalar responses, the probability integral transform (PIT) is:
\begin{equation}
u_v=\widehat F(y_v\mid \bm{x}_v).
\end{equation}
A correctly specified conditional CDF gives uniform PIT values, but pooled uniformity does not establish calibration at every input. Input-stratified diagnostics and interval coverage expose errors that cancel when pooled. When a method also reports uncertainty about a conditional mean, quantile, or failure probability, the coverage of that quantity can be checked over repeated training experiments against an analytical or independent reference, which assesses emulator uncertainty rather than predictive calibration. Tests with smaller budgets or outside the training domain address robustness and should be reported apart from interpolation accuracy.

\subsection{Diagnostics}

Validation should combine complementary diagnostics:
\begin{itemize}[leftmargin=2.5em]
\item \textbf{Predictive distribution.} CRPS for scalar responses or an energy score for vector responses compares probabilistic predictions with observations~\citep{gneiting2007strictly}. A logarithmic score is useful when a normalized predictive density is available. The energy score is only weakly sensitive to misspecified dependence~\citep{pinson2013discrimination}, so when joint responses matter it should be complemented by a dependence-sensitive score such as the variogram score~\citep{scheuerer2015variogram}.
\item \textbf{Conditional-distribution error.} Wasserstein distances compare predicted and reference samples at held-out inputs. Energy distance or kernel discrepancies provide complementary multivariate comparisons~\citep{szekely2013,gretton2012}.
\item \textbf{Engineering quantity.} Errors in selected quantiles, exceedance probabilities, or other response functionals measure the accuracy needed for the application, as in reliability studies~\citep{zhu2023seismic,peng2026sis,pires2026alspce}.
\item \textbf{Calibration and dependence.} PIT diagnostics and interval coverage assess probabilistic calibration~\citep{gneiting2007calibration}. Correlation functions, simultaneous exceedances, and trajectory statistics assess joint-response claims~\citep{yi2025multi,luethen2023trajectory}.
\end{itemize}

For emulators that only generate samples, the number of predictive draws and the score estimator are part of the evaluation specification. Finite-sample scores contain MC error, and plug-in estimates can depend on sample size, so equal sample budgets or a convergence check are needed. Multivariate scores should use scaled outputs so that large components do not dominate.

Tail accuracy needs its own assessment, because a small average CRPS says little about a very small failure probability. Absolute and relative failure-probability errors should be reported with the uncertainty of the reference estimate, remembering that zero observed failures do not imply zero risk. For quantiles near zero, absolute or scaled errors are more informative than relative ones.

\subsection{Benchmark candidates}

Table~\ref{tab:benchmarks} groups benchmark candidates by the feature they test. Analytical cases allow controlled diagnosis of heteroscedasticity, skewness, and multimodality, and application cases add simulation cost, discrete events, realistic excitation, and dependence. The Inputs column counts the explicit simulator inputs of the named examples.

\begin{table*}[t]
\centering\small
\setlength{\tabcolsep}{5pt}
\renewcommand{\arraystretch}{1.10}
\setlength{\belowcaptionskip}{6pt}
\hyphenpenalty=10000\relax
\caption{Representative benchmarks}
\label{tab:benchmarks}
\begin{tabularx}{\linewidth}{@{}L{1.1}cL{0.9}@{}}
\toprule
\textbf{Benchmark} & \textbf{Inputs} & \textbf{Feature tested}\\
\midrule
Analytical distributions~\citep{binois2019,zhu2023spce} & 1--2 & Variance, skewness, and modes\\
\addlinespace[2pt]
Queue and inventory~\citep{ankenman2010,binois2018} & 1--8 & Noisy performance measures\\
\addlinespace[2pt]
SIR and Ebola~\citep{binois2019,zhu2023spce,fadikar2018} & 2--5 & Discrete events, trajectories\\
\addlinespace[2pt]
Seismic response~\citep{zhu2023seismic,peng2026seismic} & $\ge4$ & Fragility, excitation stochasticity\\
\addlinespace[2pt]
Seismic response, recorded motions~\citep{Yi2026DS, yi2026recorded} & varies & Feature selection, output correlation\\
\addlinespace[2pt]
Wind-turbine loads~\citep{singh2024mdn} & 3--6 & Seed scatter, load quantiles\\
\addlinespace[2pt]
Stochastic trajectories~\citep{luethen2023trajectory} & 3--6 & Cross-input dependence\\
\bottomrule
\end{tabularx}
\end{table*}

The analytical cases are the one-input heteroscedastic example of \citet{binois2019} and the one-input Gaussian mixture and two-input geometric Brownian motion of \citet{zhu2023spce}, whose lognormal terminal distribution is known. The operations cases are a queue with varying arrival rate and fixed service rate, for which the known steady-state mean differs from the mean of the finite-run output~\citep{ankenman2010}, and an eight-input assemble-to-order model~\citep{binois2018}. The epidemic cases have two~\citep{binois2019}, four~\citep{zhu2023spce}, and five~\citep{fadikar2018} simulator inputs and test discrete, count-valued responses. Structural engineering applications range from four ground-motion parameters~\citep{zhu2023seismic} to two structures under three ground-motion models with richer features~\citep{peng2026seismic}, with a matching reliability example~\citep{peng2026sis}. \citet{Yi2026DS} provide outputs for ten archetype buildings under recorded ground motions. Each case consists of eight to ten model parameters, a ground-motion time history, and the resulting response. Intensity measures computed from the record serve as emulator inputs alongside the system parameters~\citep{yi2026recorded}. The wind-turbine case uses the open-source OpenFAST model of the International Energy Agency (IEA) 10 MW reference turbine with three onshore or six offshore site inputs~\citep{singh2024mdn}. For dependence, \citet{luethen2023trajectory} provide three-input stochastic Ishigami and borehole models and a six-input Heston model with trajectories under shared randomness, whereas \citet{Yi2026DS} provide correlated response components at each input.

\subsection{Budget control and repeatability}

With a common fixed training set, differences between methods reflect fitting and representation. When each method controls its own sequential design, the comparison evaluates the whole design-and-emulation procedure~\citep{binois2019}. The budget $N=\sum_i r_i$ includes runs used for model selection and should be supplemented by aggregate cost when runs differ in duration or fidelity. It excludes reference simulations, which must not be used for training or tuning. Repeated training experiments reveal sensitivity to the design, simulator realizations, and fitting randomness, and their error distributions are more informative than a single favorable run~\citep{zhu2023spce,zhu2023seismic}. Shared test sets allow paired comparisons, with resampling that respects trajectory or CRN grouping, and failed fits belong in the reported outcomes.

\subsection{Reporting checklist}
\label{sec:reporting}

A reusable study records the following information alongside its results:
\begin{enumerate}[leftmargin=2.5em,label=\arabic*.]
\item \textbf{Target and simulator.} Define the conditional distribution or functional, explicit inputs and their distribution, internal stochasticity, output dimension, and solver configuration.
\item \textbf{Data and budget.} Give the training design, $N$, unique-input count $n$, replicate allocation, sequential design rule, and any paired or common-random-number construction.
\item \textbf{Model specification.} State response support, parameterization, structural restrictions, tuning procedure, and the uncertainty components represented by each reported interval.
\item \textbf{Evaluation.} Describe the held-out inputs, reference generation, predictive-sample budget, scores, functional diagnostics, and uncertainty in the reference and repeated-run results.
\item \textbf{Computational cost.} Record simulator effort, fitting and tuning time, prediction cost, hardware, software versions, and unsuccessful runs.
\item \textbf{Reproducible implementation.} Archive available simulator interfaces, parameter ranges, designs, seed protocols, trained models, and evaluation scripts.
\end{enumerate}

\section{Research Priorities}
\label{sec:future}

The synthesis points to five open problems, extending those identified by \citet{baker2022}.

\subsection{Simulation allocation for distributional targets}

The sequential designs of Section~\ref{sec:seqdesign} address conditional means, contours, and distribution-dependent objectives. SLGP-based adaptive sampling already uses uncertainty in conditional response distributions to guide goal-oriented design~\citep{gautier2021adaptive}, while \citet{surer2026} develops batch designs for calibration. A remaining challenge is to make distribution-oriented allocation computationally practical across emulator families and high-dimensional input spaces. Design criteria based on the expected reduction of a distributional loss or functional error need an uncertainty estimate for the target and an affordable approximation to the benefit of a new run, for example by posterior sampling, bootstrap refitting, or ensemble look-ahead. Such criteria should be compared with fixed designs and adaptive-replication baselines at equal total cost. Theory relating allocation to input dimensionality, distributional smoothness, and intrinsic stochasticity would help explain when additional replication is preferable to broader coverage.

The reliability methods of Section~\ref{sec:tails} extend deterministic active learning~\citep{moustapha2022} to stochastic simulators, but their robustness for small probabilities remains an open question when the tail is poorly represented or failures are rare. Comparisons at a common total budget should separate proposal refinement, emulator enrichment, and local replication, which have different error properties. Tail-adapted response families, tail-weighted scoring rules, and principled stopping criteria are promising directions.

\subsection{Joint responses and physical structure}

Trajectories across inputs, correlated response components, and generated fields (Sections~\ref{sec:crn}, \ref{sec:functional-cross}, and~\ref{sec:app-bio}) all require joint information, but they do not imply the same simulator coupling. Two questions follow. The first is whether shared random streams preserve the physical dependence of interest. Diagnostics could test whether they still give physically meaningful paired runs when the design changes (Section~\ref{sec:problem}). The second is whether output reduction preserves joint extremes and cross-correlations. A reduced basis should keep the components that drive joint extremes or physical structure, even when they contribute little to the average approximation error. Comparing basis-coefficient emulators, generators of whole fields, and models that predict each output location separately, such as MD-NOMAD~\citep{thakur2026mdnomad}, on cross-covariances, simultaneous exceedances, and trajectory statistics would show whether accurate marginal distributions also give realistic joint fields.

GLaM, SPCE, transport maps, MDNs, and physics-penalized mixtures parameterize conditional distributions with different degrees of structure~\citep{zhu2021glam,zhu2023spce,baptista2023,peng2025mdn,han2026physics}. A central question is when a physical constraint improves prediction at a fixed simulation budget and when it biases the fitted distribution. Controlled tests can answer it by varying one ingredient at a time (support constraint, penalty weight, or model flexibility) on a simulator with a known conditional distribution. Such tests should measure interpolation accuracy, accuracy in a regime excluded from training, and the probability assigned to physically admissible rare responses, which a constraint can suppress. Repeating them with a deliberately misspecified constraint shows the sensitivity to imperfect physical assumptions.

Discrete and mixed responses raise a related problem. Distributional regression offers models for counts, zero inflation, and censoring~\citep{rigby2005,kneib2023}, and stochastic epidemic examples show why such responses matter~\citep{binois2019,zhu2023spce}. Support-appropriate likelihoods, however, have rarely been combined with sequential design and emulator uncertainty. A response with a point mass at zero and a continuous positive part needs both the probability of a positive event and the conditional distribution of its magnitude, and a sequential design could target either part. Benchmarks with explicit count, mixed, and censored mechanisms would allow these cases to be evaluated without continuous approximations.

\subsection{Emulator uncertainty in decisions}
\label{sec:future-uq}

General tools such as deep ensembles and dropout approximations~\citep{lakshminarayanan2017,gal2016}, and method-specific approximations such as AL-SPCE~\citep{pires2026alspce}, estimate emulator uncertainty (Section~\ref{sec:uncertainty-distinction}). Whether these estimates remain calibrated for a conditional quantile or failure probability under misspecified response families, and whether they can guide enrichment and stopping in flexible generators, are open questions. Resampling for this purpose must preserve the replication or trajectory structure of the design. Input-model uncertainty (Section~\ref{sec:inputuncertainty}) and model discrepancy (Section~\ref{sec:sbi}) add layers whose joint treatment could show whether field data, simulations, or model improvements would most reduce uncertainty in a decision.

\subsection{Multifidelity learning}

For distributional emulation, a central multifidelity question is which relationships between fidelities can be learned from few high-fidelity runs, including differences in support, mode probabilities, and dependence as well as the mean. Initial constructions exist~\citep{baker2020,giannoukou2026}, but systematic comparisons of cross-fidelity allocation are scarce. Coupled distribution-parameter models and maps between the conditional distributions of different fidelities are candidate representations, although such maps need not reflect a physical link between fidelities~\citep{marzouk2016,baptista2023}. A useful allocation rule would divide a common budget among new low-fidelity inputs, replications, and paired high-fidelity corrections according to the target functional and the observed cross-fidelity relationship. Because sampling effort and discretization affect the response distribution differently (Section~\ref{sec:app-em}), multilevel allocation arguments cannot be transferred to conditional-distribution learning without separating the two.

\subsection{Shared benchmark infrastructure}

Section~\ref{sec:bench} specifies a benchmarking protocol, and the open problem is shared infrastructure to apply it. Tools such as \texttt{hetGP} and UQLab cover parts of the workflow~\citep{binois2021,marelli2014}. A common interface for simulator calls, predictive samples, and densities where available would let neural and generative emulators be tested on the benchmark candidates under the same budgets as GP and spectral methods. Such a test suite would extend the comparisons of Section~\ref{sec:evidence} and show where added distributional flexibility improves decisions and where simpler representations suffice.

\section{Conclusions}
\label{sec:conclusions}

Stochastic emulation extends surrogate modeling from a deterministic response surface to conditional response distributions and their engineering quantities of interest. The methods reviewed here achieve this extension by emulating distribution parameters, quantiles, or transformations of latent random variables. Comparing methods by response model, input dependence, data requirement, fitting criterion, and predictions connects GP, spectral, distributional-regression, and neural approaches.

The first modeling decision is the response quantity required by the analysis. When only mean performance is required, a mean model that accounts for intrinsic variance may suffice. Quantile and reliability tasks require accuracy in the corresponding parts of the response distribution, for example through direct quantile emulation. Distribution-parameter models describe conditional response distributions through input-dependent parameters, while mixtures and latent-variable models accommodate more complex response distributions. Joint response and trajectory analyses additionally require a representation of dependence supported by the simulation design or by explicit structural assumptions. These choices determine which surrogate predictions are useful for fragility estimation, optimization, sensitivity analysis, and calibration.

Simulation allocation and model construction should be considered together. Replication provides local information about intrinsic stochasticity through conditional variances, quantiles, and distribution shape. Broader input coverage informs how these features change across the domain. Sequential design can direct additional runs toward the quantity that limits the intended analysis. Evaluation should combine held-out predictive accuracy with errors in the engineering quantity of interest and the total computational cost. Separating intrinsic stochasticity, input aleatory uncertainty, emulator uncertainty, and input-model uncertainty makes clear whether additional simulations, better surrogate fitting, or more observations of the physical system would improve the analysis.

In practice, the guidance of this review reduces to three steps. First, choose the response quantity that the engineering analysis requires. Second, acquire simulations that identify its variability across inputs and, where needed, its dependence across outputs or trajectories. Third, validate that quantity directly at the available simulation budget, because a good average distributional score does not guarantee its accuracy.


\bibliography{refs}

@article{amaya2026seismic,
  title={Seismic Risk Assessment of Regional Bridge Networks using a Stochastic Emulator Surrogate Model},
  author={Amaya, Esteban and Taflanidis, Alexandros A and Santa Maria, Hernan and Candia, Gabriel},
  journal={Reliab Eng Syst Saf},
  pages={113035},
  year={2027},
  publisher={Elsevier},
  doi={10.1016/j.ress.2026.113035},
  volume = {277},
  number = {Part 3}
}

@article{andrianakis2017,
  author    = {Andrianakis, I. and Vernon, I. and McCreesh, N. and McKinley, T. J. and Oakley, J. E. and Nsubuga, R. N. and Goldstein, M. and White, R. G.},
  title     = {History matching of a complex epidemiological model of human immunodeficiency virus transmission by using variance emulation},
  journal   = {J R Stat Soc Ser C Appl Stat},
  year      = {2017},
  volume    = {66},
  number    = {4},
  pages     = {717--740},
  doi       = {10.1111/rssc.12198}
}

@article{ankenman2010,
  author    = {Ankenman, Bruce and Nelson, Barry L. and Staum, Jeremy},
  title     = {Stochastic {Kriging} for simulation metamodeling},
  journal   = {Oper Res},
  year      = {2010},
  volume    = {58},
  number    = {2},
  pages     = {371--382},
  doi       = {10.1287/opre.1090.0754}
}

@book{asmussen2007,
  author    = {Asmussen, S{\o}ren and Glynn, Peter W.},
  title     = {Stochastic Simulation: Algorithms and Analysis},
  series    = {Stochastic Modelling and Applied Probability},
  publisher = {Springer},
  address   = {New York},
  year      = {2007},
  doi       = {10.1007/978-0-387-69033-9}
}

@article{azzi2019,
  author    = {Azzi, Soumaya and Huang, Yuanyuan and Sudret, Bruno and Wiart, Joe},
  title     = {Surrogate modeling of stochastic functions --- application to computational electromagnetic dosimetry},
  journal   = {Int J Uncertain Quantif},
  year      = {2019},
  volume    = {9},
  number    = {4},
  pages     = {351--363},
  doi       = {10.1615/int.j.uncertaintyquantification.2019029103}
}

@article{azzi2020,
  author    = {Azzi, Soumaya and Sudret, Bruno and Wiart, Joe},
  title     = {Sensitivity analysis for stochastic simulators using differential entropy},
  journal   = {Int J Uncertain Quantif},
  year      = {2020},
  volume    = {10},
  number    = {1},
  pages     = {25--33},
  doi       = {10.1615/Int.J.UncertaintyQuantification.2020031610}
}

@article{baker2020,
  author    = {Baker, Evan and Challenor, Peter and Eames, Matt},
  title     = {Predicting the output from a stochastic computer model when a deterministic approximation is available},
  journal   = {J Comput Graph Stat},
  year      = {2020},
  volume    = {29},
  number    = {4},
  pages     = {786--797},
  doi       = {10.1080/10618600.2020.1750416}
}

@article{baker2022,
  author    = {Baker, Evan and Barbillon, Pierre and Fadikar, Arindam and Gramacy, Robert B. and Herbei, Radu and Higdon, David and Huang, Jiangeng and Johnson, Leah R. and Ma, Pulong and Mondal, Anirban and Pires, Bianica and Sacks, Jerome and Sokolov, Vadim},
  title     = {Analyzing stochastic computer models: {A} review with opportunities},
  journal   = {Stat Sci},
  year      = {2022},
  volume    = {37},
  number    = {1},
  pages     = {64--89},
  doi       = {10.1214/21-STS822}
}

@inproceedings{balandat2020,
  author    = {Balandat, Maximilian and Karrer, Brian and Jiang, Daniel R. and Daulton, Samuel and Letham, Benjamin and Wilson, Andrew Gordon and Bakshy, Eytan},
  title     = {{BoTorch}: a framework for efficient {Monte-Carlo} {Bayesian} optimization},
  booktitle = {Advances in Neural Information Processing Systems},
  volume    = {33},
  publisher = {Curran Associates, Inc.},
  address   = {Red Hook, NY},
  pages     = {21524--21538},
  year      = {2020}
}

@article{baptista2023,
  author    = {Baptista, Ricardo and Marzouk, Youssef and Zahm, Olivier},
  title     = {On the representation and learning of monotone triangular transport maps},
  journal   = {Found Comput Math},
  year      = {2024},
  volume    = {24},
  number    = {6},
  pages     = {2063--2108},
  doi       = {10.1007/s10208-023-09630-x}
}

@article{barton2014,
  author    = {Barton, Russell R. and Nelson, Barry L. and Xie, Wei},
  title     = {Quantifying input uncertainty via simulation confidence intervals},
  journal   = {INFORMS J Comput},
  year      = {2014},
  volume    = {26},
  number    = {1},
  pages     = {74--87},
  doi       = {10.1287/ijoc.2013.0548}
}

@article{bect2012,
  author    = {Bect, Julien and Ginsbourger, David and Li, Ling and Picheny, Victor and Vazquez, Emmanuel},
  title     = {Sequential design of computer experiments for the estimation of a probability of failure},
  journal   = {Stat Comput},
  year      = {2012},
  volume    = {22},
  number    = {3},
  pages     = {773--793},
  doi       = {10.1007/s11222-011-9241-4}
}

@article{beyer2007,
  author    = {Beyer, Hans-Georg and Sendhoff, Bernhard},
  title     = {Robust optimization --- a comprehensive survey},
  journal   = {Comput Methods Appl Mech Eng},
  year      = {2007},
  volume    = {196},
  number    = {33-34},
  pages     = {3190--3218},
  doi       = {10.1016/j.cma.2007.03.003}
}

@article{bingham2019,
  author    = {Bingham, Eli and Chen, Jonathan P. and Jankowiak, Martin and Obermeyer, Fritz and Pradhan, Neeraj and Karaletsos, Theofanis and Singh, Rohit and Szerlip, Paul and Horsfall, Paul and Goodman, Noah D.},
  title     = {Pyro: deep universal probabilistic programming},
  journal   = {J Mach Learn Res},
  year      = {2019},
  volume    = {20},
  number    = {28},
  pages     = {1--6},
  url = {https://jmlr.org/papers/v20/18-403.html}
}

@article{binois2018,
  author    = {Binois, Micka{\"e}l and Gramacy, Robert B. and Ludkovski, Mike},
  title     = {Practical heteroscedastic {Gaussian} process modeling for large simulation experiments},
  journal   = {J Comput Graph Stat},
  year      = {2018},
  volume    = {27},
  number    = {4},
  pages     = {808--821},
  doi       = {10.1080/10618600.2018.1458625}
}

@article{binois2019,
  author    = {Binois, Micka{\"e}l and Huang, Jiangeng and Gramacy, Robert B. and Ludkovski, Mike},
  title     = {Replication or exploration? {Sequential} design for stochastic simulation experiments},
  journal   = {Technometrics},
  year      = {2019},
  volume    = {61},
  number    = {1},
  pages     = {7--23},
  doi       = {10.1080/00401706.2018.1469433}
}

@article{binois2021,
  author    = {Binois, Micka{\"e}l and Gramacy, Robert B.},
  title     = {{hetGP:} heteroskedastic {Gaussian} process modeling and sequential design in {R}},
  journal   = {J Stat Softw},
  year      = {2021},
  volume    = {98},
  number    = {13},
  pages     = {1--44},
  doi       = {10.18637/jss.v098.i13}
}

@techreport{bishop1994,
  author      = {Bishop, Christopher M.},
  title       = {Mixture density networks},
  institution = {Aston University},
  address     = {Birmingham, UK},
  number      = {NCRG/94/004},
  year        = {1994},
  url = {https://research.aston.ac.uk/en/publications/mixture-density-networks/}
}

@article{bondtaylor2022,
  author    = {Bond-Taylor, Sam and Leach, Adam and Long, Yang and Willcocks, Chris G.},
  title     = {Deep generative modelling: a comparative review of {VAEs}, {GANs}, normalizing flows, energy-based and autoregressive models},
  journal   = {IEEE Trans Pattern Anal Mach Intell},
  year      = {2022},
  volume    = {44},
  number    = {11},
  pages     = {7327--7347},
  doi       = {10.1109/TPAMI.2021.3116668}
}

@article{brehmer2020,
  author    = {Brehmer, Johann and Louppe, Gilles and Pavez, Juan and Cranmer, Kyle},
  title     = {Mining gold from implicit models to improve likelihood-free inference},
  journal   = {Proc Natl Acad Sci USA},
  year      = {2020},
  volume    = {117},
  number    = {10},
  pages     = {5242--5249},
  doi       = {10.1073/pnas.1915980117}
}

@article{browne2016,
  author    = {Browne, Thomas and Iooss, Bertrand and Le Gratiet, Lo{\"\i}c and Lonchampt, J{\'e}r{\^o}me and Remy, Emmanuel},
  title     = {Stochastic simulators based optimization by {Gaussian} process metamodels --- application to maintenance investments planning issues},
  journal   = {Qual Reliab Eng Int},
  year      = {2016},
  volume    = {32},
  number    = {6},
  pages     = {2067--2080},
  doi       = {10.1002/qre.2028}
}

@article{cevid2022distributional,
  title={Distributional random forests: Heterogeneity adjustment and multivariate distributional regression},
  author={Cevid, Domagoj and Michel, Loris and N{\"a}f, Jeffrey and B{\"u}hlmann, Peter and Meinshausen, Nicolai},
  journal={J Mach Learn Res},
  volume={23},
  number={333},
  pages={1--79},
  year={2022},
  url = {https://jmlr.org/papers/v23/21-0585.html}
}

@article{chen2012,
  author    = {Chen, Xi and Ankenman, Bruce E. and Nelson, Barry L.},
  title     = {The effects of common random numbers on stochastic {Kriging} metamodels},
  journal   = {ACM Trans Model Comput Simul},
  year      = {2012},
  volume    = {22},
  number    = {2},
  pages     = {7:1--7:20},
  doi       = {10.1145/2133390.2133391}
}

@article{chen2013,
  author    = {Chen, Xi and Ankenman, Bruce E. and Nelson, Barry L.},
  title     = {Enhancing stochastic {Kriging} metamodels with gradient estimators},
  journal   = {Oper Res},
  year      = {2013},
  volume    = {61},
  number    = {2},
  pages     = {512--528},
  doi       = {10.1287/opre.1120.1143}
}

@article{chen2014,
  author    = {Chen, Xi and Kim, Kyoung-Kuk},
  title     = {Stochastic {Kriging} with biased sample estimates},
  journal   = {ACM Trans Model Comput Simul},
  year      = {2014},
  volume    = {24},
  number    = {2},
  pages     = {8:1--8:23},
  doi       = {10.1145/2567893}
}

@article{chen2016var,
  author    = {Chen, Xi and Kim, Kyoung-Kuk},
  title     = {Efficient {VaR} and {CVaR} measurement via stochastic {Kriging}},
  journal   = {INFORMS J Comput},
  year      = {2016},
  volume    = {28},
  number    = {4},
  pages     = {629--644},
  doi       = {10.1287/ijoc.2016.0705}
}

@article{choe2015,
  author    = {Choe, Youngjun and Byon, Eunshin and Chen, Nan},
  title     = {Importance sampling for reliability evaluation with stochastic simulation models},
  journal   = {Technometrics},
  year      = {2015},
  volume    = {57},
  number    = {3},
  pages     = {351--361},
  doi       = {10.1080/00401706.2014.1001523}
}

@article{choi2026,
  author    = {Choi, Byeongseong and Yi, Sang-Ri and Kim, Taeyong},
  title     = {Seismic structural response and loss estimation for dense urban districts using neural network parameterized {Gaussian} process},
  journal   = {Earthq Eng Struct Dyn},
  year      = {2026},
  volume    = {55},
  number    = {2},
  pages     = {397--412},
  doi       = {10.1002/eqe.70087}
}

@article{cole2022,
  author    = {Cole, D. Austin and Gramacy, Robert B. and Ludkovski, Mike},
  title     = {Large-scale local surrogate modeling of stochastic simulation experiments},
  journal   = {Comput Stat Data Anal},
  year      = {2022},
  volume    = {174},
  pages     = {107537},
  doi       = {10.1016/j.csda.2022.107537}
}

@article{comlekoglu2025,
  author    = {Comlekoglu, Tien and Toledo-Mar{\'\i}n, J. Quetzalcoatl and DeSimone, Douglas W. and Peirce, Shayn M. and Fox, Geoffrey and Glazier, James A.},
  title     = {Generative diffusion model surrogates for mechanistic agent-based biological models},
  journal   = {Mach Learn Sci Technol},
  year      = {2025},
  volume    = {6},
  number    = {4},
  pages     = {045024},
  doi       = {10.1088/2632-2153/ae11f8}
}

@article{corlu2020,
  author    = {Corlu, Canan G. and Akcay, Alp and Xie, Wei},
  title     = {Stochastic simulation under input uncertainty: a review},
  journal   = {Oper Res Perspect},
  year      = {2020},
  volume    = {7},
  pages     = {100162},
  doi       = {10.1016/j.orp.2020.100162}
}

@misc{couairon2026,
  author        = {Couairon, Guillaume and Jacq, Alexis and Wu, Yu-Han and Singh, Renu and Hasson, Yana and Berthet, Quentin and Elie, Romuald},
  title         = {Kastor: an efficient fine-tuning strategy for generative emulation of {PDE} simulations},
  year          = {2026},
  note          = {Preprint},
  doi = {10.48550/arXiv.2608.06107}
}

@article{cranmer2020,
  author    = {Cranmer, Kyle and Brehmer, Johann and Louppe, Gilles},
  title     = {The frontier of simulation-based inference},
  journal   = {Proc Natl Acad Sci USA},
  year      = {2020},
  volume    = {117},
  number    = {48},
  pages     = {30055--30062},
  doi       = {10.1073/pnas.1912789117}
}

@inproceedings{damianou2013,
  author    = {Damianou, Andreas and Lawrence, Neil D.},
  title     = {Deep {Gaussian} processes},
  booktitle = {Proceedings of the 16th International Conference on Artificial Intelligence and Statistics},
  series    = {Proceedings of Machine Learning Research},
  publisher = {PMLR},
  volume    = {31},
  pages     = {207--215},
  year      = {2013},
}

@article{daveiga2015,
  author    = {Da Veiga, Sebastien},
  title     = {Global sensitivity analysis with dependence measures},
  journal   = {J Stat Comput Simul},
  year      = {2015},
  volume    = {85},
  number    = {7},
  pages     = {1283--1305},
  doi       = {10.1080/00949655.2014.945932}
}

@article{derkiureghian2009,
  author    = {Der Kiureghian, Armen and Ditlevsen, Ove},
  title     = {Aleatory or epistemic? {Does} it matter?},
  journal   = {Struct Saf},
  year      = {2009},
  volume    = {31},
  number    = {2},
  pages     = {105--112},
  doi       = {10.1016/j.strusafe.2008.06.020}
}

@inproceedings{dinh2017,
  author        = {Dinh, Laurent and Sohl-Dickstein, Jascha and Bengio, Samy},
  title         = {Density estimation using {Real} {NVP}},
  booktitle = {Proceedings of the 5th International Conference on Learning Representations},
  year          = {2017},
  url           = {https://arxiv.org/abs/1605.08803},
}

@article{dubourg2013,
  author    = {Dubourg, V. and Sudret, B. and Deheeger, F.},
  title     = {Metamodel-based importance sampling for structural reliability analysis},
  journal   = {Probab Eng Mech},
  year      = {2013},
  volume    = {33},
  pages     = {47--57},
  doi       = {10.1016/j.probengmech.2013.02.002}
}

@inproceedings{dutordoir2018,
  author    = {Dutordoir, Vincent and Salimbeni, Hugh and Hensman, James and Deisenroth, Marc Peter},
  title     = {{Gaussian} process conditional density estimation},
  booktitle = {Advances in Neural Information Processing Systems},
  volume    = {31},
  publisher = {Curran Associates, Inc.},
  address   = {Red Hook, NY},
  year      = {2018}
}

@inproceedings{dziugaite2015,
  author    = {Dziugaite, Gintare Karolina and Roy, Daniel M. and Ghahramani, Zoubin},
  title     = {Training generative neural networks via maximum mean discrepancy optimization},
  booktitle = {Proceedings of the 31st Conference on Uncertainty in Artificial Intelligence},
  publisher = {AUAI Press},
  address   = {Arlington, VA},
  pages     = {258--267},
  year      = {2015},
}

@article{echard2011,
  author    = {Echard, B. and Gayton, N. and Lemaire, M.},
  title     = {{AK-MCS:} an active learning reliability method combining {Kriging} and {Monte} {Carlo} simulation},
  journal   = {Struct Saf},
  year      = {2011},
  volume    = {33},
  number    = {2},
  pages     = {145--154},
  doi       = {10.1016/j.strusafe.2011.01.002}
}

@article{efromovich2010,
  author    = {Efromovich, Sam},
  title     = {Dimension reduction and adaptation in conditional density estimation},
  journal   = {J Am Stat Assoc},
  year      = {2010},
  volume    = {105},
  number    = {490},
  pages     = {761--774},
  doi       = {10.1198/jasa.2010.tm09426}
}

@article{fadikar2018,
  author    = {Fadikar, Arindam and Higdon, Dave and Chen, Jiangzhuo and Lewis, Bryan and Venkatramanan, Srinivasan and Marathe, Madhav},
  title     = {Calibrating a stochastic, agent-based model using quantile-based emulation},
  journal   = {SIAM/ASA J Uncertain Quantif},
  year      = {2018},
  volume    = {6},
  number    = {4},
  pages     = {1685--1706},
  doi       = {10.1137/17m1161233}
}

@article{faes2020acme,
  author    = {Faes, Matthias G. R. and Moens, David},
  title     = {Recent trends in the modeling and quantification of non-probabilistic uncertainty},
  journal   = {Arch Comput Methods Eng},
  year      = {2020},
  volume    = {27},
  number    = {3},
  pages     = {633--671},
  doi       = {10.1007/s11831-019-09327-x}
}

@article{faes2020rbdo,
  author    = {Faes, Matthias G. R. and Valdebenito, Marcos A.},
  title     = {Fully decoupled reliability-based design optimization of structural systems subject to uncertain loads},
  journal   = {Comput Methods Appl Mech Eng},
  year      = {2020},
  volume    = {371},
  pages     = {113313},
  doi       = {10.1016/j.cma.2020.113313}
}

@article{faes2021pbox,
  author    = {Faes, Matthias G. R. and Daub, Marco and Marelli, Stefano and Patelli, Edoardo and Beer, Michael},
  title     = {Engineering analysis with probability boxes: a review on computational methods},
  journal   = {Struct Saf},
  year      = {2021},
  volume    = {93},
  pages     = {102092},
  doi       = {10.1016/j.strusafe.2021.102092}
}

@book{forrester2008,
  author    = {Forrester, Alexander I. J. and S{\'o}bester, Andr{\'a}s and Keane, Andy J.},
  title     = {Engineering Design via Surrogate Modelling: A Practical Guide},
  publisher = {Wiley},
  address   = {Chichester},
  year      = {2008},
  doi       = {10.1002/9780470770801}
}

@incollection{frazier2018,
  author    = {Frazier, Peter I.},
  title     = {Bayesian optimization},
  booktitle = {Recent Advances in Optimization and Modeling of Contemporary Problems},
  series    = {INFORMS TutORials in Operations Research},
  publisher = {INFORMS},
  address   = {Catonsville, MD},
  pages     = {255--278},
  year      = {2018},
  doi       = {10.1287/educ.2018.0188}
}

@article{freimer1988,
  author    = {Freimer, Marshall and Kollia, Georgia and Mudholkar, Govind S. and Lin, C. Thomas},
  title     = {A study of the generalized {Tukey} lambda family},
  journal   = {Commun Stat Theory Methods},
  year      = {1988},
  volume    = {17},
  number    = {10},
  pages     = {3547--3567},
  doi       = {10.1080/03610928808829820}
}

@book{frenkel2002,
  author    = {Frenkel, Daan and Smit, Berend},
  title     = {Understanding Molecular Simulation: From Algorithms to Applications},
  edition   = {2nd},
  publisher = {Academic Press},
  address   = {San Diego},
  year      = {2002},
  doi = {10.1016/B978-0-12-267351-1.X5000-7}
}

@inproceedings{gal2016,
  author    = {Gal, Yarin and Ghahramani, Zoubin},
  title     = {Dropout as a {Bayesian} approximation: representing model uncertainty in deep learning},
  booktitle = {Proceedings of the 33rd International Conference on Machine Learning},
  series    = {Proceedings of Machine Learning Research},
  publisher = {PMLR},
  volume    = {48},
  pages     = {1050--1059},
  year      = {2016},
}

@article{gentile2020gaussian,
  title={Gaussian process regression for seismic fragility assessment of building portfolios},
  author={Gentile, Roberto and Galasso, Carmine},
  journal={Struct Saf},
  volume={87},
  pages={101980},
  year={2020},
  publisher={Elsevier},
  doi = {10.1016/j.strusafe.2020.101980}
}

@book{ghanem1991,
  author    = {Ghanem, Roger G. and Spanos, Pol D.},
  title     = {Stochastic Finite Elements: A Spectral Approach},
  publisher = {Springer},
  address   = {New York},
  year      = {1991},
  doi       = {10.1007/978-1-4612-3094-6}
}

@article{giannoukou2026,
  author    = {Giannoukou, Katerina and Zhu, Xujia and Marelli, Stefano and Sudret, Bruno},
  title     = {{MF-GLaM:} a multifidelity stochastic emulator using generalized lambda models},
  journal   = {Comput Methods Appl Mech Eng},
  year      = {2026},
  volume    = {448},
  pages     = {118498},
  doi       = {10.1016/j.cma.2025.118498}
}

@article{gidaris2015,
  author    = {Gidaris, Ioannis and Taflanidis, Alexandros A. and Mavroeidis, George P.},
  title     = {{Kriging} metamodeling in seismic risk assessment based on stochastic ground motion models},
  journal   = {Earthq Eng Struct Dyn},
  year      = {2015},
  volume    = {44},
  number    = {14},
  pages     = {2377--2399},
  doi       = {10.1002/eqe.2586}
}

@article{giles2015,
  author    = {Giles, Michael B.},
  title     = {Multilevel {Monte} {Carlo} methods},
  journal   = {Acta Numer},
  year      = {2015},
  volume    = {24},
  pages     = {259--328},
  doi       = {10.1017/s096249291500001x}
}

@article{glasserman1992,
  author    = {Glasserman, Paul and Yao, David D.},
  title     = {Some guidelines and guarantees for common random numbers},
  journal   = {Manag Sci},
  year      = {1992},
  volume    = {38},
  number    = {6},
  pages     = {884--908},
  doi       = {10.1287/mnsc.38.6.884}
}

@book{glasserman2004,
  author    = {Glasserman, Paul},
  title     = {Monte Carlo Methods in Financial Engineering},
  series    = {Stochastic Modelling and Applied Probability},
  publisher = {Springer},
  address   = {New York},
  year      = {2003},
  doi       = {10.1007/978-0-387-21617-1}
}

@article{gneiting2007calibration,
  author    = {Gneiting, Tilmann and Balabdaoui, Fadoua and Raftery, Adrian E.},
  title     = {Probabilistic forecasts, calibration and sharpness},
  journal   = {J R Stat Soc Ser B Stat Methodol},
  year      = {2007},
  volume    = {69},
  number    = {2},
  pages     = {243--268},
  doi       = {10.1111/j.1467-9868.2007.00587.x}
}

@article{gneiting2007strictly,
  author    = {Gneiting, Tilmann and Raftery, Adrian E.},
  title     = {Strictly proper scoring rules, prediction, and estimation},
  journal   = {J Am Stat Assoc},
  year      = {2007},
  volume    = {102},
  number    = {477},
  pages     = {359--378},
  doi       = {10.1198/016214506000001437}
}

@article{gneiting2011,
  author    = {Gneiting, Tilmann and Ranjan, Roopesh},
  title     = {Comparing density forecasts using threshold- and quantile-weighted scoring rules},
  journal   = {J Bus Econ Stat},
  year      = {2011},
  volume    = {29},
  number    = {3},
  pages     = {411--422},
  doi       = {10.1198/jbes.2010.08110}
}

@article{gneiting2014,
  author    = {Gneiting, Tilmann and Katzfuss, Matthias},
  title     = {Probabilistic forecasting},
  journal   = {Annu Rev Stat Appl},
  year      = {2014},
  volume    = {1},
  number    = {1},
  pages     = {125--151},
  doi       = {10.1146/annurev-statistics-062713-085831}
}

@inproceedings{goldberg1998,
  author    = {Goldberg, Paul W. and Williams, Christopher K. I. and Bishop, Christopher M.},
  title     = {Regression with input-dependent noise: a {Gaussian} process treatment},
  booktitle = {Advances in Neural Information Processing Systems},
  volume    = {10},
  publisher = {MIT Press},
  address   = {Cambridge, MA},
  year      = {1998}
}

@inproceedings{goodfellow2014,
  author    = {Goodfellow, Ian J. and Pouget-Abadie, Jean and Mirza, Mehdi and Xu, Bing and Warde-Farley, David and Ozair, Sherjil and Courville, Aaron and Bengio, Yoshua},
  title     = {Generative adversarial nets},
  booktitle = {Advances in Neural Information Processing Systems},
  volume    = {27},
  publisher = {Curran Associates, Inc.},
  address   = {Red Hook, NY},
  year      = {2014}
}

@article{gramacy2007,
  author    = {Gramacy, Robert B.},
  title     = {tgp: an {R} package for {Bayesian} nonstationary, semiparametric nonlinear regression and design by treed {Gaussian} process models},
  journal   = {J Stat Softw},
  year      = {2007},
  volume    = {19},
  number    = {9},
  doi       = {10.18637/jss.v019.i09},
  pages = {1--46}
}

@book{gramacy2020,
  author    = {Gramacy, Robert B.},
  title     = {Surrogates: Gaussian Process Modeling, Design and Optimization for the Applied Sciences},
  publisher = {Chapman and Hall/CRC},
  address   = {Boca Raton, FL},
  year      = {2020},
  doi       = {10.1201/9780367815493}
}

@inproceedings{greenberg2019,
  author    = {Greenberg, David S. and Nonnenmacher, Marcel and Macke, Jakob H.},
  title     = {Automatic posterior transformation for likelihood-free inference},
  booktitle = {Proceedings of the 36th International Conference on Machine Learning},
  series    = {Proceedings of Machine Learning Research},
  publisher = {PMLR},
  volume    = {97},
  pages     = {2404--2414},
  year      = {2019},
}

@article{gretton2012,
  author    = {Gretton, Arthur and Borgwardt, Karsten M. and Rasch, Malte J. and Sch{\"o}lkopf, Bernhard and Smola, Alexander},
  title     = {A kernel two-sample test},
  journal   = {J Mach Learn Res},
  year      = {2012},
  volume    = {13},
  number    = {25},
  pages     = {723--773},
  url = {https://jmlr.org/papers/v13/gretton12a.html}
}

@article{hall2004,
  author    = {Hall, Peter and Racine, Jeff and Li, Qi},
  title     = {Cross-validation and the estimation of conditional probability densities},
  journal   = {J Am Stat Assoc},
  year      = {2004},
  volume    = {99},
  number    = {468},
  pages     = {1015--1026},
  doi       = {10.1198/016214504000000548}
}

@article{han2026physics,
  author    = {Han, Jinkyo and Bahmani, Bahador},
  title     = {A multimodal conditional mixture model with distribution-level physics priors},
  journal   = {Int J Numer Methods Eng},
  year      = {2026},
  volume    = {127},
  number    = {11},
  pages     = {e70346},
  doi       = {10.1002/nme.70346}
}

@article{hart2017,
  author    = {Hart, J. L. and Alexanderian, A. and Gremaud, P. A.},
  title     = {Efficient computation of {Sobol}' indices for stochastic models},
  journal   = {SIAM J Sci Comput},
  year      = {2017},
  volume    = {39},
  number    = {4},
  pages     = {A1514--A1530},
  doi       = {10.1137/16m106193x}
}

@article{hayfield2008,
  author    = {Hayfield, Tristen and Racine, Jeffrey S.},
  title     = {Nonparametric econometrics: the np package},
  journal   = {J Stat Softw},
  year      = {2008},
  volume    = {27},
  number    = {5},
  doi       = {10.18637/jss.v027.i05},
  pages = {1--32}
}

@article{higdon2008,
  author    = {Higdon, Dave and Gattiker, James and Williams, Brian and Rightley, Maria},
  title     = {Computer model calibration using high-dimensional output},
  journal   = {J Am Stat Assoc},
  year      = {2008},
  volume    = {103},
  number    = {482},
  pages     = {570--583},
  doi       = {10.1198/016214507000000888}
}

@inproceedings{ho2020,
  author    = {Ho, Jonathan and Jain, Ajay and Abbeel, Pieter},
  title     = {Denoising diffusion probabilistic models},
  booktitle = {Advances in Neural Information Processing Systems},
  volume    = {33},
  publisher = {Curran Associates, Inc.},
  address   = {Red Hook, NY},
  pages     = {6840--6851},
  year      = {2020}
}

@article{hu2017,
  author    = {Hu, Ruimeng and Ludkovski, Mike},
  title     = {Sequential design for ranking response surfaces},
  journal   = {SIAM/ASA J Uncertain Quantif},
  year      = {2017},
  volume    = {5},
  number    = {1},
  pages     = {212--239},
  doi       = {10.1137/15m1045168}
}

@article{huellermeier2021,
  author    = {H{\"u}llermeier, Eyke and Waegeman, Willem},
  title     = {Aleatoric and epistemic uncertainty in machine learning: an introduction to concepts and methods},
  journal   = {Mach Learn},
  year      = {2021},
  volume    = {110},
  number    = {3},
  pages     = {457--506},
  doi       = {10.1007/s10994-021-05946-3}
}

@article{iooss2009,
  author    = {Iooss, Bertrand and Ribatet, Mathieu},
  title     = {Global sensitivity analysis of computer models with functional inputs},
  journal   = {Reliab Eng Syst Saf},
  year      = {2009},
  volume    = {94},
  number    = {7},
  pages     = {1194--1204},
  doi       = {10.1016/j.ress.2008.09.010}
}

@article{jalali2017,
  author    = {Jalali, Hamed and Van Nieuwenhuyse, Inneke and Picheny, Victor},
  title     = {Comparison of {Kriging-based} algorithms for simulation optimization with heterogeneous noise},
  journal   = {Eur J Oper Res},
  year      = {2017},
  volume    = {261},
  number    = {1},
  pages     = {279--301},
  doi       = {10.1016/j.ejor.2017.01.035}
}

@article{jung2024adaptive,
  title={Adaptive multi-fidelity {Monte Carlo} for real-time probabilistic storm surge predictions},
  author={Jung, WoongHee and Taflanidis, Alexandros A and Kyprioti, Aikaterini P and Zhang, Jize},
  journal={Reliab Eng Syst Saf},
  volume={247},
  pages={109994},
  year={2024},
  publisher={Elsevier},
  doi = {10.1016/j.ress.2024.109994}
}

@book{kallenberg2002,
  author    = {Kallenberg, Olav},
  title     = {Foundations of Modern Probability},
  edition   = {2nd},
  series    = {Probability and Its Applications},
  publisher = {Springer},
  address   = {New York},
  year      = {2002},
  doi       = {10.1007/978-1-4757-4015-8}
}

@book{karian2000,
  author    = {Karian, Zaven A. and Dudewicz, Edward J.},
  title     = {Fitting Statistical Distributions: The Generalized Lambda Distribution and Generalized Bootstrap Methods},
  publisher = {CRC Press},
  address   = {Boca Raton, FL},
  year      = {2000},
  doi       = {10.1201/9781420038040}
}

@article{kennedy2000,
  author    = {Kennedy, M. C. and O'Hagan, A.},
  title     = {Predicting the output from a complex computer code when fast approximations are available},
  journal   = {Biometrika},
  year      = {2000},
  volume    = {87},
  number    = {1},
  pages     = {1--13},
  doi       = {10.1093/biomet/87.1.1}
}

@article{kennedy2001,
  author    = {Kennedy, Marc C. and O'Hagan, Anthony},
  title     = {Bayesian calibration of computer models},
  journal   = {J R Stat Soc Ser B Stat Methodol},
  year      = {2001},
  volume    = {63},
  number    = {3},
  pages     = {425--464},
  doi       = {10.1111/1467-9868.00294}
}

@inproceedings{kersting2007,
  author    = {Kersting, Kristian and Plagemann, Christian and Pfaff, Patrick and Burgard, Wolfram},
  title     = {Most likely heteroscedastic {Gaussian} process regression},
  booktitle = {Proceedings of the 24th International Conference on Machine Learning},
  publisher = {ACM},
  address   = {New York},
  pages     = {393--400},
  year      = {2007},
  doi       = {10.1145/1273496.1273546}
}

@article{kim2023wind,
  author    = {Kim, Jungho and Yi, Sang-Ri and Song, Junho},
  title     = {Estimation of first-passage probability under stochastic wind excitations by active-learning-based heteroscedastic {Gaussian} process},
  journal   = {Struct Saf},
  year      = {2023},
  volume    = {100},
  pages     = {102268},
  doi       = {10.1016/j.strusafe.2022.102268}
}

@article{kim2024opt,
  author    = {Kim, Jungho and Yi, Sang-Ri and Song, Junho},
  title     = {Active learning-based optimization of structures under stochastic excitations with first-passage probability constraints},
  journal   = {Eng Struct},
  year      = {2024},
  volume    = {307},
  pages     = {117873},
  doi       = {10.1016/j.engstruct.2024.117873}
}

@article{kim2025seismic,
  author    = {Kim, Jungho and Wang, Ziqi},
  title     = {Uncertainty quantification for seismic response using dimensionality reduction-based stochastic simulator},
  journal   = {Earthq Eng Struct Dyn},
  year      = {2025},
  volume    = {54},
  number    = {2},
  pages     = {471--490},
  doi       = {10.1002/eqe.4265}
}

@article{kim2026drsm,
  author    = {Kim, Jungho and Yi, Sang-Ri and Wang, Ziqi},
  title     = {Dimensionality reduction can be used as a surrogate model for high-dimensional forward uncertainty quantification},
  journal   = {Reliab Eng Syst Saf},
  year      = {2026},
  volume    = {265},
  pages     = {111474},
  doi       = {10.1016/j.ress.2025.111474}
}

@article{kim2026pno,
  author    = {Kim, Jungho and Kim, Taeyong},
  title     = {Probabilistic neural operators for learning stochastic seismic response trajectories in nonlinear dynamical systems},
  journal   = {Eng Struct},
  year      = {2026},
  volume    = {364},
  pages     = {123077},
  doi       = {10.1016/j.engstruct.2026.123077}
}

@inproceedings{kingma2014,
  author        = {Kingma, Diederik P. and Welling, Max},
  title         = {Auto-encoding variational {Bayes}},
  booktitle = {Proceedings of the 2nd International Conference on Learning Representations},
  year          = {2014},
  url           = {https://arxiv.org/abs/1312.6114},
}

@book{kleijnen2015,
  author    = {Kleijnen, Jack P. C.},
  title     = {Design and Analysis of Simulation Experiments},
  edition   = {2nd},
  series    = {International Series in Operations Research \& Management Science},
  publisher = {Springer},
  address   = {Cham},
  year      = {2015},
  doi       = {10.1007/978-3-319-18087-8}
}

@article{kleijnen2017,
  author    = {Kleijnen, Jack P. C.},
  title     = {Regression and {Kriging} metamodels with their experimental designs in simulation: a review},
  journal   = {Eur J Oper Res},
  year      = {2017},
  volume    = {256},
  number    = {1},
  pages     = {1--16},
  doi       = {10.1016/j.ejor.2016.06.041}
}

@article{kneib2023,
  author    = {Kneib, Thomas and Silbersdorff, Alexander and S{\"a}fken, Benjamin},
  title     = {Rage against the mean --- a review of distributional regression approaches},
  journal   = {Econom Stat},
  year      = {2023},
  volume    = {26},
  pages     = {99--123},
  doi       = {10.1016/j.ecosta.2021.07.006}
}

@article{koenker1978,
  author    = {Koenker, Roger and Bassett, Gilbert},
  title     = {Regression quantiles},
  journal   = {Econometrica},
  year      = {1978},
  volume    = {46},
  number    = {1},
  pages     = {33--50},
  doi       = {10.2307/1913643}
}

@book{koenker2005,
  author    = {Koenker, Roger},
  title     = {Quantile Regression},
  publisher = {Cambridge University Press},
  address   = {Cambridge},
  year      = {2005},
  doi       = {10.1017/cbo9780511754098}
}

@article{kyprioti2021,
  author    = {Kyprioti, Aikaterini P. and Taflanidis, Alexandros A.},
  title     = {{Kriging} metamodeling for seismic response distribution estimation},
  journal   = {Earthq Eng Struct Dyn},
  year      = {2021},
  volume    = {50},
  number    = {13},
  pages     = {3550--3576},
  doi       = {10.1002/eqe.3522}
}

@article{kyprioti2022,
  author    = {Kyprioti, Aikaterini P. and Taflanidis, Alexandros A.},
  title     = {Addressing the different sources of excitation variability in seismic response distribution estimation using {Kriging} metamodeling},
  journal   = {Earthq Eng Struct Dyn},
  year      = {2022},
  volume    = {51},
  number    = {10},
  pages     = {2466--2495},
  doi       = {10.1002/eqe.3696}
}

@article{kyprioti2022corr,
  author    = {Kyprioti, A. P. and Taflanidis, A. A.},
  title     = {Corrigendum: {Kriging} metamodeling for seismic response distribution estimation},
  journal   = {Earthq Eng Struct Dyn},
  year      = {2022},
  volume    = {51},
  number    = {6},
  pages     = {1586},
  doi       = {10.1002/eqe.3616}
}

@inproceedings{lakshminarayanan2017,
  author    = {Lakshminarayanan, Balaji and Pritzel, Alexander and Blundell, Charles},
  title     = {Simple and scalable predictive uncertainty estimation using deep ensembles},
  booktitle = {Advances in Neural Information Processing Systems},
  volume    = {30},
  publisher = {Curran Associates, Inc.},
  address   = {Red Hook, NY},
  year      = {2017}
}

@book{law2015,
  author    = {Law, Averill M.},
  title     = {Simulation Modeling and Analysis},
  edition   = {5th},
  publisher = {McGraw-Hill Education},
  address   = {New York},
  year      = {2015}
}

@inproceedings{lazarogredilla2011,
  author    = {L{\'a}zaro-Gredilla, Miguel and Titsias, Michalis K.},
  title     = {Variational heteroscedastic {Gaussian} process regression},
  booktitle = {Proceedings of the 28th International Conference on Machine Learning},
  publisher = {Omnipress},
  address   = {Madison, WI},
  pages     = {841--848},
  year      = {2011},
}

@inproceedings{lecuyer1994,
  author    = {L'Ecuyer, Pierre},
  title     = {Efficiency improvement and variance reduction},
  booktitle = {Proceedings of the 1994 Winter Simulation Conference (WSC 1994)},
  publisher = {IEEE},
  address   = {Piscataway, NJ},
  pages     = {122--132},
  year      = {1994},
  doi       = {10.1109/wsc.1994.717089}
}

@article{lee2025systematic,
  title={Systematic Training and Validation of Parameterized Probabilistic Learning on Manifolds Surrogate Model for Seismic Performance Assessment of Highway Bridges},
  author={Lee, Jeonghyun and Lochhead, Meredith and Zhong, Kuanshi and Deierlein, Gregory G},
  journal={Earthq Eng Struct Dyn},
  volume={54},
  number={15},
  pages={3726--3745},
  year={2025},
  publisher={Wiley Online Library},
  doi ={10.1002/eqe.70052}
}

@article{legratiet2014,
  author    = {Le Gratiet, Loic and Garnier, Josselin},
  title     = {Recursive co-{Kriging} model for design of computer experiments with multiple levels of fidelity},
  journal   = {Int J Uncertain Quantif},
  year      = {2014},
  volume    = {4},
  number    = {5},
  pages     = {365--386},
  doi       = {10.1615/int.j.uncertaintyquantification.2014006914}
}

@article{lemaitre2015,
  author    = {Le Ma{\^\i}tre, O. P. and Knio, O. M. and Moraes, A.},
  title     = {Variance decomposition in stochastic simulators},
  journal   = {J Chem Phys},
  year      = {2015},
  volume    = {142},
  number    = {24},
  pages     = {244115},
  doi       = {10.1063/1.4922922}
}

@article{letham2019,
  author    = {Letham, Benjamin and Karrer, Brian and Ottoni, Guilherme and Bakshy, Eytan},
  title     = {Constrained {Bayesian} optimization with noisy experiments},
  journal   = {Bayesian Anal},
  year      = {2019},
  volume    = {14},
  number    = {2},
  pages     = {495--519},
  doi       = {10.1214/18-ba1110}
}

@inproceedings{li2015,
  author    = {Li, Yujia and Swersky, Kevin and Zemel, Richard},
  title     = {Generative moment matching networks},
  booktitle = {Proceedings of the 32nd International Conference on Machine Learning},
  series    = {Proceedings of Machine Learning Research},
  publisher = {PMLR},
  volume    = {37},
  pages     = {1718--1727},
  year      = {2015},
}

@inproceedings{lipman2023,
  author        = {Lipman, Yaron and Chen, Ricky T. Q. and Ben-Hamu, Heli and Nickel, Maximilian and Le, Matt},
  title         = {Flow matching for generative modeling},
  booktitle = {Proceedings of the 11th International Conference on Learning Representations},
  year          = {2023},
  url           = {https://arxiv.org/abs/2210.02747},
}

@article{luethen2021,
  author    = {L{\"u}then, Nora and Marelli, Stefano and Sudret, Bruno},
  title     = {Sparse polynomial chaos expansions: literature survey and benchmark},
  journal   = {SIAM/ASA J Uncertain Quantif},
  year      = {2021},
  volume    = {9},
  number    = {2},
  pages     = {593--649},
  doi       = {10.1137/20m1315774}
}

@article{luethen2023trajectory,
  author    = {L{\"u}then, Nora and Marelli, Stefano and Sudret, Bruno},
  title     = {A spectral surrogate model for stochastic simulators computed from trajectory samples},
  journal   = {Comput Methods Appl Mech Eng},
  year      = {2023},
  volume    = {406},
  pages     = {115875},
  doi       = {10.1016/j.cma.2022.115875}
}

@TechReport{UQdoc_30_120,
author = {L{\"u}then, Nora and Zhu, Xujia and Marelli, Stefano and Sudret, Bruno},
title = {{UQLab user manual - Generalized Lambda Model}},
institution = {Chair of Risk, Safety and Uncertainty Quantification, ETH Zurich, Switzerland},
year = {2026},
note = {Report UQLab-V3.0-120},
  url = {https://www.uqlab.com/glam-user-manual}
}

@TechReport{UQdoc_30_121,
author = {L{\"u}then, Nora and Zhu, Xujia and Marelli, Stefano and Sudret, Bruno},
title = {{UQLab user manual - Stochastic PCE}},
institution = {Chair of Risk, Safety and Uncertainty Quantification, ETH Zurich, Switzerland},
year = {2026},
note = {Report UQLab-V3.0-121},
  url = {https://www.uqlab.com/spce-user-manual}
}

@article{lyu2021,
  author    = {Lyu, Xiong and Binois, Micka{\"e}l and Ludkovski, Michael},
  title     = {Evaluating {Gaussian} process metamodels and sequential designs for noisy level set estimation},
  journal   = {Stat Comput},
  year      = {2021},
  volume    = {31},
  number    = {4},
  pages     = {43},
  doi       = {10.1007/s11222-021-10014-w}
}

@inproceedings{marelli2014,
  author    = {Marelli, Stefano and Sudret, Bruno},
  title     = {{UQLab}: a framework for uncertainty quantification in {MATLAB}},
  booktitle = {Proceedings of the 2nd International Conference on Vulnerability and Risk Analysis and Management ({ICVRAM} 2014) and the 6th International Symposium on Uncertainty, Modeling, and Analysis ({ISUMA} 2014)},
  publisher = {American Society of Civil Engineers},
  address   = {Reston, VA},
  pages     = {2554--2563},
  year      = {2014},
  doi       = {10.1061/9780784413609.257}
}

@article{marrel2012,
  author    = {Marrel, Amandine and Iooss, Bertrand and Da Veiga, S{\'e}bastien and Ribatet, Mathieu},
  title     = {Global sensitivity analysis of stochastic computer models with joint metamodels},
  journal   = {Stat Comput},
  year      = {2012},
  volume    = {22},
  number    = {3},
  pages     = {833--847},
  doi       = {10.1007/s11222-011-9274-8}
}

@incollection{marzouk2016,
  author    = {Marzouk, Youssef and Moselhy, Tarek and Parno, Matthew and Spantini, Alessio},
  title     = {Sampling via measure transport: an introduction},
  booktitle = {Handbook of Uncertainty Quantification},
  editor    = {Ghanem, Roger and Higdon, David and Owhadi, Houman},
  publisher = {Springer},
  address   = {Cham},
  pages     = {1--41},
  year      = {2016},
  doi       = {10.1007/978-3-319-11259-6_23-1}
}

@article{matthews2017,
  author    = {Matthews, Alexander G. de G. and van der Wilk, Mark and Nickson, Tom and Fujii, Keisuke and Boukouvalas, Alexis and Le{\'o}n-Villagr{\'a}, Pablo and Ghahramani, Zoubin and Hensman, James},
  title     = {{GPflow}: a {Gaussian} process library using {TensorFlow}},
  journal   = {J Mach Learn Res},
  year      = {2017},
  volume    = {18},
  number    = {40},
  pages     = {1--6},
  url = {https://jmlr.org/papers/v18/16-537.html}
}

@article{mazo2021,
  author    = {Mazo, Gildas},
  title     = {A trade-off between explorations and repetitions for estimators of two global sensitivity indices in stochastic models induced by probability measures},
  journal   = {SIAM/ASA J Uncertain Quantif},
  year      = {2021},
  volume    = {9},
  number    = {4},
  pages     = {1673--1713},
  doi       = {10.1137/19M1272706}
}

@misc{mckenna2024quofem,
  author       = {McKenna, Frank and Yi, Sang-Ri and Satish, Aakash Bangalore and Zsarnoczay, Adam and Gardner, Michael and Elhaddad, Wael},
  title        = {{NHERI-SimCenter/quoFEM}: Version 4.0.0},
  howpublished = {Zenodo},
  year         = {2024},
  doi          = {10.5281/zenodo.13324130}
}

@article{meinshausen2006,
  author    = {Meinshausen, Nicolai},
  title     = {Quantile regression forests},
  journal   = {J Mach Learn Res},
  year      = {2006},
  volume    = {7},
  pages     = {983--999},
  number = {35},
  url = {https://jmlr.org/papers/v7/meinshausen06a.html}
}

@misc{mirza2014,
  author        = {Mirza, Mehdi and Osindero, Simon},
  title         = {Conditional generative adversarial nets},
  year          = {2014},
  note          = {Preprint},
  doi = {10.48550/arXiv.1411.1784}
}

@article{moustapha2016,
  author    = {Moustapha, Maliki and Sudret, Bruno and Bourinet, Jean-Marc and Guillaume, Beno{\^\i}t},
  title     = {Quantile-based optimization under uncertainties using adaptive {Kriging} surrogate models},
  journal   = {Struct Multidiscip Optim},
  year      = {2016},
  volume    = {54},
  number    = {6},
  pages     = {1403--1421},
  doi       = {10.1007/s00158-016-1504-4}
}

@article{moustapha2022,
  author    = {Moustapha, Maliki and Marelli, Stefano and Sudret, Bruno},
  title     = {Active learning for structural reliability: survey, general framework and benchmark},
  journal   = {Struct Saf},
  year      = {2022},
  volume    = {96},
  pages     = {102174},
  doi       = {10.1016/j.strusafe.2021.102174}
}

@misc{moustapha2026rbdo,
  author        = {Moustapha, Maliki and Sudret, Bruno},
  title         = {High-dimensional reliability-based design optimization using stochastic emulators},
  year          = {2026},
  note          = {Preprint},
  doi = {10.48550/arXiv.2604.05759}
}

@article{moutoussamy2015,
  author    = {Moutoussamy, Vincent and Nanty, Simon and Pauwels, Beno{\^\i}t},
  title     = {Emulators for stochastic simulation codes},
  journal   = {ESAIM Proc Surv},
  year      = {2015},
  volume    = {48},
  pages     = {116--155},
  doi       = {10.1051/proc/201448005}
}

@article{muandet2017,
  author    = {Muandet, Krikamol and Fukumizu, Kenji and Sriperumbudur, Bharath and Sch{\"o}lkopf, Bernhard},
  title     = {Kernel mean embedding of distributions: a review and beyond},
  journal   = {Found Trends Mach Learn},
  year      = {2017},
  volume    = {10},
  number    = {1-2},
  pages     = {1--141},
  doi       = {10.1561/2200000060}
}

@article{murcia2018,
  author    = {Murcia, Juan Pablo and R{\'e}thor{\'e}, Pierre-Elouan and Dimitrov, Nikolay and Natarajan, Anand and S{\o}rensen, John Dalsgaard and Graf, Peter and Kim, Taeseong},
  title     = {Uncertainty propagation through an aeroelastic wind turbine model using polynomial surrogates},
  journal   = {Renew Energy},
  year      = {2018},
  volume    = {119},
  pages     = {910--922},
  doi       = {10.1016/j.renene.2017.07.070}
}

@article{nanty2016,
  author    = {Nanty, Simon and Helbert, C{\'e}line and Marrel, Amandine and P{\'e}rot, Nadia and Prieur, Cl{\'e}mentine},
  title     = {Sampling, metamodeling, and sensitivity analysis of numerical simulators with functional stochastic inputs},
  journal   = {SIAM/ASA J Uncertain Quantif},
  year      = {2016},
  volume    = {4},
  number    = {1},
  pages     = {636--659},
  doi       = {10.1137/15m1033319}
}

@book{nelson2013,
  author    = {Nelson, Barry L.},
  title     = {Foundations and Methods of Stochastic Simulation: A First Course},
  series    = {International Series in Operations Research \& Management Science},
  publisher = {Springer},
  address   = {New York},
  year      = {2013},
  doi       = {10.1007/978-1-4614-6160-9}
}

@article{ng2012,
  author    = {Ng, Szu Hui and Yin, Jun},
  title     = {Bayesian {Kriging} analysis and design for stochastic simulations},
  journal   = {ACM Trans Model Comput Simul},
  year      = {2012},
  volume    = {22},
  number    = {3},
  pages     = {17:1--17:26},
  doi       = {10.1145/2331140.2331145}
}

@inproceedings{nix1994,
  author    = {Nix, David A. and Weigend, Andreas S.},
  title     = {Estimating the mean and variance of the target probability distribution},
  booktitle = {Proceedings of the 1994 {IEEE} International Conference on Neural Networks},
  volume    = {1},
  publisher = {IEEE},
  address   = {Piscataway, NJ},
  pages     = {55--60},
  year      = {1994},
  doi       = {10.1109/icnn.1994.374138}
}

@article{pacchiardi2024,
  author    = {Pacchiardi, Lorenzo and Adewoyin, Rilwan A. and Dueben, Peter and Dutta, Ritabrata},
  title     = {Probabilistic forecasting with generative networks via scoring rule minimization},
  journal   = {J Mach Learn Res},
  year      = {2024},
  volume    = {25},
  number    = {45},
  pages     = {1--64},
  url       = {https://jmlr.org/papers/v25/23-0038.html}
}

@article{papaioannou2015,
  author    = {Papaioannou, Iason and Betz, Wolfgang and Zwirglmaier, Kilian and Straub, Daniel},
  title     = {{MCMC} algorithms for subset simulation},
  journal   = {Probab Eng Mech},
  year      = {2015},
  volume    = {41},
  pages     = {89--103},
  doi       = {10.1016/j.probengmech.2015.06.006}
}

@inproceedings{papamakarios2016,
  author    = {Papamakarios, George and Murray, Iain},
  title     = {Fast {$\varepsilon$}-free inference of simulation models with {Bayesian} conditional density estimation},
  booktitle = {Advances in Neural Information Processing Systems},
  volume    = {29},
  publisher = {Curran Associates, Inc.},
  address   = {Red Hook, NY},
  year      = {2016}
}

@inproceedings{papamakarios2017,
  author    = {Papamakarios, George and Pavlakou, Theo and Murray, Iain},
  title     = {Masked autoregressive flow for density estimation},
  booktitle = {Advances in Neural Information Processing Systems},
  volume    = {30},
  publisher = {Curran Associates, Inc.},
  address   = {Red Hook, NY},
  year      = {2017}
}

@inproceedings{papamakarios2019snl,
  author    = {Papamakarios, George and Sterratt, David C. and Murray, Iain},
  title     = {Sequential neural likelihood: fast likelihood-free inference with autoregressive flows},
  booktitle = {Proceedings of the 22nd International Conference on Artificial Intelligence and Statistics},
  series    = {Proceedings of Machine Learning Research},
  publisher = {PMLR},
  volume    = {89},
  pages     = {837--848},
  year      = {2019},
}

@article{papamakarios2021,
  author    = {Papamakarios, George and Nalisnick, Eric and Rezende, Danilo Jimenez and Mohamed, Shakir and Lakshminarayanan, Balaji},
  title     = {Normalizing flows for probabilistic modeling and inference},
  journal   = {J Mach Learn Res},
  year      = {2021},
  volume    = {22},
  number    = {57},
  pages     = {1--64},
  url = {https://jmlr.org/papers/v22/19-1028.html}
}

@article{peherstorfer2018,
  author    = {Peherstorfer, Benjamin and Willcox, Karen and Gunzburger, Max},
  title     = {Survey of multifidelity methods in uncertainty propagation, inference, and optimization},
  journal   = {SIAM Rev},
  year      = {2018},
  volume    = {60},
  number    = {3},
  pages     = {550--591},
  doi       = {10.1137/16m1082469}
}

@article{peng2025mdn,
  author    = {Peng, Han and Zhang, Jize},
  title     = {Efficient, scalable emulation of stochastic simulators: {A} mixture density network based surrogate modeling framework},
  journal   = {Reliab Eng Syst Saf},
  year      = {2025},
  volume    = {257},
  pages     = {110806},
  doi       = {10.1016/j.ress.2025.110806}
}

@article{peng2026seismic,
  author    = {Peng, Han and Taflanidis, Alexandros A. and Zhang, Jize},
  title     = {Accelerating seismic response distribution estimation with scalable mixture density network stochastic surrogate models},
  journal   = {Earthq Eng Struct Dyn},
  year      = {2026},
  volume    = {55},
  number    = {3},
  pages     = {721--742},
  doi       = {10.1002/eqe.70112}
}

@article{peng2026sis,
  author    = {Peng, Han and Zhang, Jize},
  title     = {Efficient importance sampling for stochastic simulators using adaptive mixture density networks},
  journal   = {Struct Saf},
  year      = {2026},
  volume    = {121},
  pages     = {102709},
  doi       = {10.1016/j.strusafe.2026.102709}
}

@article{perdikaris2017,
  author    = {Perdikaris, P. and Raissi, M. and Damianou, A. and Lawrence, N. D. and Karniadakis, G. E.},
  title     = {Nonlinear information fusion algorithms for data-efficient multi-fidelity modelling},
  journal   = {Proc R Soc A Math Phys Eng Sci},
  year      = {2017},
  volume    = {473},
  number    = {2198},
  pages     = {20160751},
  doi       = {10.1098/rspa.2016.0751}
}

@article{picheny2013,
  author    = {Picheny, Victor and Ginsbourger, David and Richet, Yann and Caplin, Gregory},
  title     = {Quantile-based optimization of noisy computer experiments with tunable precision},
  journal   = {Technometrics},
  year      = {2013},
  volume    = {55},
  number    = {1},
  pages     = {2--13},
  doi       = {10.1080/00401706.2012.707580}
}

@article{picheny2013bench,
  author    = {Picheny, Victor and Wagner, Tobias and Ginsbourger, David},
  title     = {A benchmark of {Kriging}-based infill criteria for noisy optimization},
  journal   = {Struct Multidiscip Optim},
  year      = {2013},
  volume    = {48},
  number    = {3},
  pages     = {607--626},
  doi       = {10.1007/s00158-013-0919-4}
}

@article{picheny2014,
  author    = {Picheny, Victor and Ginsbourger, David},
  title     = {Noisy {Kriging}-based optimization methods: a unified implementation within the {DiceOptim} package},
  journal   = {Comput Stat Data Anal},
  year      = {2014},
  volume    = {71},
  pages     = {1035--1053},
  doi       = {10.1016/j.csda.2013.03.018}
}

@techreport{pinson2013discrimination,
  title={Discrimination ability of the energy score},
  author={Pinson, Pierre and Tastu, Julija},
  year={2013},
  institution={Technical University of Denmark},
  type = {DTU Compute Technical Report},
  number = {2013-15},
  url = {https://orbit.dtu.dk/en/publications/discrimination-ability-of-the-energy-score/}
}

@article{pires2025,
  author    = {Pires, Anderson V. and Moustapha, Maliki and Marelli, Stefano and Sudret, Bruno},
  title     = {Reliability analysis for nondeterministic limit-states using stochastic emulators},
  journal   = {Struct Saf},
  year      = {2025},
  volume    = {117},
  pages     = {102621},
  doi       = {10.1016/j.strusafe.2025.102621}
}

@article{pires2026alspce,
  author    = {Pires, Anderson V. and Moustapha, Maliki and Marelli, Stefano and Sudret, Bruno},
  title     = {{AL-SPCE---Reliability} analysis for nondeterministic models using stochastic polynomial chaos expansions and active learning},
  journal   = {Struct Saf},
  year      = {2026},
  volume    = {123},
  pages     = {102747},
  doi       = {10.1016/j.strusafe.2026.102747}
}

@article{plumlee2014,
  author    = {Plumlee, Matthew and Tuo, Rui},
  title     = {Building accurate emulators for stochastic simulations via quantile {Kriging}},
  journal   = {Technometrics},
  year      = {2014},
  volume    = {56},
  number    = {4},
  pages     = {466--473},
  doi       = {10.1080/00401706.2013.860919}
}

@article{pratola2018calib,
  author    = {Pratola, Matthew and Chkrebtii, Oksana},
  title     = {Bayesian calibration of multistate stochastic simulators},
  journal   = {Stat Sin},
  year      = {2018},
  volume    = {28},
  number    = {2},
  pages     = {693--719},
  doi       = {10.5705/ss.202016.0403}
}

@article{pratola2020,
  author    = {Pratola, M. T. and Chipman, H. A. and George, E. I. and McCulloch, R. E.},
  title     = {Heteroscedastic {BART} via multiplicative regression trees},
  journal   = {J Comput Graph Stat},
  year      = {2020},
  volume    = {29},
  number    = {2},
  pages     = {405--417},
  doi       = {10.1080/10618600.2019.1677243}
}

@article{price2025,
  author    = {Price, Ilan and Sanchez-Gonzalez, Alvaro and Alet, Ferran and Andersson, Tom R. and El-Kadi, Andrew and Masters, Dominic and Ewalds, Timo and Stott, Jacklynn and Mohamed, Shakir and Battaglia, Peter and Lam, Remi and Willson, Matthew},
  title     = {Probabilistic weather forecasting with machine learning},
  journal   = {Nature},
  year      = {2025},
  volume    = {637},
  number    = {8044},
  pages     = {84--90},
  doi       = {10.1038/s41586-024-08252-9}
}

@article{queipo2005,
  author    = {Queipo, Nestor V. and Haftka, Raphael T. and Shyy, Wei and Goel, Tushar and Vaidyanathan, Rajkumar and Tucker, P.},
  title     = {Surrogate-based analysis and optimization},
  journal   = {Prog Aerosp Sci},
  year      = {2005},
  volume    = {41},
  number    = {1},
  pages     = {1--28},
  doi       = {10.1016/j.paerosci.2005.02.001}
}

@misc{quinlan2020pkg,
  author       = {Quinlan, Kevin R. and Leek, Jim R.},
  title        = {quantkriging: Quantile {Kriging} for Stochastic Simulations with Replication},
  howpublished = {R package version 0.1.0, The Comprehensive R Archive Network},
  year         = {2020},
  doi          = {10.32614/CRAN.package.quantkriging}
}

@article{ramberg1974,
  author    = {Ramberg, John S. and Schmeiser, Bruce W.},
  title     = {An approximate method for generating asymmetric random variables},
  journal   = {Commun ACM},
  year      = {1974},
  volume    = {17},
  number    = {2},
  pages     = {78--82},
  doi       = {10.1145/360827.360840}
}

@book{rasmussen2006,
  author    = {Rasmussen, Carl Edward and Williams, Christopher K. I.},
  title     = {Gaussian Processes for Machine Learning},
  publisher = {MIT Press},
  address   = {Cambridge, MA},
  year      = {2006},
  doi       = {10.7551/mitpress/3206.001.0001}
}

@inproceedings{ren2016,
  author    = {Ren, Yong and Zhu, Jun and Li, Jialian and Luo, Yucen},
  title     = {Conditional generative moment-matching networks},
  booktitle = {Advances in Neural Information Processing Systems},
  volume    = {29},
  publisher = {Curran Associates, Inc.},
  address   = {Red Hook, NY},
  year      = {2016}
}

@inproceedings{rezende2015,
  author    = {Rezende, Danilo Jimenez and Mohamed, Shakir},
  title     = {Variational inference with normalizing flows},
  booktitle = {Proceedings of the 32nd International Conference on Machine Learning},
  series    = {Proceedings of Machine Learning Research},
  publisher = {PMLR},
  volume    = {37},
  pages     = {1530--1538},
  year      = {2015},
}

@article{rigby2005,
  author    = {Rigby, R. A. and Stasinopoulos, D. M.},
  title     = {Generalized additive models for location, scale and shape},
  journal   = {J R Stat Soc Ser C Appl Stat},
  year      = {2005},
  volume    = {54},
  number    = {3},
  pages     = {507--554},
  doi       = {10.1111/j.1467-9876.2005.00510.x}
}

@article{rockafellar2000,
  author    = {Rockafellar, R. Tyrrell and Uryasev, Stanislav},
  title     = {Optimization of conditional value-at-risk},
  journal   = {J Risk},
  year      = {2000},
  volume    = {2},
  number    = {3},
  pages     = {21--41},
  doi       = {10.21314/jor.2000.038}
}

@article{roustant2012,
  author    = {Roustant, Olivier and Ginsbourger, David and Deville, Yves},
  title     = {{DiceKriging,} {DiceOptim}: two {R} packages for the analysis of computer experiments by {Kriging}-based metamodeling and optimization},
  journal   = {J Stat Softw},
  year      = {2012},
  volume    = {51},
  number    = {1},
  doi       = {10.18637/jss.v051.i01},
  pages = {1--55}
}

@article{sacks1989,
  author    = {Sacks, Jerome and Welch, William J. and Mitchell, Toby J. and Wynn, Henry P.},
  title     = {Design and analysis of computer experiments},
  journal   = {Stat Sci},
  year      = {1989},
  volume    = {4},
  number    = {4},
  pages     = {409--423},
  doi       = {10.1214/ss/1177012413}
}

@article{salemi2019,
  author    = {Salemi, Peter and Staum, Jeremy and Nelson, Barry L.},
  title     = {Generalized integrated {Brownian} fields for simulation metamodeling},
  journal   = {Oper Res},
  year      = {2019},
  volume    = {67},
  number    = {3},
  pages     = {874--891},
  doi       = {10.1287/opre.2018.1804}
}

@article{salvatier2016,
  author    = {Salvatier, John and Wiecki, Thomas V. and Fonnesbeck, Christopher},
  title     = {Probabilistic programming in {Python} using {PyMC3}},
  journal   = {PeerJ Comput Sci},
  year      = {2016},
  volume    = {2},
  pages     = {e55},
  doi       = {10.7717/peerj-cs.55}
}

@book{santner2018,
  author    = {Santner, Thomas J. and Williams, Brian J. and Notz, William I.},
  title     = {The Design and Analysis of Computer Experiments},
  edition   = {2nd},
  series    = {Springer Series in Statistics},
  publisher = {Springer},
  address   = {New York},
  year      = {2018},
  doi       = {10.1007/978-1-4939-8847-1}
}

@article{scheuerer2015variogram,
  title={Variogram-based proper scoring rules for probabilistic forecasts of multivariate quantities},
  author={Scheuerer, Michael and Hamill, Thomas M},
  journal={Mon Weather Rev},
  volume={143},
  number={4},
  pages={1321--1334},
  year={2015},
  doi = {10.1175/MWR-D-14-00269.1}
}

@inproceedings{seitzer2022,
  author        = {Seitzer, Maximilian and Tavakoli, Arash and Antic, Dimitrije and Martius, Georg},
  title         = {On the pitfalls of heteroscedastic uncertainty estimation with probabilistic neural networks},
  booktitle = {Proceedings of the 10th International Conference on Learning Representations},
  year          = {2022},
  url           = {https://arxiv.org/abs/2203.09168},
}

@inproceedings{seyedheydari2025,
  author        = {Seyedheydari, Fahime and Conley, Kevin and S{\"a}rkk{\"a}, Simo},
  title         = {Conditional normalizing flow surrogate for {Monte} {Carlo} prediction of radiative properties in nanoparticle-embedded layers},
  booktitle = {Proceedings of the 15th International Conference on Metamaterials, Photonic Crystals and Plasmonics ({META} 2025)},
  pages         = {1565--1570},
  year          = {2025},
  url           = {https://arxiv.org/abs/2508.19841},
}

@article{shen2025engression,
  title={Engression: extrapolation through the lens of distributional regression},
  author={Shen, Xinwei and Meinshausen, Nicolai},
  journal={J R Stat Soc Ser B Stat Methodol},
  volume={87},
  number={3},
  pages={653--677},
  year={2025},
  publisher={Oxford University Press UK},
  doi = {10.1093/jrsssb/qkae108}
}

@article{singh2024mdn,
  author    = {Singh, Deepali and Dwight, Richard and Vir{\'e}, Axelle},
  title     = {Probabilistic surrogate modeling of damage equivalent loads on onshore and offshore wind turbines using mixture density networks},
  journal   = {Wind Energy Sci},
  year      = {2024},
  volume    = {9},
  number    = {10},
  pages     = {1885--1904},
  note      = {Corrigendum: \url{https://doi.org/10.5194/wes-9-1885-2024-corrigendum}},
  doi       = {10.5194/wes-9-1885-2024}
}

@book{sisson2018,
  editor    = {Sisson, Scott A. and Fan, Yanan and Beaumont, Mark A.},
  title     = {Handbook of Approximate Bayesian Computation},
  publisher = {Chapman and Hall/CRC},
  address   = {Boca Raton, FL},
  year      = {2018},
  doi       = {10.1201/9781315117195}
}

@inproceedings{skafte2019,
  author    = {Skafte, Nicki and J{\o}rgensen, Martin and Hauberg, S{\o}ren},
  title     = {Reliable training and estimation of variance networks},
  booktitle = {Advances in Neural Information Processing Systems},
  volume    = {32},
  publisher = {Curran Associates, Inc.},
  address   = {Red Hook, NY},
  year      = {2019}
}

@article{sklar1959,
  author    = {Sklar, Abe},
  title     = {Fonctions de r{\'e}partition {\`a} {$n$} dimensions et leurs marges},
  journal   = {Publications de l'Institut de Statistique de l'Universit{\'e} de Paris},
  year      = {1959},
  volume    = {8},
  pages     = {229--231}
}

@article{slot2020,
  author    = {Slot, Ren{\'e} M. M. and S{\o}rensen, John D. and Sudret, Bruno and Svenningsen, Lasse and Th{\o}gersen, Morten L.},
  title     = {Surrogate model uncertainty in wind turbine reliability assessment},
  journal   = {Renew Energy},
  year      = {2020},
  volume    = {151},
  pages     = {1150--1162},
  doi       = {10.1016/j.renene.2019.11.101}
}

@inproceedings{sohn2015,
  author    = {Sohn, Kihyuk and Lee, Honglak and Yan, Xinchen},
  title     = {Learning structured output representation using deep conditional generative models},
  booktitle = {Advances in Neural Information Processing Systems},
  volume    = {28},
  publisher = {Curran Associates, Inc.},
  address   = {Red Hook, NY},
  year      = {2015}
}

@article{soize2016,
  author    = {Soize, C. and Ghanem, R.},
  title     = {Data-driven probability concentration and sampling on manifold},
  journal   = {J Comput Phys},
  year      = {2016},
  volume    = {321},
  pages     = {242--258},
  doi       = {10.1016/j.jcp.2016.05.044}
}

@inproceedings{song2021,
  author        = {Song, Yang and Sohl-Dickstein, Jascha and Kingma, Diederik P. and Kumar, Abhishek and Ermon, Stefano and Poole, Ben},
  title         = {Score-based generative modeling through stochastic differential equations},
  booktitle = {Proceedings of the 9th International Conference on Learning Representations},
  year          = {2021},
  url           = {https://arxiv.org/abs/2011.13456},
}

@article{sudret2008,
  author    = {Sudret, Bruno},
  title     = {Global sensitivity analysis using polynomial chaos expansions},
  journal   = {Reliab Eng Syst Saf},
  year      = {2008},
  volume    = {93},
  number    = {7},
  pages     = {964--979},
  doi       = {10.1016/j.ress.2007.04.002}
}

@inproceedings{sudret2017,
  author    = {Sudret, Bruno and Marelli, Stefano and Wiart, Joe},
  title     = {Surrogate models for uncertainty quantification: an overview},
  booktitle = {Proceedings of the 11th European Conference on Antennas and Propagation ({EuCAP} 2017)},
  publisher = {IEEE},
  address   = {Piscataway, NJ},
  pages     = {793--797},
  year      = {2017},
  doi       = {10.23919/eucap.2017.7928679}
}

@article{surer2026,
  author    = {S{\"u}rer, {\"O}zge},
  title     = {Batch sequential experimental design for calibration of stochastic simulation models},
  journal   = {Technometrics},
  year      = {2026},
  volume    = {68},
  number    = {1},
  pages     = {1--13},
  doi       = {10.1080/00401706.2025.2520860}
}

@article{szekely2013,
  author    = {Sz{\'e}kely, G{\'a}bor J. and Rizzo, Maria L.},
  title     = {Energy statistics: a class of statistics based on distances},
  journal   = {J Stat Plan Inference},
  year      = {2013},
  volume    = {143},
  number    = {8},
  pages     = {1249--1272},
  doi       = {10.1016/j.jspi.2013.03.018}
}

@article{tejerocantero2020,
  author    = {Tejero-Cantero, Alvaro and Boelts, Jan and Deistler, Michael and Lueckmann, Jan-Matthis and Durkan, Conor and Gon{\c{c}}alves, Pedro and Greenberg, David and Macke, Jakob},
  title     = {sbi: a toolkit for simulation-based inference},
  journal   = {J Open Source Softw},
  year      = {2020},
  volume    = {5},
  number    = {52},
  pages     = {2505},
  doi       = {10.21105/joss.02505}
}

@article{thakur2022,
  author    = {Thakur, Akshay and Chakraborty, Souvik},
  title     = {A deep learning based surrogate model for stochastic simulators},
  journal   = {Probab Eng Mech},
  year      = {2022},
  volume    = {68},
  pages     = {103248},
  doi       = {10.1016/j.probengmech.2022.103248}
}

@article{thakur2026mdnomad,
  author    = {Thakur, Akshay and Chakraborty, Souvik},
  title     = {Mixture density nonlinear manifold decoder for emulating stochastic simulators and one-shot uncertainty propagation},
  journal   = {J Eng Mech},
  year      = {2026},
  volume    = {152},
  number    = {2},
  pages     = {04025101},
  doi       = {10.1061/JENMDT.EMENG-8613}
}

@inproceedings{titsias2009,
  author    = {Titsias, Michalis},
  title     = {Variational learning of inducing variables in sparse {Gaussian} processes},
  booktitle = {Proceedings of the 12th International Conference on Artificial Intelligence and Statistics},
  series    = {Proceedings of Machine Learning Research},
  publisher = {PMLR},
  volume    = {5},
  pages     = {567--574},
  year      = {2009},
}

@article{torossian2020,
  author    = {Torossian, L{\'e}onard and Picheny, Victor and Faivre, Robert and Garivier, Aur{\'e}lien},
  title     = {A review on quantile regression for stochastic computer experiments},
  journal   = {Reliab Eng Syst Saf},
  year      = {2020},
  volume    = {201},
  pages     = {106858},
  doi       = {10.1016/j.ress.2020.106858}
}

@article{torre2019,
  author    = {Torre, Emiliano and Marelli, Stefano and Embrechts, Paul and Sudret, Bruno},
  title     = {A general framework for data-driven uncertainty quantification under complex input dependencies using vine copulas},
  journal   = {Probab Eng Mech},
  year      = {2019},
  volume    = {55},
  pages     = {1--16},
  doi       = {10.1016/j.probengmech.2018.08.001}
}

@article{tuo2016,
  author    = {Tuo, Rui and Wu, C. F.},
  title     = {A theoretical framework for calibration in computer models: parametrization, estimation and convergence properties},
  journal   = {SIAM/ASA J Uncertain Quantif},
  year      = {2016},
  volume    = {4},
  number    = {1},
  pages     = {767--795},
  doi       = {10.1137/151005841}
}

@article{vanmierlo2023,
  author    = {van Mierlo, Conradus and Persoons, Augustin and Faes, Matthias G. R. and Moens, David},
  title     = {Robust design optimization of expensive stochastic simulators under lack-of-knowledge},
  journal   = {ASCE-ASME J Risk Uncertain Eng Syst Part B Mech Eng},
  year      = {2023},
  volume    = {9},
  number    = {2},
  pages     = {021205},
  doi       = {10.1115/1.4056950}
}

@book{villani2009,
  author    = {Villani, C{\'e}dric},
  title     = {Optimal Transport: Old and New},
  series    = {Grundlehren der mathematischen Wissenschaften},
  publisher = {Springer},
  address   = {Berlin},
  year      = {2009},
  doi       = {10.1007/978-3-540-71050-9}
}

@article{wang2019sk,
  author    = {Wang, Wenjia and Haaland, Benjamin},
  title     = {Controlling sources of inaccuracy in stochastic {Kriging}},
  journal   = {Technometrics},
  year      = {2019},
  volume    = {61},
  number    = {3},
  pages     = {309--321},
  doi       = {10.1080/00401706.2018.1514328}
}

@article{wilkie2021gpr,
  author    = {Wilkie, David and Galasso, Carmine},
  title     = {{Gaussian} process regression for fatigue reliability analysis of offshore wind turbines},
  journal   = {Struct Saf},
  year      = {2021},
  volume    = {88},
  pages     = {102020},
  doi       = {10.1016/j.strusafe.2020.102020}
}

@inproceedings{wilkinson2014accelerating,
  title={Accelerating {ABC} methods using {Gaussian} processes},
  author={Wilkinson, Richard},
    booktitle = {Proceedings of the 17th International Conference on Artificial Intelligence and Statistics},
  series    = {Proceedings of Machine Learning Research},
  publisher = {PMLR},
  volume    = {33},
  pages     = {1015--1023},
  year      = {2014},
}

@misc{winkler2019,
  author        = {Winkler, Christina and Worrall, Daniel and Hoogeboom, Emiel and Welling, Max},
  title         = {Learning likelihoods with conditional normalizing flows},
  year          = {2019},
  note          = {Preprint},
  doi = {10.48550/arXiv.1912.00042}
}

@article{xie2014,
  author    = {Xie, Wei and Nelson, Barry L. and Barton, Russell R.},
  title     = {A {Bayesian} framework for quantifying uncertainty in stochastic simulation},
  journal   = {Oper Res},
  year      = {2014},
  volume    = {62},
  number    = {6},
  pages     = {1439--1452},
  doi       = {10.1287/opre.2014.1316}
}

@article{yang2019,
  author    = {Yang, Yibo and Perdikaris, Paris},
  title     = {Conditional deep surrogate models for stochastic, high-dimensional, and multi-fidelity systems},
  journal   = {Comput Mech},
  year      = {2019},
  volume    = {64},
  number    = {2},
  pages     = {417--434},
  doi       = {10.1007/s00466-019-01718-y}
}

@article{yang2025,
  author    = {Yang, Minglei and Wang, Pengjun and Fan, Ming and Lu, Dan and Cao, Yanzhao and Zhang, Guannan},
  title     = {Conditional pseudo-reversible normalizing flow for surrogate modeling in quantifying uncertainty propagation},
  journal   = {J Mach Learn Model Comput},
  year      = {2025},
  volume    = {6},
  number    = {4},
  pages     = {1--28},
  doi       = {10.1615/JMachLearnModelComput.2025060260}
}

@article{yi2024,
  author    = {Yi, Sang-Ri and Taflanidis, Alexandros A.},
  title     = {Stochastic emulation with enhanced partial- and no-replication strategies for seismic response distribution estimation},
  journal   = {Earthq Eng Struct Dyn},
  year      = {2024},
  volume    = {53},
  number    = {7},
  pages     = {2354--2381},
  doi       = {10.1002/eqe.4115}
}

@article{yi2025multi,
  author    = {Yi, Sang-Ri and Taflanidis, Alexandros A.},
  title     = {Multi-output stochastic emulation with applications to seismic response correlation estimation},
  journal   = {Struct Saf},
  year      = {2025},
  volume    = {115},
  pages     = {102578},
  doi       = {10.1016/j.strusafe.2025.102578}
}

@article{yi2026recorded,
  author    = {Yi, Sang-Ri and Toofani Movaghar, Parisa and Taflanidis, Alexandros A. and Galasso, Carmine and Vamvatsikos, Dimitrios},
  title     = {Stochastic emulation of seismic structural responses under recorded ground motions and the significance of intensity measure selection},
  journal   = {Earthq Eng Struct Dyn},
  year      = {2026},
  doi       = {10.1002/eqe.70264},
  volume = {55},
  number = {14},
  pages = {3631--3656}
}

@article{zhong2023,
  author    = {Zhong, Kuanshi and Navarro, Javier G. and Govindjee, Sanjay and Deierlein, Gregory G.},
  title     = {Surrogate modeling of structural seismic response using probabilistic learning on manifolds},
  journal   = {Earthq Eng Struct Dyn},
  year      = {2023},
  volume    = {52},
  number    = {8},
  pages     = {2407--2428},
  doi       = {10.1002/eqe.3839}
}

@phdthesis{zhu2022thesis,
  TITLE = {Surrogate modeling for stochastic simulators using statistical approaches},
  AUTHOR = {Zhu, Xujia},
  SCHOOL = {ETH Zurich},
  ADDRESS = {Zurich, Switzerland},
  YEAR = {2023},
  DOI = {10.3929/ethz-b-000604116},
  TYPE = {{PhD Thesis}},
  HAL_ID = {tel-04041534},
  HAL_VERSION = {v1},
}

@article{zhu2020gsa,
  author    = {Zhu, Xujia and Sudret, Bruno},
  title     = {Global sensitivity analysis for stochastic simulators based on generalized lambda surrogate models},
  journal   = {Reliab Eng Syst Saf},
  year      = {2021},
  volume    = {214},
  pages     = {107815},
  doi       = {10.1016/j.ress.2021.107815}
}

@article{zhu2020repl,
  author    = {Zhu, Xujia and Sudret, Bruno},
  title     = {Replication-based emulation of the response distribution of stochastic simulators using generalized lambda distributions},
  journal   = {Int J Uncertain Quantif},
  year      = {2020},
  volume    = {10},
  number    = {3},
  pages     = {249--275},
  doi       = {10.1615/int.j.uncertaintyquantification.2020033029}
}

@article{zhu2021glam,
  author    = {Zhu, Xujia and Sudret, Bruno},
  title     = {Emulation of stochastic simulators using generalized lambda models},
  journal   = {SIAM/ASA J Uncertain Quantif},
  year      = {2021},
  volume    = {9},
  number    = {4},
  pages     = {1345--1380},
  doi       = {10.1137/20M1337302}
}

@article{zhu2023seismic,
  author    = {Zhu, Xujia and Broccardo, Marco and Sudret, Bruno},
  title     = {Seismic fragility analysis using stochastic polynomial chaos expansions},
  journal   = {Probab Eng Mech},
  year      = {2023},
  volume    = {72},
  pages     = {103413},
  doi       = {10.1016/j.probengmech.2023.103413}
}

@article{zhu2023spce,
  author    = {Zhu, Xujia and Sudret, Bruno},
  title     = {Stochastic polynomial chaos expansions to emulate stochastic simulators},
  journal   = {Int J Uncertain Quantif},
  year      = {2023},
  volume    = {13},
  number    = {2},
  pages     = {31--52},
  doi       = {10.1615/Int.J.UncertaintyQuantification.2022042912}
}

@article{zouaoui2003,
  author    = {Zouaoui, Faker and Wilson, James R.},
  title     = {Accounting for parameter uncertainty in simulation input modeling},
  journal   = {IIE Trans},
  year      = {2003},
  volume    = {35},
  number    = {9},
  pages     = {781--792},
  doi       = {10.1080/07408170304413}
}

@article{Allen2023,
author = {Allen, Sam and Ginsbourger, David and Ziegel, Johanna},
title = {Evaluating Forecasts for High-Impact Events Using Transformed Kernel Scores},
journal = {SIAM/ASA J Uncertain Quantif},
volume = {11},
number = {3},
pages = {906--940},
year = {2023},
doi = {10.1137/22M1532184}
}

@article{gautier2021adaptive,
  author    = {Gautier, Ath{\'{e}}na{\"{i}}s and Ginsbourger, David and Pirot, Guillaume},
  title     = {Goal-oriented adaptive sampling under random field modelling of response probability distributions},
  journal   = {ESAIM Proc Surv},
  year      = {2021},
  volume    = {71},
  pages     = {89--100},
  doi       = {10.1051/proc/202171108}
}

@article{Gautier2026,
author = {Gautier, Ath{\'{e}}na{\"{i}}s and Ginsbourger, David},
title = {Continuous logistic {Gaussian} random measure fields for spatial distributional modelling},
journal = {Ann Inst Stat Math},
year = {2026},
doi = {10.1007/s10463-025-00968-3}
}

@misc{Yi2026DS,
  doi = {10.17603/DS2-C4YE-8428},
  author = {Yi, Sang-Ri and Toofani Movaghar, Parisa and Taflanidis, Alexandros and Galasso, Carmine and Vamvatsikos, Dimitrios},
  language = {en},
  title = {Peak {EDP} distribution of concrete and steel moment resisting frame buildings subjected to seismic motions with uniform intensity measure coverage},
  publisher = {DesignSafe-CI},
  year = {2026},
  copyright = {Open Data Commons Attribution}
}

@article{KroetzEngStruc2026,
  author    = {Kroetz, H. M. and Beck, A. T. and Costa, L. G. L. and Macedo, F. C. and Marelli, S. and Sudret, B.},
  title     = {Fragility analysis of structures under non-synoptic winds using stochastic emulators},
  journal   = {Eng Struct},
  year      = {2026},
  volume    = {357},
  pages     = {122515},
  doi       = {10.1016/j.engstruct.2026.122515}
}

@article{MacedoPEM2026,
  author    = {Macedo, Felipe C. and Beck, Andr{\'e} T. and Giannoukou, Katerina and Costa, Luis G. L. and Kroetz, Henrique M. and {Fadel Miguel}, Leandro F. and Marelli, Stefano and Sudret, Bruno},
  title     = {Fragility assessment of transmission line supports under non-synoptic wind loads using multi-fidelity stochastic emulators},
  journal   = {Probab Eng Mech},
  year      = {2026},
  volume    = {85},
  pages     = {103971},
  doi       = {10.1016/j.probengmech.2026.103971}
}

@misc{rodrigues2026gssspce,
  author        = {Rodrigues, Isabela D. and Spence, Seymour M. J. and Kroetz, Henrique M. and Beck, Andr{\'e} T.},
  title         = {Stochastic emulation using generalized stratified sampling for performance-based risk optimization of structures},
  year          = {2026},
  note          = {Preprint},
  doi           = {10.48550/arXiv.2608.05006}
}

@article{jiang2025deep,
  author    = {Jiang, Wenjun and Zhong, Xi and Zhang, Jize and Kareem, Ahsan},
  title     = {Deep probabilistic modeling of environment-dependent tropical cyclone intensity evolution using flow generative models},
  journal   = {J Wind Eng Ind Aerodyn},
  year      = {2025},
  volume    = {264},
  pages     = {106127},
  doi       = {10.1016/j.jweia.2025.106127}
}

@article{li2021mr,
  author    = {Li, Qunwei and Kailkhura, Bhavya and Anirudh, Rushil and Zhang, Jize and Zhou, Yi and Liang, Yingbin and Han, T. Yong-Jin and Varshney, Pramod K.},
  title     = {{MR-GAN}: manifold regularized generative adversarial networks for scientific data},
  journal   = {SIAM J Math Data Sci},
  year      = {2021},
  volume    = {3},
  number    = {4},
  pages     = {1197--1222},
  doi       = {10.1137/20M1344299}
}

@article{hellinger1909,
 author={Hellinger, Ernst},
 title={{Neue Begr{\"u}ndung der Theorie quadratischer Formen von unendlichvielen Ver{\"a}nderlichen}},
 journal={J Reine Angew Math},
 year={1909}, volume={136}, pages={210--271},
 doi={10.1515/crll.1909.136.210}
}

@article{kailath1967,
 author={Kailath, Thomas},
 title={The divergence and {Bhattacharyya} distance measures in signal selection},
 journal={IEEE Trans Commun Technol},
 year={1967}, volume={15}, number={1}, pages={52--60},
 doi={10.1109/TCOM.1967.1089532}
}

@article{lin1991,
 author={Lin, Jianhua},
 title={Divergence measures based on the {Shannon} entropy},
 journal={IEEE Trans Inf Theory},
 year={1991}, volume={37}, number={1}, pages={145--151},
 doi={10.1109/18.61115}
}

@article{bray1957,
 author={Bray, J. Roger and Curtis, J. T.},
 title={An ordination of the upland forest communities of southern {Wisconsin}},
 journal={Ecol Monogr},
 year={1957}, volume={27}, number={4}, pages={325--349},
 doi={10.2307/1942268}
}

@article{zhong2027wind,
  author    = {Zhong, Xi and Peng, Han and Zhang, Dongqin and Zhu, Xujia and Galasso, Carmine and Zhang, Jize},
  title     = {Deterministic versus stochastic surrogates for offshore wind turbine reliability analysis: The role of seed-to-seed variability},
  journal   = {Struct Saf},
  year      = {2027},
  volume    = {125},
  pages     = {102785},
  doi       = {10.1016/j.strusafe.2026.102785}
}

\section*{Statements and Declarations}
\subsection*{Funding}
This work was supported by the Research Grants Council of Hong Kong Project No.~26200124 and Project No.~16200625.

\subsection*{Competing interests}
The authors have no relevant financial or non-financial interests to disclose.

\subsection*{Author contributions}
All authors contributed to the study conception and design. Material preparation, data collection and analysis were performed by Jize Zhang and Han Peng. The first draft of the manuscript was written by Jize Zhang and all authors commented on previous versions of the manuscript. All authors read and approved the final manuscript.

\subsection*{Data availability}
This review draws on the publications and public resources identified in the text. No new experimental datasets were collected.

\subsection*{Ethics approval and consent}
This review did not involve human participants or animal experiments; ethics approval and informed consent are not applicable.


\end{document}